\documentclass[a4paper,11pt]{article}
\usepackage{jheppub}
\usepackage{amsmath,amssymb,mathtools,amsthm}
\usepackage{mathrsfs}
\providecommand{\normal}[1]{\mathopen{:}#1\mathclose{:}}
\providecommand{\pd}{\partial}
\providecommand{\res}{\operatorname{Res}}
\providecommand{\dd}{\mathrm{d}}
\providecommand{\g}{\mathfrak{g}}
\providecommand{\C}{\mathbb{C}}
\providecommand{\Z}{\mathbb{Z}}

\makeatletter
\renewcommand{\@fpheader}{}
\renewcommand{\afterLogoSpace}{\vspace*{-2\baselineskip}} 
\let\jhep@contents\tableofcontents
\renewcommand{\tableofcontents}{%
  \begingroup
  \small
  \setlength{\baselineskip}{11pt}%
  \jhep@contents
  \endgroup
}
\makeatother

\newtheorem{theorem}{Theorem}[section]
\newtheorem{lemma}[theorem]{Lemma}
\newtheorem{corollary}[theorem]{Corollary}
\newtheorem{proposition}[theorem]{Proposition}

\theoremstyle{definition}
\newtheorem{definition}[theorem]{Definition}
\newtheorem{example}[theorem]{Example}

\theoremstyle{remark}
\newtheorem{remark}[theorem]{Remark}

\title{\boldmath Irregular Modules, Quantum Isomonodromy, and the Irregular KZ--BPZ Correspondence}

\author{Jie Sun}
\affiliation{Qiuzhen College, Tsinghua University}

\emailAdd{sun-j25@mails.tsinghua.edu.cn}

\abstract{We realize universal irregular affine modules as Wakimoto
modules over the regular semisimple big cell of the Grothendieck
simultaneous resolution. The commuting right action of differential
operators produces irregular Whittaker modules and yields a flat
quantum isomonodromy connection in the irregular-type directions that
commutes with the irregular Knizhnik--Zamolodchikov (KZ) connection on
genus-zero covacua. Extending twisted Drinfeld--Sokolov reduction to
meromorphic characters, we reduce irregular Whittaker modules to
twisted irregular Heisenberg modules in degree zero. For
$\mathfrak{sl}_2$ with multiple irregular and spin-$\tfrac12$
insertions, we establish an irregular KZ--BPZ correspondence equating
the irregular KZ, quantum isomonodromy, and Ward system with the
Belavin--Polyakov--Zamolodchikov (BPZ) equations at the spin-$\tfrac12$ insertions
and the simple zeros of the Whittaker differential. We also construct
screening integral solutions for all spin components.}


\begin{document}
\maketitle
\flushbottom

\section{Introduction}
\label{section:introduction}

The Knizhnik--Zamolodchikov (KZ) connection governs the marked-point
dependence of affine conformal blocks through the Sugawara Ward
identities \cite{KnizhnikZamolodchikov1984,Etingof1998}. At an irregular
singularity, the polar coefficients of the formal normal form beyond the
formal residue supply additional deformation parameters. Classically,
varying these coefficients isomonodromically preserves the generalized
monodromy data, including the formal monodromy and the Stokes matrices
\cite{JimboMiwaUeno1981,Boalch2001,Fedorov2006,Boalch2007,Boalch2014}.
We construct the quantum connection in these directions from the
differential-operator action on irregular modules and incorporate
the resulting equations into the KZ--BPZ correspondence.

Quantum descriptions of irregular deformations appear in dynamical
and confluent KZ equations, irregular Gaudin models, and quantizations
of isomonodromic Hamiltonians
\cite{Reshetikhin1992,Felder2000,NagoyaSun2011,FeiginFrenkelToledanoLaredo2010,Rembado2019,GaiurMazzoccoRubtsov2023}.
The Painlev\'e~VI tau-function expansion highlights the direct
link between conformal blocks and isomonodromy
\cite{GamayunIorgovLisovyy2012}. In two-dimensional conformal field
theory, irregular insertions emerge from collision limits in Liouville
and Wess--Zumino--Witten models
\cite{Gaiotto2013,GaiottoTeschner2012,GaiottoLamyPoirier2013}.
Their four-dimensional gauge-theory counterparts are given by irregular
punctures on Seiberg--Witten curves and Argyres--Douglas sectors
\cite{AldayGaiottoTachikawa2010,SeibergWitten1994,ArgyresDouglas1995,Gaiotto2012,Xie2013}.
On the algebraic side, irregular vertex algebras \cite{Ikeda2019},
differential-operator actions on irregular Wakimoto modules
\cite{Fedorov2010}, and singular modules at fixed Cartan character
\cite{Felder2023} provide local frameworks for irregular conformal
blocks and irregular KZ connections.
Haghighat, Liu, and Reshetikhin \cite{HaghighatLiuReshetikhin2025}
derive KZ-type flat connections from integral representations of
irregular Liouville conformal blocks. Gukov, Haghighat, Liu, and
Reshetikhin \cite{GukovHaghighatLiuReshetikhin2026} construct irregular
affine $\mathfrak{sl}_{2}$ representations and derive irregular KZ
equations using intertwining operators.

For a complex simple Lie algebra $\mathfrak g$, our local construction
starts with the universal irregular affine module
\begin{equation*}
  M^{(p)}
  =U(\widehat{\mathfrak g})
   \otimes_{U(z^{p+1}\mathfrak g[[z]]\oplus\mathbb C K)}\mathbb C_k,
  \qquad p\geq 1,
\end{equation*}
where $z^{p+1}\mathfrak g[[z]]$ acts trivially on $\mathbb C_k$ and the
central element $K$ acts by the level $k$. Theorem~\ref{theorem:Wakimoto isomorphic}
identifies its base change to the regular semisimple big cell of the
Grothendieck simultaneous resolution with a Wakimoto module
\cite{Wakimoto1986,FeiginFrenkel1990,Frenkel2007}. On the associated graded
of the PBW filtration, the isomorphism follows by recovering the
Wakimoto coordinates from the connection coefficients in successive
jet orders. For the fixed-character modules of Felder and Rembado
\cite{Felder2023}, Corollary~\ref{theorem:irregular Wakimoto isomorphism}
establishes the corresponding isomorphism precisely when the leading
Cartan character is regular semisimple.

The equality of the affine and free-field invariant spaces in
Proposition~\ref{proposition:affine and free-field invariants}
determines the right mode algebra commuting with the affine action.
Its $\beta\gamma$ sector yields a right action of $D(N_{+,p})$, where
$N_{+,p}=N_+(\mathbb C[z]/z^{p+1})$. Fixing the Cartan character $\chi$
and tensoring the resulting top (nonnegative-mode) subspace over
$D(N_{+,p})$ with the global sections of a coherent left
$\mathcal D_{N_{+,p}}$-module $\mathcal M$ produces the top of the
induced affine module $\mathscr H_\chi(\mathcal M)$ in
\eqref{equation:affine module induced from irregular top}. In
particular, prescribing the right $\beta$ eigenvalues by a simple-root
character $\varphi$ defines the irregular Whittaker module
$\mathrm{Wh}^{(p)}_{\varphi,\chi}$.

At large level, the right mode algebra has a Poisson symbol algebra
identified with the regular semisimple big cell of the local
connection quotient. The $\beta\gamma$ symbols are cotangent
coordinates on $T^*N_{+,p}$, the positive Heisenberg symbols encode the
irregular-type coordinates, and the normalized negative modes $P_n^i$
supply their conjugate momenta.
Proposition~\ref{proposition:negative Heisenberg modes are isomonodromy Hamiltonians}
identifies the pullbacks of these momenta in Fedorov's local model
\cite{Fedorov2006} with the Hamiltonians for varying the irregular type
at fixed marked points.

At shifted level $\kappa=k+h^\vee\ne0$, where $h^\vee$ is the dual
Coxeter number of $\mathfrak g$, we formulate the global Ward
identities on the trivial $G$-bundle over $\mathbb P^1$ with fixed
local coordinates. At an irregular site $a$ of Poincar\'e rank $r_a$,
the same negative Heisenberg modes define the connection
\begin{equation*}
  \nabla_{\partial_{\chi_n^a(h_i)}}
  =\partial_{\chi_n^a(h_i)}+P_{a,n}^i,
  \qquad
  P_{a,n}^i=\frac{1}{n\kappa}\sum_j\eta^{ij}a_{j,-n}^{(a)},
  \qquad 1\leq n\leq r_a,
\end{equation*}
where $(\eta^{ij})$ is the inverse of $((h_i\mid h_j))$. Because the
Heisenberg commutator cancels the derivative of the irregular-type
coefficients in the currents, this connection descends to genus-zero
covacua, where it is flat and commutes with the marked-point connection
(Proposition~\ref{proposition:irregular type connection on covacua}).
Our irregular KZ formula accommodates an insertion of arbitrary
Poincar\'e rank at infinity. For a rank-one irregular insertion at
infinity and tame finite insertions, the joint connection recovers the
KZ and dynamical equations of Felder, Markov, Tarasov, and Varchenko
\cite{Felder2000}.

Quantum Drinfeld--Sokolov reduction relates affine and principal
$\mathcal W$-algebras \cite{Feigin1990,Bershadsky1991,Arakawa2017}
and underlies the correspondence between Wess--Zumino--Witten and Toda
theories \cite{Balog1990,Balog1990a,ORaifeartaigh1991,Creutzig2016}.
We extend the coweight twists of Arakawa and Frenkel \cite{Arakawa2019}
to nonzero meromorphic simple-root characters on strata of fixed
valuations: the valuation induces the coweight spectral flow, while
Li's $\Delta$-operator implements the twist by the unit part
\cite{Li1996,LiPseudo2005,Li2012}. When the principal parts of the
reduction character and the Whittaker data match, the twisted BRST
cohomology is concentrated in degree zero and is isomorphic to the
Heisenberg factor with its shifted Miura action. Unequal principal parts
yield an acyclic
complex (Theorem~\ref{theorem:twisted DS irregular Wakimoto module}
and Corollary~\ref{theorem:twisted DS Whittaker modules}). On the
Virasoro side, Proposition~\ref{prop:vir-heisenberg-localization}
identifies the universal irregular Heisenberg module with its cyclic
Virasoro submodule after localization at the leading Heisenberg mode.
Its fixed-character specialization supplies the irregular modules
entering the BPZ equations.

For $\mathfrak{sl}_2$, separation of variables uses the simple zeros
of the Whittaker differential \cite{BPZ1984,RibaultTeschner2005,GaiottoLamyPoirier2013}.
Li's twist inserts a $(1,2)$ Virasoro module at each simple
zero and a $(2,1)$ module at each spin-$\tfrac12$ insertion.
Theorem~\ref{theorem:ikz-bpz-system} identifies the irregular KZ, quantum
isomonodromy, and constant-current Ward system with the BPZ and global
Virasoro Ward system via $\mathcal G=\Theta\mathcal F_+$, where
$\mathcal F_+$ is the all-plus component of the affine block. The
prefactor $\Theta$ absorbs the twist-induced shifts of the negative
Heisenberg modes, so the correspondence extends to derivatives with
respect to the irregular types. At noncritical level and maximal
pole orders of the Whittaker differential, this yields a bijection of
local solutions. On lower pole-order strata, BPZ solutions match
first normal jets satisfying these equations along the
stratum (Proposition~\ref{proposition:ikz-lower-pole-order}).

Banerjee, Haghighat, and Latifi \cite{BanerjeeHaghighatLatifi2026}
relate quantum flat connections for Painlev\'e~I, II, and IV to
irregular KZ connections and obtain BPZ equations by gauge
transformations.

Specializing to a rank-three irregular insertion at infinity and a
single spin-$\tfrac12$ insertion recovers the joint system for quantum
Painlev\'e~II \cite{BanerjeeHaghighatSun2026}. For nonnegative integral
screening number, Proposition~\ref{proposition:ikz-screening-integrals}
constructs screening integral solutions for every spin component; the
resulting periods are polynomial in the Whittaker coefficients and
supply the first normal derivatives along the lower pole-order strata.

The paper is organized as follows.
Section~\ref{section:irregular Heisenberg and BPZ} treats rank-one
irregular Heisenberg modules and the irregular BPZ equations.
Sections~\ref{section:universal irregular modules}
and~\ref{section:geometry and D modules} develop the Wakimoto
realization, commuting differential-operator actions, irregular
Whittaker modules, and their large-level classical limit.
Section~\ref{section:irregular conformal blocks} constructs the
genus-zero irregular KZ and quantum isomonodromy connections,
Section~\ref{section:twisted DS reduction} establishes meromorphically
twisted Drinfeld--Sokolov reduction, and Section~\ref{sec:ikz-bpz}
proves the irregular KZ--BPZ correspondence and constructs screening
integral solutions. Conventions, the proof of
Proposition~\ref{proposition:affine and free-field invariants}, and the
proof of the prefactor identities are collected in
Appendices~\ref{appendix:algebraic conventions}--\ref{appendix:ikz-prefactor}.

\section{Irregular Heisenberg Modules and BPZ Equations}
\label{section:irregular Heisenberg and BPZ}

In this section we recall rank-one irregular Heisenberg modules and
formulate the irregular BPZ equations that will later arise from
Drinfeld--Sokolov reduction. Specifically,
Proposition~\ref{prop:vir-heisenberg-localization} identifies the
localized rank-one irregular Heisenberg module with the localization of
the Virasoro submodule generated by its cyclic vector, and specializing
the Heisenberg character produces the irregular module at infinity in
the BPZ equation.

\subsection{Irregular Heisenberg Modules}

Fix $p\geq1$ and $\kappa\neq0$, and let $M_H^{(p)}$ be the universal
cyclic module for the rank-one Heisenberg algebra at level $2\kappa$,
with mode commutation relations
\begin{equation*}
	[a_m,a_n]=2\kappa m\delta_{m+n,0}
\end{equation*}
and cyclic vector $|I_p\rangle$ annihilated by the higher modes:
\begin{equation*}
	a_j|I_p\rangle=0,
	\qquad
	j>p.
\end{equation*}

The Virasoro algebra acts on $M_H^{(p)}$ via the modes
\begin{equation*}
	L_n
	=
	\frac{1}{4\kappa}\sum_{m\in\mathbb Z}
	\normal{a_m a_{n-m}}
	-
	\frac{\kappa-1}{2\kappa}(n+1)a_n,
\end{equation*}
with central charge
\begin{equation*}
	c=13-6(\kappa+\kappa^{-1}).
\end{equation*}
Let $M_{\mathrm{Vir}}^{(p)}:=U(\operatorname{Vir})|I_p\rangle$ denote
the Virasoro submodule generated by $|I_p\rangle$. Right multiplication
by $a_0,\ldots,a_p$ on the cyclic vector extends to an action on
$M_H^{(p)}$ that commutes with the Heisenberg modes and hence with the
Virasoro action.

Assign degree $p-m$ to $a_m$, extend this grading additively to PBW
monomials, and let $F_\bullet$ be the resulting increasing filtration.
Since any nonzero Heisenberg commutator pairs indices summing to zero,
each contraction lowers the filtration degree by $2p$, while all
creation monomials on $M_H^{(p)}$ have nonnegative degree.

\begin{proposition}
	\label{prop:vir-heisenberg-localization}
	After localization at the right action of $a_p$, the natural inclusion
	\begin{equation*}
		M_{\mathrm{Vir}}^{(p)}\cdot\mathbb C[a_p^{\pm1}]
		\longrightarrow
		M_H^{(p)}[a_p^{-1}]
	\end{equation*}
	is an isomorphism.
\end{proposition}

\begin{proof}
	Let $\bar a_m$ denote the principal symbol of $a_m$. By the PBW
	theorem, localizing at the degree-zero right action of $a_p$ yields
	\begin{equation*}
		\mathbb C[\bar a_p^{\pm1},\bar a_{p-1},\ldots,\bar a_0,
		\bar a_{-1},\bar a_{-2},\ldots]|I_p\rangle.
	\end{equation*}
	Because the linear term has strictly lower filtration
	degree, we have $\sigma_F(L_k|I_p\rangle)=\ell_k|I_p\rangle$, where
	\begin{equation*}
		\ell_k
		=
		\frac{1}{4\kappa}\sum_{m=k-p}^{p}
		\bar a_m\bar a_{k-m},
		\qquad k\leq2p.
	\end{equation*}
	For $0\leq r<p$ and $n\geq1$, the relations with $k=p+r$ and $k=p-n$
	take the triangular form
	\begin{align*}
		\ell_{p+r}
		&=
		\frac{1}{2\kappa}\bar a_p\bar a_r
		+
		\frac{1}{4\kappa}\sum_{m=r+1}^{p-1}
		\bar a_m\bar a_{p+r-m},\\
		\ell_{p-n}
		&=
		\frac{1}{2\kappa}\bar a_p\bar a_{-n}
		+
		\frac{1}{4\kappa}\sum_{m=-n+1}^{p-1}
		\bar a_m\bar a_{p-n-m}.
	\end{align*}
	Since commutators lower the filtration degree, each $L_k$ acts on the
	associated graded module by multiplication by $\ell_k$. Since
	$\kappa\ne0$, starting from $\bar a_p^{\pm1}$, these triangular
	equations recursively recover $\bar a_{p-1},\ldots,\bar a_0$ and
	subsequently $\bar a_{-1},\bar a_{-2},\ldots$. The two localized modules therefore
	have the same associated graded module, and induction on the
	nonnegative filtration degree establishes their equality.
\end{proof}

For $\chi=(\chi_0,\ldots,\chi_p)$, let $M_{H,\chi}^{(p)}$ be the
specialization of the right action with cyclic vector $|I_\chi\rangle$
satisfying
\begin{equation*}
	a_j|I_\chi\rangle=\chi_j|I_\chi\rangle,
	\qquad
	0\leq j\leq p,
\end{equation*}
and set
$M_{\mathrm{Vir},\chi}^{(p)}:=U(\operatorname{Vir})|I_\chi\rangle$.

\begin{corollary}
	If $\chi_p \neq 0$, the natural map
	\begin{equation*}
		M_{\mathrm{Vir},\chi}^{(p)}
		\longrightarrow
		M_{H,\chi}^{(p)}
	\end{equation*}
	is an isomorphism.
\end{corollary}

\begin{proof}
	Specialize the right action of $a_j$ to $\chi_j$ on the PBW basis.
	Because $\chi_p\ne0$, this specialization factors through the
	localization, and the images of Virasoro descendants multiplied on
	the right by powers of $a_p$ lie in $U(\operatorname{Vir})|I_\chi\rangle$.
	By Proposition~\ref{prop:vir-heisenberg-localization}, these images
	span $M_{H,\chi}^{(p)}$.
\end{proof}

\subsection{Irregular BPZ Equation}
\label{subsection:irregular BPZ equation}

We now take $M_{H,\chi}^{(p)}$ as the local module at the irregular
insertion, with central charge $c=13-6(\kappa+\kappa^{-1})$.

We adopt the Kac convention in which the $(1,2)$ degenerate Virasoro
primary $\Phi_{1,2}(x)$ has conformal weight and null-vector relation
\begin{equation}
	h_{1,2}
	=
	-\frac{1}{2}+\frac{3\kappa}{4},
	\qquad
	\bigl(L_{-1}^{2}-\kappa L_{-2}\bigr)|h_{1,2}\rangle
	=
	0.
	\label{equation:12 Virasoro null vector}
\end{equation}

We place ordinary Virasoro modules at distinct finite points
$y_1,\ldots,y_N$ and $M_{H,\chi}^{(p)}$ at infinity. For states $v_i$ in
the finite modules and a conformal block $\mathcal F$, set
\begin{equation*}
	\mathcal G(x)
	=
	\mathcal F
	\bigl(
	|h_{1,2}\rangle_x
	\otimes v_1\otimes\cdots\otimes v_N
	\otimes|I_\chi\rangle_\infty
	\bigr).
\end{equation*}
In the flat local coordinate at $x$, inserting $L_{-1}^{(x)}$ acts as
$\partial_x$. Deforming the contour for
$L_{-2}^{(x)}=\operatorname{Res}_{z=x}T(z)\,\dd z/(z-x)$ onto the
remaining marked points yields the Ward operator
\begin{equation}
	\mathcal H_x
	=
	\sum_{i=1}^{N}
	\sum_{n\geq-1}
	\frac{\widehat L_n^{(i)}}{(x-y_i)^{n+2}}
	+
	\sum_{n=2}^{2p}x^{n-2}\widehat L_n^{(\infty)},
	\label{equation:irregular BPZ Ward Hamiltonian}
\end{equation}
where $\widehat L_n^{(i)}$ and $\widehat L_n^{(\infty)}$ denote the
insertions of $L_n$ at $y_i$ and infinity, respectively. Smoothness
ensures that the finite-site sum terminates on each tensor of states,
while the sum at infinity terminates because $L_n|I_\chi\rangle=0$ for
$n>2p$. Whenever the state at $y_i$ is primary of weight $\Delta_i$, its
contribution reduces to
\begin{equation*}
	\frac{\Delta_i}{(x-y_i)^{2}}
	+
	\frac{1}{x-y_i}\partial_{y_i}.
\end{equation*}

Applying the null-vector relation \eqref{equation:12 Virasoro null vector}
to the conformal block produces the irregular BPZ equation
\begin{equation}
	\left(
	\partial_x^{2}-\kappa\mathcal H_x
	\right)
	\mathcal G(x)
	=
	0.
	\label{equation:irregular BPZ equation}
\end{equation}
When all finite insertions are primary states and
$\mathcal L_n^{(\infty)}$ denotes the induced operators at infinity,
this equation takes the explicit form
\begin{equation}
	\left[
	\partial_x^{2}
	-
	\kappa\sum_{i=1}^{N}
	\left(
	\frac{\Delta_i}{(x-y_i)^{2}}
	+
	\frac{1}{x-y_i}\partial_{y_i}
	\right)
	-
	\kappa\sum_{n=2}^{2p}x^{n-2}\mathcal L_n^{(\infty)}
	\right]\mathcal G
	=
	0,
	\label{equation:explicit irregular BPZ equation}
\end{equation}
in which the polynomial term encodes the Ward contribution of the
irregular insertion at infinity.

Replacing $\kappa$ by $\kappa^{-1}$ yields the dual $(2,1)$ degenerate
field, whose highest weight and null-vector relation are
\begin{equation}
	h_{2,1}
	=
	-\frac{1}{2}+\frac{3\kappa^{-1}}{4},
	\qquad
	\bigl(L_{-1}^{2}-\kappa^{-1}L_{-2}\bigr)|h_{2,1}\rangle
	=
	0,
	\label{equation:21 Virasoro null vector}
\end{equation}
so that the corresponding block satisfies
\begin{equation}
	\left(
	\partial_x^{2}-\kappa^{-1}\mathcal H_x
	\right)
	\mathcal G_{2,1}(x)
	=
	0.
	\label{equation:21 irregular BPZ equation}
\end{equation}
The irregular Heisenberg modules $M_{H,\chi}^{(p)}$ and the BPZ
equations \eqref{equation:irregular BPZ equation} and
\eqref{equation:21 irregular BPZ equation} will reappear in
Sections~\ref{section:twisted DS reduction} and~\ref{sec:ikz-bpz} as
the Drinfeld--Sokolov reduction targets of irregular affine Whittaker
modules.

\section{Universal Irregular Modules and Their Wakimoto Realization}
\label{section:universal irregular modules}

In this section we introduce the universal irregular affine module
$M^{(p)}$ and identify its base change to the regular semisimple big
cell of the Grothendieck simultaneous resolution with a universal
irregular Wakimoto module (Theorem~\ref{theorem:Wakimoto isomorphic}).
Specializing to fixed Cartan characters yields a precise isomorphism
criterion for the singular modules of Felder and Rembado
(Corollary~\ref{theorem:irregular Wakimoto isomorphism}).

Let $G$ be a connected complex simple group with Lie algebra $\mathfrak g$,
and choose opposite Borel subgroups $B_\pm=HN_\pm$ with Lie algebras
$\mathfrak b_\pm=\mathfrak h\oplus\mathfrak n_\pm$, where $H$ is a maximal
torus with Lie algebra $\mathfrak h$. The root coordinates
$\gamma_\alpha$ ($\alpha\in\Delta_+$) parametrize $N_+$, while their
cotangent momenta take values in $\mathfrak n_+^*\cong\mathfrak n_-$.
Our algebraic and free-field conventions are summarized in
Appendix~\ref{appendix:algebraic conventions}.

Fix $p\geq1$, and set
$\mathfrak I_p=z^{p+1}\mathfrak g[[z]]$,
$\mathfrak g_p=\mathfrak g[[z]]/\mathfrak I_p$, and
$G_p=G(\mathbb C[z]/z^{p+1})$. We denote by $\widehat{\mathfrak g}$ the
affine Kac--Moody algebra and by $\mathbb C_k$ the one-dimensional
module on which $\mathfrak I_p$ acts trivially and $K$ acts by the level $k$.

\begin{definition}
	The universal irregular module is
	\begin{equation*}
	M^{(p)}=U(\widehat\g)
	\otimes_{U(\mathfrak{I}_p\oplus \mathbb{C}K)}\mathbb{C}_k.
	\end{equation*}
	Equivalently, it is generated by a cyclic vector $w_p=[1 \otimes 1]$ satisfying
	\begin{equation*}
		z^{p+1}\mathfrak{g}[[z]]w_p=0.
	\end{equation*}
\end{definition}
By the PBW theorem, we have
$M^{(p)}\cong U(z^{-1}\mathfrak g[z^{-1}])\otimes U(\mathfrak g_p)$ as a left
$z^{-1}\mathfrak g[z^{-1}]$-module. The Wakimoto currents used in the
localized realization below are recorded in
Appendix~\ref{appendix:algebraic conventions}.

\subsection{The Regular Semisimple Locus}

Via the residue pairing, the spectrum of the PBW symbol algebra of
$M^{(p)}$ is identified with the space $\operatorname{Conn}^{(p)}(D^\times)$
of formal connections on $D^\times=\operatorname{Spec}\mathbb C((z))$
with pole order at most $p+1$,
\begin{equation*}
	A(z)\,\dd z
	=\left(\sum_{n=0}^{p}A_n z^{-n-1}+\sum_{n\geq1}A_{-n}z^{n-1}\right)\dd z,
	\qquad A_n\in\mathfrak g .
\end{equation*}
The Wakimoto chart lies over the locus where the leading coefficient
$A_p$ belongs to the regular semisimple locus $\mathfrak g_{\mathrm{rs}}$
of $\mathfrak g$.

Since $p\geq1$, the images of $z^p\mathfrak g$ in $\mathfrak g_p$ form
an abelian subalgebra (as $2p\geq p+1$). Moreover,
$[z^p\mathfrak g,\mathfrak I_p\oplus\mathbb C K]\subset\mathfrak I_p$,
so right multiplication on $w_p$ induces an action of
$S(\mathfrak g)=\mathcal O(\mathfrak g^*)$ on $M^{(p)}$ that commutes
with the left affine action. Let
$\mathfrak h_{\mathrm{reg}}$ be the complement of the root hyperplanes,
and let $\mathfrak h_{\mathrm{reg}}^*$ be its image under the
invariant-form identification $\mathfrak h\cong\mathfrak h^*$. By
Chevalley restriction, the square of
$\mathfrak d(h)=\prod_{\alpha\in\Delta_+}\alpha(h)$ extends to the
discriminant on $\mathfrak g^*$. Wherever this discriminant is nonzero,
choosing a Borel subalgebra containing the leading coefficient selects
a lift to the Cartan cover; the Grothendieck simultaneous resolution
implements this choice in the Wakimoto construction.

Let $\mathcal B$ be the flag variety of Borel subgroups. Our Wakimoto
conventions single out the big cell based at $B_-$,
\begin{equation*}
	\mathcal B^\circ
	=\{uB_-u^{-1}:u\in N_+\}
	\cong N_+.
\end{equation*}
The Grothendieck simultaneous resolution is
\begin{equation*}
	\widetilde{\g}^{*}
	=
	\{(\xi,B)\in\g^{*}\times\mathcal B:\xi|_{\mathfrak n_B}=0\},
\end{equation*}
where $\mathfrak n_B$ is the nilpotent radical of the Lie algebra of $B$,
equipped with the two canonical projections
\begin{align*}
	\pi:\widetilde{\mathfrak g}^{*}\longrightarrow \mathfrak g^{*},
	\qquad
	(\xi,B)\longmapsto \xi,\\
	q:\widetilde{\mathfrak g}^{*}\longrightarrow \mathcal B,
	\qquad
	(\xi,B)\longmapsto B.
\end{align*}
Setting $\widetilde{\g}^{*,\circ}:=q^{-1}(\mathcal B^\circ)$, we denote
the preimage of the regular semisimple locus over the big cell by
\begin{equation*}
	\widetilde{\g}_{\mathrm{rs}}^{*,\circ}
	=\pi^{-1}\bigl((\g^*)_{\mathrm{rs}}\bigr)\cap q^{-1}(\mathcal B^\circ).
\end{equation*}
Over the big cell, there is a trivialization
\begin{equation}
	\label{equation:Grothendieck big cell trivialization}
	\begin{aligned}
	&	\Psi:
	N_{+}\times \mathfrak n_-^\perp
	\longrightarrow
	\widetilde{\mathfrak g}^{*,\circ},\\
	&\Psi(u,\eta)
	=
	\left(
	\operatorname{Ad}_{u}^{*}\eta,\,
		uB_-u^{-1}
	\right),
	\end{aligned}
\end{equation}
where $\eta\in\mathfrak n_-^\perp\subset\mathfrak g^*$ and
$\operatorname{Ad}_{u}^{*}$ is the coadjoint action of
Appendix~\ref{appendix:algebraic conventions}.
In \eqref{equation:Grothendieck big cell trivialization}, $u$ denotes
the group element independently of coordinates, whereas the Wakimoto
coordinates use the negative exponential parametrization
\begin{equation*}
	u_{\mathrm W}(\gamma)
	=
	\exp\left(-\sum_{\alpha\in\Delta_+}\gamma_\alpha e_\alpha\right),
\end{equation*}
so that $\gamma_\alpha$ is the negative of the usual positive
exponential coordinate. For $\mathfrak g=\mathfrak{sl}_{2}$, the
invariant-form identification allows us to write
\begin{equation*}
	\eta=\frac{a}{2}h+\beta f,
\end{equation*}
for which the pullbacks of $F_x(\xi)=\langle\xi,x\rangle$ along
$(u,\eta)\mapsto\operatorname{Ad}_u^*\eta$ take the finite-dimensional
Wakimoto form
\begin{equation*}
	F_e=\beta,
	\qquad
	F_h=a-2\gamma\beta,
	\qquad
	F_f=a\gamma-\gamma^{2}\beta.
\end{equation*}
In general, the invariant form identifies $\mathfrak n_-^\perp$ with
$\mathfrak b_-$ and hence with $\mathfrak h^*\oplus\mathfrak n_+^*$; on
the regular semisimple locus, this yields
\begin{equation}
	\label{equation:finite version of free field realization}
  \mathcal{O}\left(
  \widetilde{\mathfrak g}_{\mathrm{rs}}^{*,\circ}
  \right)
  \cong
  \mathcal{O}(N_+)
  \otimes
  \mathcal{O}(\mathfrak n_+^*)
  \otimes
  \mathcal{O}\left(\mathfrak h_{\mathrm{reg}}^*\right)
  \cong
  \mathcal{O}(T^*N_+)
  \otimes
  \mathcal{O}\left(\mathfrak h_{\mathrm{reg}}^*\right).
\end{equation}

\begin{definition}
	The regular semisimple localization of the universal irregular module is
	\begin{equation*}
		M^{(p)}_{\mathrm{reg}}=M^{(p)}\otimes_{\mathcal{O}(\g^*)}\mathcal{O}\left(
		\widetilde{\mathfrak g}_{\mathrm{rs}}^{*,\circ}
		\right).
	\end{equation*}
	By \eqref{equation:finite version of free field realization}, this
	base change adjoins the commuting coordinates $a_p$, $\gamma_0$,
	and $\beta_p$ and inverts $\mathfrak d(a_p)$.
\end{definition}

\subsection{Universal Wakimoto Module}

Throughout the remainder of the paper, $M_H^{(p)}$ denotes the Cartan
Heisenberg module for $\g$, of which the rank-one module in
Section~\ref{section:irregular Heisenberg and BPZ} is the
$\mathfrak{sl}_2$ special case (with $(h\mid h)=2$).

Let $M^{(p)}_{\beta\gamma}$ be the $\beta\gamma$-module induced from a
cyclic vector $|I_p\rangle_{\beta\gamma}$ satisfying
\begin{align*}
	&\beta_{\nu,n} |I_p\rangle_{\beta\gamma}=0, \qquad n \geq p+1,\\
	&\gamma_{\nu,n} |I_p\rangle_{\beta\gamma}=0, \qquad n>0,
\end{align*}
and let $M_H^{(p)}$ be the Cartan Heisenberg module induced from a
cyclic vector $|I_p\rangle_H$ satisfying
\begin{equation*}
	a_{i,n}|I_p\rangle_H=0, \qquad n \geq p+1.
\end{equation*}
We set $v_p=|I_p\rangle_H\otimes|I_p\rangle_{\beta\gamma}$.

\begin{definition}
	The universal irregular Wakimoto module is
	$W^{(p)}=M_H^{(p)}\otimes M^{(p)}_{\beta\gamma}$.
\end{definition}
From the annihilation conditions and the free-field formulas in
Appendix~\ref{appendix:algebraic conventions}, we obtain
$e_{\alpha,n}v_p=h_{i,n}v_p=f_{\alpha,n}v_p=0$ for $n\geq p+1$, and
\begin{equation}
	\label{equation:top Wakimoto action}
	\begin{aligned}
		e_{\alpha,p}v_p&=
		\left(
		\beta_{\alpha,p}+
		\sum_{\substack{\nu\in\Delta_+\\ \nu>\alpha}}
		P_{\nu}^{\alpha}(\gamma_{*,0})\,
		\beta_{\nu,p}
		\right)v_p,\\
		h_{i,p}v_{p}&=
		\left(
		a_{i,p}-\sum_{\nu \in \Delta_+}\nu(h_i)\gamma_{\nu,0}\beta_{\nu,p}
		\right)v_p,\\
		f_{\alpha,p}v_p&=
		\left(
		\sum_{\nu\in\Delta_+}
		Q_{\nu}^{\alpha}(\gamma_{*,0})\,\beta_{\nu,p}
		+
		a_p(h_\alpha)\gamma_{\alpha,0}
		+
		\sum_{i=1}^{\ell}
		a_{i,p}R_i^{\alpha}(\gamma_{*,0})
		\right)v_p.
	\end{aligned}
\end{equation}
At mode $p$, the commuting coordinates $\beta_{\alpha,p}$,
$\gamma_{\alpha,0}$, and $a_{i,p}=a_p(h_i)$ ($a_p\in\mathfrak h^*$)
reproduce the finite-dimensional Wakimoto formulas
\cite[Sec.~5.2]{Frenkel2007}, and the regular semisimple condition is
the nonvanishing of $a_p(h_\alpha)$ for every $\alpha\in\Delta_+$.

\begin{example}
	For $\mathfrak{sl}_2$, these formulas specialize to
	\begin{align*}
	&	e_p v_p=\beta_p v_p,\\
	&	h_p v_p
		=
		\left(
		a_p-2\gamma_0\beta_p
		\right)v_p,\\
	&	f_p v_p
		=
		\left(
		a_p\gamma_0-\gamma_0^2\beta_p
		\right)v_p,
	\end{align*}
	with discriminant
	\begin{equation*}
		\mathfrak d(a_p)^{2}=F_h^{2}+4F_eF_f=a_p^{2}\neq0.
	\end{equation*}
\end{example}

\begin{definition}
	The regular semisimple localization of the universal irregular Wakimoto module is
	\begin{equation*}
		W^{(p)}_{\mathrm{reg}}
		=
		M_{H,\mathrm{reg}}^{(p)}\otimes M^{(p)}_{\beta\gamma},
	\end{equation*}
	where
	\begin{equation*}
		M_{H,\mathrm{reg}}^{(p)}
		=
		M_H^{(p)}
		\otimes_{\mathcal O(\mathfrak h^{*})}
		\mathcal O(\mathfrak h_{\mathrm{reg}}^{*}),
	\end{equation*}
	and the tensor product over $\mathcal O(\mathfrak h^*)$ is taken with
	respect to right multiplication by $a_{i,p}$ on the Heisenberg cyclic
	vector.
\end{definition}

By \eqref{equation:finite version of free field realization}, the
homomorphism $M^{(p)}\to W^{(p)}$ determined by $w_p\mapsto v_p$
extends to the localized modules.

\begin{theorem}
	\label{theorem:Wakimoto isomorphic}
	The induced map $\wp:M^{(p)}_{\mathrm{reg}}\to W^{(p)}_{\mathrm{reg}}$
	is an isomorphism of left $\widehat{\mathfrak g}$-modules.
\end{theorem}
\begin{proof}
	We follow the PBW filtration strategy of
	\cite[Secs.~3.5--3.8]{Fedorov2010}. First, the finite-dimensional
	isomorphism \eqref{equation:finite version of free field realization}
	identifies the coefficient rings as follows:
	\begin{equation*}
		\mathcal O\left(\widetilde{\mathfrak g}_{\mathrm{rs}}^{*,\circ}\right)
		\cong
		\mathcal O(T^*N_+)
		\otimes
		\mathcal O(\mathfrak h_{\mathrm{reg}}^*).
	\end{equation*}
	Choose a total order on the positive roots together with the induced
	PBW order, and define an increasing filtration $I$ on
	$M_{\mathrm{reg}}^{(p)}$ by
	\begin{equation*}
		I(e_{\alpha,n})=I(h_{i,n})=I(f_{\alpha,n})=p-n,
	\end{equation*}
	and on $W_{\mathrm{reg}}^{(p)}$ by
	\begin{equation*}
		I(\beta_{\alpha,n})=I(a_{i,n})=p-n,
		\qquad
		I(\gamma_{\alpha,n})=-n.
	\end{equation*}
	On the free-field side, the coefficient-ring generators
	$\beta_{\alpha,p}$, $\gamma_{\alpha,0}$, and $a_{i,p}$ all have degree
	zero. Extending $I$ additively to ordered PBW monomials produces
	exhaustive, separated filtrations bounded from below. By the
	free-field formulas, $\wp$ preserves these filtrations, while
	normal-ordering contractions and terms containing $\partial_z\gamma$
	have strictly smaller degree and therefore drop out of the principal
	symbols.

	To describe the associated graded map, set
	\begin{equation*}
		\widetilde{\operatorname{Conn}}_{\mathrm{rs}}^{(p),\circ}
		:=
		\operatorname{Conn}^{(p)}(D^\times)
		\mathop{\times}_{\mathfrak g^*}
		\widetilde{\mathfrak g}_{\mathrm{rs}}^{*,\circ},
	\end{equation*}
	where $\operatorname{Conn}^{(p)}(D^\times)\to\mathfrak g^*$ extracts
	the leading coefficient, and define
	\begin{equation*}
		\begin{split}
		\mathcal W_{\mathrm{rs}}^{(p)}
		&:=N_+[[z]]\times\widetilde{\mathfrak b}_{-,\mathrm{rs}}^{*,(p)},\\
		\widetilde{\mathfrak b}_{-,\mathrm{rs}}^{*,(p)}
		&:=\left\{
		B(z)\,\dd z=\sum_{m\geq-p-1}B_m z^m\,\dd z:
		B_m\in\mathfrak n_-^\perp,\
		\operatorname{pr}_{\mathfrak h^*}(B_{-p-1})
		\in\mathfrak h_{\mathrm{reg}}^*
		\right\}.
		\end{split}
	\end{equation*}
	In the negative exponential coordinates
	$u(z)=u_{\mathrm W}(\bar{\gamma}(z))$, the canonical momenta are given by
	\begin{equation*}
		\bar{\beta}_{\alpha}(z)
		=
		-\left\langle
		B(z),
		u(z)^{-1}
		\frac{\partial u(z)}{\partial\bar{\gamma}_{\alpha}(z)}
		\right\rangle,
	\end{equation*}
	which is the unitriangular change of coordinates used in
	Lemma~\ref{lemma:cotangent chart on local orbit}. Placing the
	degree-zero modes in the coefficient ring, the PBW theorem yields
	\begin{equation*}
		\operatorname{gr}M_{\mathrm{reg}}^{(p)}
		\cong
		\mathcal O\left(
		\widetilde{\operatorname{Conn}}_{\mathrm{rs}}^{(p),\circ}
		\right),
		\qquad
		\operatorname{gr}W_{\mathrm{reg}}^{(p)}
		\cong
		\mathcal O\left(\mathcal W_{\mathrm{rs}}^{(p)}\right),
	\end{equation*}
	where functions on the formal jet spaces depend on finitely many
	coefficients. Because the principal symbols of the free-field
	expressions coincide with the classical moment-map formulas,
	$\operatorname{gr}\wp$ is the pullback along
	\begin{equation*}
		\begin{aligned}
		\Phi^{(p)}:\mathcal W_{\mathrm{rs}}^{(p)}
		&\longrightarrow
		\widetilde{\operatorname{Conn}}_{\mathrm{rs}}^{(p),\circ},\\
		(u(z),B(z)\,\dd z)
		&\longmapsto
		\left(
		\operatorname{Ad}_{u(z)}^*B(z)\,\dd z,
		u(0)B_-u(0)^{-1}
		\right).
		\end{aligned}
	\end{equation*}
	The leading-coefficient component of $\Phi^{(p)}$ is the isomorphism
	\eqref{equation:Grothendieck big cell trivialization}, which uniquely
	determines $u_0:=u(0)$ and $B_{-p-1}$. Write
	\begin{equation*}
		u(z)=u_0\exp\left(u_1z+u_2z^2+\cdots\right),
		\qquad u_j\in\mathfrak n_+,
	\end{equation*}
	and assume inductively that $u_1,\ldots,u_{r-1}$ and the
	corresponding coefficients of $B(z)$ have been determined. After
	conjugation by $u_0^{-1}$, the coefficient of $z^{-p-1+r}$ in
	$\operatorname{Ad}_{u(z)}^*B(z)$ takes the form
	\begin{equation*}
		B_{-p-1+r}
		+
		\operatorname{ad}_{u_r}^*B_{-p-1}
		+
		P_r,
	\end{equation*}
	where $P_r$ depends only on previously determined coefficients.
	Projecting to $\mathfrak g^*/\mathfrak n_-^\perp$ to solve for $u_r$
	gives the linear map
	\begin{equation*}
		\mathfrak n_+
		\longrightarrow
		\mathfrak g^*/\mathfrak n_-^\perp,
		\qquad
		x\longmapsto
		\operatorname{pr}\left(\operatorname{ad}_x^*B_{-p-1}\right),
	\end{equation*}
	which is triangular in root height with diagonal entries
	$-\operatorname{pr}_{\mathfrak h^*}(B_{-p-1})(h_\alpha)$ when evaluated
	on $f_\alpha$ ($\alpha\in\Delta_+$), and is therefore invertible on
	$\mathfrak h_{\mathrm{reg}}^*$. The $\mathfrak n_-^\perp$-component
	then uniquely determines $B_{-p-1+r}$. Since this recursion inverts
	only the functions $\operatorname{pr}_{\mathfrak h^*}(B_{-p-1})(h_\alpha)$,
	it furnishes a regular inverse to $\Phi^{(p)}$ on the regular
	semisimple locus. Consequently, $\operatorname{gr}\wp=(\Phi^{(p)})^*$
	is an isomorphism, and induction on filtration degree shows that $\wp$
	itself is an isomorphism.
\end{proof}

The same filtration yields a PBW description of the nonnegative-current
submodule, which we refer to as the \emph{top} of the irregular module.
\begin{lemma}
	\label{lemma:PBW and free field decomposition}
	Let $\mathcal L_{\mathrm{reg}}^{(p)}$ be the free-field top spanned
	over the degree-zero coefficient ring by the ordered monomials in
	\begin{equation*}
		a_{i,r},\qquad
		\beta_{\alpha,r},\qquad
		\gamma_{\alpha,r-p},
		\qquad 0\leq r\leq p.
	\end{equation*}
	Then $\mathcal L_{\mathrm{reg}}^{(p)}$ is $\mathfrak g_p$-stable. Setting
	$U(\mathfrak g_p)_{\mathrm{reg}}:=
	U(\mathfrak g_p)\otimes_{S(z^p\mathfrak g)}
	\mathcal O(\widetilde{\mathfrak g}_{\mathrm{rs}}^{*,\circ})$,
	there are vector-space identifications
	\begin{equation*}
		M_{\mathrm{reg}}^{(p)}
		\cong
		U\!\left(z^{-1}\mathfrak g[z^{-1}]\right)
		\otimes
		\mathcal L_{\mathrm{reg}}^{(p)},
		\qquad
		\mathcal L_{\mathrm{reg}}^{(p)}
		\cong
		U(\mathfrak g_p)_{\mathrm{reg}}.
	\end{equation*}
	In particular, the ordered monomials in the negative affine modes
	and positive-degree top variables form a basis over the right
	degree-zero coefficient ring.
\end{lemma}

\begin{proof}
	By the PBW theorem,
	\begin{equation*}
		M_{\mathrm{reg}}^{(p)}
		\cong
		U\!\left(z^{-1}\mathfrak g[z^{-1}]\right)
		\otimes
		U(\mathfrak g_p)_{\mathrm{reg}}.
	\end{equation*}
	Equipping $U(\mathfrak g_p)$ with the filtration $I$ from
	Theorem~\ref{theorem:Wakimoto isomorphic}, namely
	$\deg(xz^r)=p-r$ for $x\in\mathfrak g$ and $0\leq r\leq p$, we have
	$\operatorname{gr}U(\mathfrak g_p)\cong S(\mathfrak g_p)$, and hence
	after base change,
	\begin{equation*}
		\operatorname{gr}U(\mathfrak g_p)_{\mathrm{reg}}
		\cong
		S(\mathfrak g_p)
		\otimes_{S(z^p\mathfrak g)}
		\mathcal{O}\left(
		\widetilde{\mathfrak g}_{\mathrm{rs}}^{*,\circ}
		\right).
	\end{equation*}

	Assigning the corresponding degrees
	\begin{equation*}
		\deg a_{i,r}
		=
		\deg\beta_{\alpha,r}
		=
		\deg\gamma_{\alpha,r-p}
		=
		p-r
	\end{equation*}
	to the free-field variables, one checks directly that the nonnegative
	currents preserve the span $\mathcal L_{\mathrm{reg}}^{(p)}$. Indeed,
	after normal ordering, every positive $\gamma$-mode annihilates the top,
	a positive $\beta$-mode can contract only with its matching
	$\gamma$-mode therein, and the Heisenberg modes preserve the same
	span. By the same index bounds, $\mathfrak I_p$ annihilates
	$\mathcal L_{\mathrm{reg}}^{(p)}$. The associated graded map on the
	top is the pullback by $\Phi^{(p)}$ restricted to $u(z)\bmod z^{p+1}$
	and the polar jet of $B(z)$, which is inverted by running the
	recursion of Theorem~\ref{theorem:Wakimoto isomorphic} through
	step $p$. Induction on filtration degree then establishes the stated
	PBW decomposition.
\end{proof}

\subsection{Irregular Modules of Felder and Rembado}

The singular modules of Felder and Rembado \cite{Felder2023} arise
as fixed-character specializations of the universal irregular module.
Let $\mathfrak{S}_p=(\mathfrak{b}_+[[z]]+z^{p+1}\mathfrak{g}[[z]])
\oplus\mathbb C K$ and
$\mathfrak h_p=\mathfrak h[[z]]/z^{p+1}\mathfrak h[[z]]$. Since
\begin{equation*}
	[\mathfrak{S}_p,\mathfrak{S}_p]=\mathfrak{n}_+[[z]]+z^{p+1} \mathfrak{g}[[z]],
	\qquad
	\mathfrak{S}_p^{(\mathrm{ab})}\cong \mathfrak{h}_p \oplus \mathbb{C} K,
\end{equation*}
a character $\chi\in\mathfrak h_p^*$ together with the level $k$
determines a one-dimensional representation $\mathbb C_\chi$ of
$\mathfrak S_p$.
\begin{definition}
	The rank-$p$ irregular module with character $\chi$ is
	\begin{equation*}
		M_{\chi}^{(p)}=U(\widehat\g)\otimes_{U(\mathfrak{S}_p)} \mathbb{C}_\chi.
	\end{equation*}
	Equivalently, it is generated by a cyclic vector
	$w_{\chi}=[1\otimes1]$ satisfying
	\begin{align*}
		&	z^{p+1}\mathfrak{g}[[z]]w_{\chi}
		=0
		=\mathfrak{n}_+[[z]]w_{\chi},\\
		&	hz^{n}w_{\chi}=\chi_{n}(h)w_{\chi},
		\qquad
		0\leq n\leq p.
	\end{align*}
	The integer $p$ is called the Poincar\'e rank; for $p=0$, we write $M_\chi$.
\end{definition}

Under the residue pairing, the polar slice consists of coefficients
$A_n\in\mathfrak n_+^\perp\cong\mathfrak b_+$ for $0\leq n\leq p$
with Cartan components fixed by $\chi$, while the holomorphic
coefficients remain unrestricted.

Let $M_{\beta\gamma}$ be the $\beta\gamma$-module generated by the
standard vacuum vector $|0\rangle_{\beta\gamma}$ satisfying
\begin{align*}
	\beta_{\nu,n} |0\rangle_{\beta\gamma}=0, \qquad n \geq 0,\\
	\gamma_{\nu,n}|0\rangle_{\beta\gamma}=0, \qquad n>0.
\end{align*}
Similarly, let $M_{H,\chi}^{(p)}$ be the irregular Heisenberg module
induced from a cyclic vector $|\chi\rangle_H$ satisfying
\begin{align*}
	&a_{i,n}|\chi\rangle_H=\chi_n(h_i)|\chi\rangle_H, \qquad 0 \leq n \leq p,\\
	&a_{i,n}|\chi\rangle_H=0, \qquad n \geq p+1,
\end{align*}
and set $v_\chi=|\chi\rangle_H\otimes|0\rangle_{\beta\gamma}$.

\begin{definition}
	The irregular Wakimoto module with character $\chi$ is
	$W_{\chi}^{(p)}=M_{H,\chi}^{(p)}\otimes M_{\beta\gamma}$; for $p=0$,
	we write $W_\chi$.
\end{definition}
In $W_\chi^{(p)}$, the cyclic vector carries zero $\beta$-character and
Cartan character $\chi$; for regular $\chi_p$, these modules coincide
with the right-character specializations of
Subsection~\ref{subsection:commuting differential operators}.
The Wakimoto currents act on $v_\chi$ as follows:
\begin{align}
	&e_{\alpha,n}v_{\chi}=0,\qquad n\geq0,\notag\\
	&h_{i,n}v_{\chi}=\chi_n(h_i)v_{\chi},\qquad 0\leq n\leq p,\notag\\
	&f_{\alpha,n}v_{\chi}=0, \qquad n \geq p+1,\notag\\
	&f_{\alpha,p}v_{\chi}=\left[
	\chi_p(h_\alpha)\gamma_{\alpha,0}
	+
	\sum_{i=1}^{\ell}\chi_p(h_i)\,R_i^\alpha(\gamma_{*,0})
	\right]v_\chi,
	\label{equation:falpha n}\\
	&f_{i,n}v_\chi=\sum_{r=n}^{p}\chi_r(h_i)\gamma_{\alpha_i,n-r}v_\chi,
	\qquad 0\leq n\leq p.\notag
\end{align}
These relations determine a $\widehat{\mathfrak g}$-module homomorphism
$\wp:M^{(p)}_\chi\to W_\chi^{(p)}$. For $p\geq1$, the universal symbol
map yields an exact isomorphism criterion at fixed character.
\begin{corollary}
	\label{theorem:irregular Wakimoto isomorphism}
	For $p\geq1$, the map $\wp:M^{(p)}_\chi\to W^{(p)}_\chi$ is an
	isomorphism if and only if $\chi_p$ is regular semisimple,
	equivalently $\chi_p(h_\alpha)\neq0$ for every $\alpha\in\Delta_+$.
\end{corollary}
\begin{proof}
	We equip both modules with the filtrations of
	Theorem~\ref{theorem:Wakimoto isomorphic}. The fixed character values
	$\chi_n(h_i)$ for $0\leq n<p$ vanish in the associated graded, whereas
	$\chi_p(h_i)$ is retained in degree zero. By the PBW theorem, the
	symbol map restricts $\Phi^{(p)}$ to the slice where the polar part of
	$B(z)\,\dd z$ is $\chi_p z^{-p-1}\,\dd z$ and the holomorphic part
	takes values in $\mathfrak b_-$. On the target side, the polar part of
	$A(z)\,\dd z$ takes values in $\mathfrak b_+$ with Cartan component
	$\chi_p z^{-p-1}\,\dd z$. Given a polar jet in this slice, regularity
	of $\chi_p$ uniquely determines $u(z)\bmod z^{p+1}$ by eliminating
	the positive-root coefficients in increasing jet order, and the
	recursion of Theorem~\ref{theorem:Wakimoto isomorphic} recovers the
	remaining coefficients of $u(z)$ and $B(z)$. This inverts the symbol
	map, so induction on the PBW filtration yields the isomorphism $\wp$.

	Conversely, suppose $\chi_p$ is singular, and choose a positive root
	$\alpha$ of minimal height satisfying $\chi_p(h_\alpha)=0$. By
	Appendix~\ref{appendix:algebraic conventions}, every monomial of
	$R_i^\alpha$ has root weight $\alpha$ and polynomial degree at least
	two; hence every monomial in
	\begin{equation*}
		\sum_{i=1}^{\ell}\chi_p(h_i)R_i^\alpha(\gamma_{*,0})
	\end{equation*}
	involves only variables $\gamma_{\beta,0}$ with
	$\operatorname{ht}(\beta)<\operatorname{ht}(\alpha)$, for which
	minimality implies $\chi_p(h_\beta)\neq0$. Since $p\geq1$, the top
	modes in \eqref{equation:falpha n} act by multiplication on
	$\mathbb C[\gamma_{\beta,0}:\beta\in\Delta_+]v_\chi$. Applying these
	formulas in increasing root height expresses the displayed polynomial
	on $v_\chi$ as $S_\alpha v_\chi$, where $S_\alpha$ is a polynomial in
	the modes $f_{\beta,p}$ of strictly smaller root height.
	Equation~\eqref{equation:falpha n} then yields
	\begin{equation*}
		\wp\left(
		\left(f_{\alpha,p}-S_\alpha\right)w_\chi
		\right)
		=0.
	\end{equation*}
	Because the top modes commute on the cyclic vector, $S_\alpha w_\chi$
	is a linear combination of PBW monomials in modes of strictly smaller
	root height; by the PBW theorem, $(f_{\alpha,p}-S_\alpha)w_\chi$ is
	therefore a nonzero element of $\ker\wp$.
\end{proof}

\begin{remark}
	In contrast to the irregular case $p\geq1$, for $p=0$ the Verma
	module $M_\chi$ and the Wakimoto module $W_\chi$ have equal
	characters under the standard highest-weight grading, so $\wp$ is
	an isomorphism whenever $M_\chi$ is irreducible. By the
	Kac--Kazhdan criterion \cite{Kac1979}, this holds whenever
	$2(\widehat{\lambda}+\widehat{\rho}\mid\alpha)\neq m(\alpha\mid\alpha)$
	for all positive affine roots $\alpha\in\widehat{\Delta}_+$ and
	$m\in\mathbb Z_{>0}$, where $\widehat\lambda$ is the affine weight
	determined by $\chi_0$ and $k$ and $\widehat\rho$ denotes the affine
	Weyl vector.
\end{remark}

\begin{example}
	For $\mathfrak g=\mathfrak{sl}_2$, abbreviating $\chi_j=\chi_j(h)$,
	we obtain
	\begin{equation*}
		f_pv_\chi=\chi_p\gamma_0v_\chi,\qquad
		f_{p-1}v_\chi=(\chi_p\gamma_{-1}+\chi_{p-1}\gamma_0)v_\chi.
	\end{equation*}
	At $\chi_p=0$, the vector $f_p w_\chi$ lies in $\ker\wp$, illustrating
	the rank-one case of the regularity criterion in
	Corollary~\ref{theorem:irregular Wakimoto isomorphism}.
\end{example}

\section{Geometry and \texorpdfstring{$D$}{D}-Module Structure}
\label{section:geometry and D modules}

In this section we exploit the Wakimoto isomorphism to construct
differential-operator actions commuting with the affine currents and
to define irregular Whittaker modules. In the large-level classical
limit, the symbols of these operators furnish Darboux coordinates on
local coadjoint-orbit charts together with momenta conjugate to the
irregular-type parameters.

\subsection{\texorpdfstring{$D$}{D}-Module Structure}
\label{subsection:commuting differential operators}

Identifying $M^{(p)}_{\mathrm{reg}}$ with $W^{(p)}_{\mathrm{reg}}$ via
Theorem~\ref{theorem:Wakimoto isomorphic} and assuming $\kappa\ne0$,
let $\mathcal A$ be the free-field mode algebra and let
$\mathcal J_p\subset\mathcal A$ be the left ideal generated by
\begin{equation*}
	\begin{aligned}
		&\beta_{\nu,n},\qquad n>p,\\
		&\gamma_{\nu,n},\qquad n>0,\\
		&a_{i,n},\qquad n>p.
	\end{aligned}
\end{equation*}

\begin{proposition}
	\label{proposition:affine and free-field invariants}
	The affine and free-field invariant spaces coincide:
	\begin{equation*}
		\bigl(W^{(p)}_{\mathrm{reg}}\bigr)^{\mathfrak I_p}
		=
		\bigl(W^{(p)}_{\mathrm{reg}}\bigr)^{\mathcal J_p}.
	\end{equation*}
\end{proposition}

The proof of Proposition~\ref{proposition:affine and free-field invariants}
is given in Appendix~\ref{appendix:affine and free-field invariants}.

The modes listed below commute with the generators of $\mathcal J_p$, so
right multiplication on representatives descends to the induced
free-field module. The commutators of the negative Cartan modes
$a_{i,-p}$ with the coefficient algebra $\mathcal O(\mathfrak h^*)$
define constant-coefficient derivations; these extend to
$\mathcal O(\mathfrak h_{\mathrm{reg}}^*)$ by the quotient rule, and
hence the right mode action extends to the localization. This right
action commutes with all left free-field modes
and hence with the affine currents. Evaluation at $v_p$ identifies the
resulting localized right mode algebra $\mathcal A_{p,\mathrm{reg}}$, as
a vector space, with the common invariant space in
Proposition~\ref{proposition:affine and free-field invariants}. Note
that right multiplication reverses products when viewed as left
endomorphisms; we retain the commutator conventions of the free-field
mode algebra from Appendix~\ref{appendix:algebraic conventions}.

The surviving modes are
\begin{equation*}
	\begin{aligned}
		&\beta_{\nu,n}, &&\qquad 0\leq n\leq p,\\
		&\gamma_{\nu,-n}, &&\qquad 0\leq n\leq p,\\
		&a_{i,n}, &&\qquad -p\leq n\leq p.
	\end{aligned}
\end{equation*}
The $\beta\gamma$ commutation relations
\begin{equation*}
	[\beta_{\nu,n},\gamma_{\mu,-m}]=\delta_{\nu,\mu}\delta_{n,m},
	\qquad \nu \in \Delta_+,\quad 0\leq n,m\leq p,
\end{equation*}
generate $D(\prod_{n=0}^{p}\mathfrak{n}_{+})$. The Heisenberg
commutation relations
\begin{equation*}
	[a_{i,n},a_{j,-m}]
	=
	n\kappa(h_i\mid h_j)\delta_{n,m},
	\qquad 1\leq n,m\leq p,
\end{equation*}
generate the differential-operator algebra
\begin{equation*}
	D\left(
	\prod_{n=1}^{p-1}\mathfrak h^*
	\times
	\mathfrak h_{\mathrm{reg}}^*
	\right),
\end{equation*}
where the last factor corresponds to $n=p$. Finally, the zero modes $a_{i,0}$
generate the central coefficient algebra $\mathcal O(\mathfrak h^*)$.
Thus the $\widehat\g$-action on $M^{(p)}_{\mathrm{reg}}$ commutes with
a right action of
\begin{equation*}
	\mathcal A_{p,\mathrm{reg}}
	=
	D\left(
	\prod_{n=0}^{p}\mathfrak n_+
	\times
	\prod_{n=1}^{p-1}\mathfrak h^*
	\times
	\mathfrak h_{\mathrm{reg}}^*
	\right)
	\otimes
	\mathcal O(\mathfrak h^*).
\end{equation*}
Setting
\begin{equation*}
	N_{+,p}
	:=N_+\bigl(\mathbb C[z]/z^{p+1}\bigr),
\end{equation*}
the negative exponential coordinates of
\eqref{equation:Grothendieck big cell trivialization} identify $N_{+,p}$
with $\prod_{n=0}^{p}\mathfrak n_+$. Let
$D(N_{+,p})=\Gamma(N_{+,p},\mathcal D_{N_{+,p}})$ denote the algebra of
global sections of the sheaf $\mathcal D_{N_{+,p}}$ of differential
operators. Because the generators $\beta_{\alpha,n}$ and
$\gamma_{\alpha,-n}$ ($0\leq n\leq p$) preserve the normally ordered
span $\mathcal L_{\mathrm{reg}}^{(p)}$ of
Lemma~\ref{lemma:PBW and free field decomposition}, the right
$D(N_{+,p})$-action restricts to this top. The right Cartan modes
$a_{i,n}$ ($0\leq n\leq p$) likewise preserve it, and their eigenvalues
encode the formal residue and irregular type as explained in
Subsection~\ref{subsection:classical isomonodromy Hamiltonians}.

Recall that the abelianization of $\mathfrak n_+[[z]]$ is
$\bigoplus_{i=1}^{\ell}\mathfrak g_{\alpha_i}[[z]]$, and the same
description in terms of simple-root spaces holds for both the truncated
algebra $\mathfrak n_+[[z]]/z^{p+1}\mathfrak n_+[[z]]$ and the loop
algebra $\mathfrak n_+((z))$. Throughout the paper, we reserve $\varphi$
for a Whittaker character, $\chi$ for a Heisenberg character, and $\psi$
for a meromorphic Drinfeld--Sokolov character.

\begin{definition}
	\label{definition:universal irregular Whittaker module}
	Let $\varphi$ be a character
	\begin{equation*}
		\varphi:
		\mathfrak n_+[[z]]/z^{p+1}\mathfrak n_+[[z]]
		\longrightarrow
		\C,
		\qquad
		\varphi_{i,n}:=\varphi(e_{i}z^{n}),
		\quad
		1\leq i\leq\ell,
		\quad
		0\leq n\leq p,
	\end{equation*}
	and set
	\begin{equation*}
		\varphi_{i}(z)=\sum_{n=0}^{p}\varphi_{i,n}z^{-n-1},
		\qquad
		\varphi(z):=\bigl(\varphi_{i}(z)\bigr)_{i=1}^{\ell}.
	\end{equation*}
	Write $\varphi_{\alpha,n}=\varphi_{i,n}$ for $\alpha=\alpha_i$ and
	$\varphi_{\alpha,n}=0$ for any nonsimple positive root $\alpha$.
	The universal irregular Whittaker module is defined as
	\begin{equation*}
		\mathrm{Wh}^{(p)}_{\varphi}=M^{(p)}_{\mathrm{reg}}/\sum_{\substack{0\leq n\leq p\\ \alpha\in \Delta_{+}}}M^{(p)}_{\mathrm{reg}}(\beta_{\alpha,n}-\varphi_{\alpha,n}).
	\end{equation*}
	Denote by $w_\varphi$ the image of the cyclic vector. Left and right
	actions of $\beta_{\alpha,n}$ agree on $w_\varphi$, and every
	correction term $P_\nu^\alpha(\gamma)\beta_\nu$ involves a nonsimple
	root $\nu$, so the Wakimoto formulas yield
	$e_{\alpha,n}w_\varphi=\varphi_{\alpha,n}w_\varphi$ for $n\geq0$
	(with $\varphi_{\alpha,n}=0$ for $n>p$). For
	$\chi\in\mathfrak h_p^*$ with regular semisimple $\chi_p$, imposing
	the Cartan eigenvalues gives
	\begin{equation*}
		\mathrm{Wh}^{(p)}_{\varphi,\chi}
		=
		\mathrm{Wh}^{(p)}_{\varphi}
		\bigg/
		\sum_{\substack{1\leq i\leq\ell\\0\leq n\leq p}}
		\mathrm{Wh}^{(p)}_{\varphi}\bigl(a_{i,n}-\chi_n(h_i)\bigr).
	\end{equation*}
	We denote the corresponding Wakimoto quotients by
	$W^{(p)}_{\varphi}$ and $W^{(p)}_{\varphi,\chi}$, respectively.
\end{definition}
The Wakimoto isomorphism identifies $\mathrm{Wh}^{(p)}_{\varphi,\chi}$
with $W^{(p)}_{\varphi,\chi}$. More generally, fixing the nonnegative
Cartan modes leaves a right $D(N_{+,p})$-action that can be paired with
any coherent left $\mathcal D_{N_{+,p}}$-module $\mathcal M$: its
irregular top module is
\begin{equation}
	\mathscr L_\chi^{(p)}(\mathcal M)
	:=
	\left(
		\mathcal L_{\mathrm{reg}}^{(p)}
	\bigg/
	\sum_{\substack{1\leq i\leq\ell\\0\leq n\leq p}}
		\mathcal L_{\mathrm{reg}}^{(p)}
	\bigl(a_{i,n}-\chi_n(h_i)\bigr)
	\right)
	\otimes_{D(N_{+,p})}\Gamma(N_{+,p},\mathcal M),
	\label{equation:irregular top module from D module}
\end{equation}
on which the action of $\mathfrak g[[z]]$ factors through $\mathfrak g_p$.
The associated affine irregular module is
\begin{equation}
	\begin{aligned}
	\mathscr H_\chi(\mathcal M)
	&:=
	U(\widehat\g)
	\otimes_{U(\mathfrak g[[z]]\oplus\mathbb CK)}
	\mathscr L_\chi^{(p)}(\mathcal M)\\
	&\cong
	U\!\left(z^{-1}\mathfrak g[z^{-1}]\right)
	\otimes
	\mathscr L_\chi^{(p)}(\mathcal M),
	\end{aligned}
	\label{equation:affine module induced from irregular top}
\end{equation}
which, by Lemma~\ref{lemma:PBW and free field decomposition}, admits
the equivalent presentation
\begin{equation*}
	\mathscr H_\chi(\mathcal M)
	\cong
	\left(
	M^{(p)}_{\mathrm{reg}}
	\bigg/
	\sum_{\substack{1\leq i\leq\ell\\0\leq n\leq p}}
	M^{(p)}_{\mathrm{reg}}
	\bigl(a_{i,n}-\chi_n(h_i)\bigr)
	\right)
	\otimes_{D(N_{+,p})}\Gamma(N_{+,p},\mathcal M),
\end{equation*}
which under the Wakimoto isomorphism of
Theorem~\ref{theorem:Wakimoto isomorphic} factors as
\begin{equation}
	\mathscr H_\chi(\mathcal M)
	\cong
	M_{H,\chi}^{(p)}
	\otimes
	\Bigl(
	M_{\beta\gamma}^{(p)}
	\otimes_{D(N_{+,p})}\Gamma(N_{+,p},\mathcal M)
	\Bigr).
	\label{equation:Wakimoto factorization of irregular module}
\end{equation}

\subsection{Classical Limit and Isomonodromy Hamiltonians}
\label{subsection:classical isomonodromy Hamiltonians}

We now identify the large-level Poisson symbol algebra of the
commuting right mode algebra $\mathcal A_{p,\mathrm{reg}}$ with the
big-cell local connection quotient. The $\beta\gamma$ symbols furnish
Darboux coordinates on local coadjoint orbits, whereas the symbols of
the normalized negative Heisenberg modes yield local momenta whose
pullbacks generate isomonodromic deformations at fixed marked points.
These momenta will be quantized in
Subsection~\ref{subsection:irregular type connection on covacua}, and
the resulting Ward operators for $\mathfrak{sl}_2$ will be computed in
Subsection~\ref{subsection:ikz-affine}.

Consider Cartan-valued formal normal-form data
\begin{equation*}
	C
	=\left(\sum_{n=0}^{p}C_n z^{-n-1}\right)\dd z,
	\qquad
	C_n\in\mathfrak h,
	\qquad
	C_p\in\mathfrak h_{\mathrm{reg}},
\end{equation*}
where $C_{\mathrm{irr}}:=\sum_{n=1}^{p}C_n z^{-n-1}\,\dd z=\dd Q$ is
the irregular part, determined by the irregular type
$Q=\sum_{n=1}^{p}Q_n z^{-n}$, and $C_0$ is the formal residue. In the
standard formal normal form $\widehat\nabla=\dd+C$ with
$C=\dd Q+\Lambda\,\dd z/z$ \cite{Boalch2001,Boalch2014}, we have
$C_0=\Lambda$ and $C_n=-nQ_n$ ($1\leq n\leq p$); because
$C_p\in\mathfrak h_{\mathrm{reg}}$, the centralizer of $Q$ in $G$ is the
maximal torus $H$, and the formal monodromy is $\exp(-2\pi\mathrm i C_0)$. Identifying $\mathfrak h$ with
$\mathfrak h^*$ via the invariant form yields the Heisenberg character
\begin{equation*}
	\chi_n(h)=(C_n\mid h),
	\qquad
	h\in\mathfrak h,
	\qquad
	0\leq n\leq p,
\end{equation*}
so that the zero mode $a_{i,0}$ encodes the formal-residue component
$\chi_0(h_i)$, while $a_{i,n}$ ($1\leq n\leq p$) encodes the
irregular-type coefficient $\chi_n(h_i)$. Fixing $C$ determines the
local coadjoint orbit $\mathcal O_C:=G_p\cdot C\subset\mathfrak g_p^*$
equipped with its residue Kirillov--Kostant--Souriau (KKS) form
$\omega_C$.

Let $B_{-,p}:=B_-(\mathbb C[z]/z^{p+1})$,
$N_{-,p}:=N_-(\mathbb C[z]/z^{p+1})$, and
$\mathfrak n_{+,p}:=\operatorname{Lie}(N_{+,p})$. The big-cell
locus determined by $B_-$ is
\begin{equation*}
	\mathcal O_C^{\circ}
	:=
	\left\{
		\operatorname{Ad}_u^*(C+\lambda)
		\;\middle|\;
		u\in N_{+,p},\ 
		\lambda\in\mathfrak n_{+,p}^*
	\right\}
	\subset\mathcal O_C.
\end{equation*}

\begin{lemma}
	\label{lemma:cotangent chart on local orbit}
	In the left trivialization
	$T^*N_{+,p}=N_{+,p}\times\mathfrak n_{+,p}^*$, the map
	\begin{equation}
		\Phi_C:T^*N_{+,p}\longrightarrow\mathcal O_C^{\circ},
		\qquad
		\Phi_C(u,\lambda)=\operatorname{Ad}_u^*(C+\lambda)
		\label{equation:cotangent chart on local orbit}
	\end{equation}
	is an isomorphism onto $\mathcal O_C^{\circ}$ that pulls back
	the residue KKS form to the canonical cotangent symplectic form:
	\begin{equation}
		\label{equation:beta gamma Boalch root symplectic form}
		\Phi_C^*\omega_C
		=\dd\vartheta
		=\sum_{\alpha\in\Delta_+}\sum_{n=0}^{p}
		\dd\beta_{\alpha,n}\wedge\dd\gamma_{\alpha,-n},
		\qquad
		\vartheta
		:=-\bigl\langle\lambda,u^{-1}\dd u\bigr\rangle_{\mathrm{res}},
	\end{equation}
	where $\gamma_{\alpha,-n}$ are the negative exponential coordinates
	on $N_{+,p}$ from \eqref{equation:Grothendieck big cell trivialization}
	and $\beta_{\alpha,n}$ are the dual cotangent momenta.
\end{lemma}

\begin{proof}
	Because $C_p\in\mathfrak h_{\mathrm{reg}}$, solving in increasing
	jet order shows that $N_{-,p}$ acts simply transitively on
	$C+\mathfrak n_{+,p}^*$, thereby identifying $C+\mathfrak n_{+,p}^*$
	with $B_{-,p}/H_p$. Since $H_p=H(\mathbb C[z]/z^{p+1})$ is the
	stabilizer of $C$ in $G_p$, the associated bundle
	$G_p\times_{B_{-,p}}(C+\mathfrak n_{+,p}^*)$ is isomorphic to
	$\mathcal O_C$, and restricting to the big cell
	$N_{+,p}B_{-,p}/B_{-,p}$ yields the isomorphism $\Phi_C$.

	Writing tangent vectors as $v_i=(a_i,\dot\lambda_i)$ with
	$a_i=u^{-1}\delta_i u\in\mathfrak n_{+,p}$ and using the
	$N_{-,p}$-action to realize $\dot\lambda_i$ as coadjoint tangent
	vectors, we obtain from the Maurer--Cartan equation
	\begin{equation*}
		\dd\vartheta(v_1,v_2)
		=-\bigl\langle\dot\lambda_1,a_2\bigr\rangle_{\mathrm{res}}
		+\bigl\langle\dot\lambda_2,a_1\bigr\rangle_{\mathrm{res}}
		+\bigl\langle\lambda,[a_1,a_2]\bigr\rangle_{\mathrm{res}}.
	\end{equation*}
	This matches the residue KKS form because $C+\lambda$ annihilates
	$\mathfrak n_{-,p}$ and $C$ annihilates
	$[\mathfrak n_{+,p},\mathfrak n_{+,p}]$. In the negative
	exponential coordinates $u_{\mathrm W}(\gamma)=\exp(-X(\gamma))$ with
	$X(\gamma)=\sum_{\alpha,n}\gamma_{\alpha,-n}e_\alpha z^n$, the
	unitriangular basis
	$E^{\mathrm W}_{\alpha,n}(\gamma)
	:=-u_{\mathrm W}^{-1}\partial_{\gamma_{\alpha,-n}}u_{\mathrm W}$
	defines the dual momenta
	$\beta_{\alpha,n}:=\langle\lambda,E^{\mathrm W}_{\alpha,n}(\gamma)\rangle_{\mathrm{res}}$,
	so that $\vartheta=\sum_{\alpha,n}\beta_{\alpha,n}\,\dd\gamma_{\alpha,-n}$
	and taking $\dd\vartheta$ yields
	\eqref{equation:beta gamma Boalch root symplectic form}.
\end{proof}

In particular, the $\beta\gamma$ Weyl algebra $D(N_{+,p})$ quantizes the
Darboux coordinates on $\mathcal O_C^\circ\cong T^*N_{+,p}$. To
incorporate the holomorphic modes and the affine cocycle, we consider the
classical Wakimoto gauge map on full connections
$\nabla=\dd+A(z)\,\dd z$ \cite{DeBoerFeher1997},
\begin{equation}
	A(z)=\operatorname{Ad}_{u(z)}B(z)-(\partial_z u(z))u(z)^{-1},
	\qquad u(z)\in N_+[[z]],\qquad B(z)\in\mathfrak b_-((z)),
	\label{equation:adapted Wakimoto B minus representative}
\end{equation}
whose logarithmic derivative term is holomorphic and therefore drops out
of the polar chart \eqref{equation:cotangent chart on local orbit}.

Following \cite[Sec.~16.3.2]{FrenkelBenZvi2004} and
\cite[Sec.~2.6]{Fedorov2010}, we rescale the affine modes by
$\widetilde x_m=x_m/k$ and the free-field modes by
$\widetilde\beta_{\alpha,m}=\beta_{\alpha,m}/k$ and
$\widetilde a_{i,m}=a_{i,m}/k$, leaving the $\gamma$ modes unscaled.
In the resulting algebra over $\mathbb C[[k^{-1}]]$,
\begin{equation*}
	[\widetilde x_m,\widetilde y_n]
	=\frac{1}{k}\bigl(\widetilde{[x,y]}_{m+n}
	         +m(x\mid y)\delta_{m+n,0}\bigr).
\end{equation*}
Denote by $\operatorname{gr}_{k^{-1}}$ the specialization at
$k^{-1}=0$, which is a commutative algebra equipped with the Poisson
bracket $k[\ ,\ ]\bmod k^{-1}$, and write $\sigma$ for the symbol of the
rescaled version of a current or oscillator mode. In this limit,
$\chi_n(h_i)$ is the normalized eigenvalue of $a_{i,n}/k$, and because
$\kappa/k=1+h^\vee/k$, the leading Heisenberg bracket has level one.
Setting
\begin{equation*}
	G_{\mathfrak I_p}=\exp(z^{p+1}\mathfrak g[[z]]),
\end{equation*}
the zero fiber of the moment map for $\mathfrak I_p$ restricts the pole
order to at most $p+1$; we form the corresponding Hamiltonian reduction
on the regular semisimple Grothendieck chart.

\begin{proposition}
	\label{proposition:classical local connection quotient}
	On the regular semisimple big cell, the large-level symbol map yields
	an isomorphism of Poisson algebras
	\begin{equation}
		\operatorname{gr}_{k^{-1}}
		\left(\mathcal A_{p,\mathrm{reg}}\right)
		\cong
		\mathcal O
		\left(
			\widetilde{\operatorname{Conn}}_{\mathrm{rs}}^{(p),\circ}
			\mathbin{/\!\!/}
			G_{\mathfrak I_p}
		\right),
		\label{equation:classical local connection quotient}
	\end{equation}
	where $\mathcal A_{p,\mathrm{reg}}$ is the localized right mode
	algebra of Subsection~\ref{subsection:commuting differential operators}
	and the left-hand side carries the Poisson bracket induced by the
	free-field commutators. Under this isomorphism, the symbols of
	\begin{equation*}
		\beta_{\alpha,n},
		\qquad
		\gamma_{\alpha,-n},
		\qquad
		0\leq n\leq p,
	\end{equation*}
	coincide with the Darboux coordinates of
	Lemma~\ref{lemma:cotangent chart on local orbit}, while the positive
	Heisenberg symbols recover the irregular-type coordinates
	\begin{equation*}
		\sigma(a_{i,n})
		=
		\chi_n(h_i)
		=
		(C_n\mid h_i),
		\qquad
		1\leq n\leq p.
	\end{equation*}
	Letting $(\eta^{ij})$ denote the inverse of the Gram matrix
	$((h_i\mid h_j))$, the normalized negative modes
	\begin{equation}
		P_n^i:=\frac{1}{n\kappa}\sum_{j=1}^{\ell}\eta^{ij}a_{j,-n},
		\qquad 1\leq i\leq\ell,\quad 1\leq n\leq p,
		\label{equation:normalized Heisenberg momentum}
	\end{equation}
	are regular in the rescaled algebra at $k^{-1}=0$, and their symbols
	supply the conjugate momenta satisfying
	\begin{equation}
		\{\sigma(P_n^i),\chi_m(h_j)\}
		=-\delta_{n,m}\delta^i_j,\qquad 1\leq m\leq p.
		\label{equation:classical Heisenberg Darboux bracket}
	\end{equation}
	Finally, the symbol of $a_{i,0}$ is the central formal-residue
	coordinate $\chi_0(h_i)$.
\end{proposition}

\begin{proof}
	The large-level gauge map \eqref{equation:adapted Wakimoto B minus representative}
	is inverted by the same coefficient recursion as for $\Phi^{(p)}$ in
	Theorem~\ref{theorem:Wakimoto isomorphic}. At order $z^{-p-1+r}$, the
	derivative term depends only on coefficients of $u$ through order
	$r-p$, leaving the linear equation for the $r$-th coefficient
	unchanged.

	Decompose $B(z)=a(z)+b_-(z)$ with $a(z)\in\mathfrak h((z))$ and
	$b_-(z)\in\mathfrak n_-((z))$. The polar jet uniquely determines
	$u\bmod z^{p+1}$ and the polar part of $B$. For any
	$g\in G_{\mathfrak I_p}$, the big-cell factorization $gu=u_g b_g$
	satisfies $b_g\in B_-[[z]]$ with $b_g=1+O(z^{p+1})$, so the induced
	gauge transformation shifts the Cartan component of $B$ by a
	logarithmic derivative starting at order $z^p$. Consequently, the
	Cartan coefficients through order $z^{p-1}$ are gauge invariant. With
	the polar jet fixed, a gauge transformation in
	$N_+[[z]]\cap G_{\mathfrak I_p}$ aligns the higher coefficients of
	$u$. Because $\operatorname{ad}_{a_p}$ is invertible on
	$\mathfrak n_-$, a gauge transformation in
	$N_-[[z]]\cap G_{\mathfrak I_p}$ recursively eliminates the remaining
	negative-root holomorphic coefficients. Finally,
	$H[[z]]\cap G_{\mathfrak I_p}$ removes all Cartan terms of order at
	least $p$. The polar and retained Cartan
	coefficients therefore furnish a regular chart on the quotient.

	These coordinate functions are realized by the free-field modes
	preserving the common invariant space in
	Proposition~\ref{proposition:affine and free-field invariants}. In
	free-field coordinates, the moment-map constraints set
	$\gamma_{\alpha,n}=0$ ($n>0$) and $\beta_{\alpha,n}=a_{i,n}=0$
	($n>p$). Since the surviving symbols Poisson commute with these
	constraints, their ambient brackets directly induce the reduced
	Poisson brackets. Specifically, the first-order commutator of the
	rescaled $\beta\gamma$ modes reproduces the bracket of
	\eqref{equation:beta gamma Boalch root symplectic form}, while for
	the Cartan modes the relation
	$[P_n^i,a_{j,m}]=-\delta_{n,m}\delta^i_j$ ($m>0$) yields
	\eqref{equation:classical Heisenberg Darboux bracket} upon evaluating
	$k[P_n^i,\widetilde a_{j,m}]$ at $k^{-1}=0$, and all mixed brackets
	vanish.
\end{proof}

Fixing the opposite Borel $B_-$, let $G_{p+1}^{N_-}$ be the preimage
of $N_{-,p}$ under $G[[z]]\to G_p$, and set
\begin{equation*}
	\mathcal Q^\circ
	:=\widetilde{\operatorname{Conn}}_{\mathrm{rs}}^{(p),\circ}
	  \mathbin{/\!\!/}G_{\mathfrak I_p},\qquad
	\mathcal Q_{\mathrm F}
	:=\operatorname{Conn}_{p+1}^{B_-}(D^\times)/G_{p+1}^{N_-},
\end{equation*}
where $\operatorname{Conn}_{p+1}^{B_-}(D^\times)$ denotes connections
with regular semisimple leading term and polar part in $\mathfrak b_-$.
The factorization \eqref{equation:adapted Wakimoto B minus representative}
induces the projection
\begin{equation}
	\rho_{\mathrm F}:\mathcal Q^\circ\longrightarrow\mathcal Q_{\mathrm F},
	\qquad [A]\longmapsto[B].
	\label{equation:Fedorov quotient as Wakimoto projection}
\end{equation}
Let $\mathrm{IT}_{N_-}$ denote the local component of Fedorov's Poisson
map from the moduli space with unipotent level structures to
$\mathcal Q_{\mathrm F}$ \cite[Theorem~2(a)]{Fedorov2006}, and retain
the index ranges of \eqref{equation:normalized Heisenberg momentum}.
\begin{proposition}
	\label{proposition:negative Heisenberg modes are isomonodromy Hamiltonians}
	The map $\rho_{\mathrm F}$ of \eqref{equation:Fedorov quotient as Wakimoto projection}
	is Poisson and, in the coordinates of
	\eqref{equation:classical local connection quotient}, coincides with
	the second projection in the product decomposition
	\begin{equation}
		\mathcal Q^{\circ}
		\cong
		T^*N_{+,p}
		\times
		\mathcal Q_{\mathrm F}.
		\label{equation:Wakimoto root and Fedorov Cartan product}
	\end{equation}
	For every $i$ and $n$, there exists
	$\overline P_n^i\in\mathcal O(\mathcal Q_{\mathrm F})$ such that
	$\sigma(P_n^i)=\rho_{\mathrm F}^*\overline P_n^i$. Moreover,
	\begin{equation*}
		H_n^i
		:=
		\mathrm{IT}_{N_-}^*\overline P_n^i
	\end{equation*}
	is an isomonodromy Hamiltonian at fixed marked points satisfying
	\begin{equation}
		X_{H_n^i}\bigl(\chi_m(h_j)\bigr)
		=
		-\delta_{n,m}\delta_j^i,
		\label{equation:negative Heisenberg isomonodromy projection}
	\end{equation}
	and the projections of the Hamiltonian vector fields $X_{H_n^i}$ form
	a basis of the tangent space to the space of irregular-type parameters.
\end{proposition}

\begin{proof}
	The $N_{-,p}$-moment map is the restriction of the polar covector to
	$\mathfrak n_{-,p}$, whose zero fiber consists of polar parts in
	$\mathfrak b_-$. In \eqref{equation:cotangent chart on local orbit},
	setting $u=1$ selects the component of this fiber carrying the
	specified Cartan lift, while the $N_{-,p}$-action removes the
	negative-root polar coefficients. On the adapted Borel representative,
	any gauge transformation $g\in N_-[[z]]$ preserves the Cartan
	component of $B$, since the $\mathfrak h$-projection of
	$\operatorname{Ad}_g B-(\partial_zg)g^{-1}$ agrees with that of $B$.
	Regularity of the leading coefficient allows recursive elimination of
	the negative-root part, and the Cartan gauge group starting in degree
	$p+1$ removes all terms of order $z^p$ and higher. This yields the
	Cartan representative of \cite[Proposition~5]{Fedorov2006}, whose
	coefficients in the notation of \cite[Eq.~(24)]{Fedorov2006} are
	\begin{equation*}
		\alpha_{n+1}=a_n\quad(0\leq n\leq p),\qquad
		\beta^{\mathrm F}_{n-1}=a_{-n}\quad(1\leq n\leq p),
	\end{equation*}
	where $a_n\in\mathfrak h$ denotes the coefficient in
	$a(z)=\sum_n a_nz^{-n-1}$ under the invariant-form identification.
	Because the $\beta\gamma$ symbols parametrize the cotangent factor
	and have vanishing mixed brackets with the Cartan coordinates, we
	obtain \eqref{equation:Wakimoto root and Fedorov Cartan product}; in
	particular, $\rho_{\mathrm F}$ is Poisson and $\sigma(P_n^i)$ descends
	to $\overline P_n^i$.

	Fedorov's theorem identifies the Hamiltonian vector fields of these
	pullbacks with monodromy-preserving deformations at fixed marked
	points on the moduli space with unipotent level structures. By
	Poisson functoriality and
	\eqref{equation:classical Heisenberg Darboux bracket}, we deduce
	\eqref{equation:negative Heisenberg isomonodromy projection}, so that
	$-H_n^i$ generates the lift of $\partial_{\chi_n(h_i)}$. The
	level-structure directions are described in \cite[Sec.~7.1]{Fedorov2006}.
\end{proof}

\section{Irregular Conformal Blocks and Their Flat Connections}
\label{section:irregular conformal blocks}

In this section we show that genus-zero Ward coinvariants carry
compatible flat connections in both the marked-point and irregular-type
directions. Throughout, we assume noncritical level $\kappa=k+h^\vee\neq0$
and work on the trivial $G$-bundle over
$\Sigma=\mathbb P^1$, using the local coordinates $z_a=x-p_a$ at finite
points $p_a\in\mathbb A^1$ and $z_\infty=x^{-1}$ at infinity.

\subsection{Irregular Conformal Blocks}

We first take all insertions to lie at finite points. For each $p_a$ of
Poincar\'e rank $r_a\geq1$, fix a Cartan formal normal form
$C^{(a)}=\bigl(\sum_{n=0}^{r_a}C_n^{(a)}z_a^{-n-1}\bigr)\dd z_a$ with
$C_{r_a}^{(a)}\in\mathfrak h_{\mathrm{reg}}$ and associated Heisenberg
character $\chi_n^a(h)=(C_n^{(a)}\mid h)$ ($0\leq n\leq r_a$) as in
Subsection~\ref{subsection:classical isomonodromy Hamiltonians}.
Writing $\mathcal O_a:=\mathcal O_{C^{(a)}}$ and
$N_{+,r_a}:=N_+(\mathbb C[z_a]/z_a^{r_a+1})$, the map $\Phi_{C^{(a)}}$
of \eqref{equation:cotangent chart on local orbit} identifies the
big-cell locus $\mathcal O_a^\circ$ with $T^*N_{+,r_a}$, whose cotangent
coordinates are quantized by the $\beta\gamma$ Weyl algebra. A coherent
left $\mathcal D_{N_{+,r_a}}$-module $\mathcal M_a$ (with characteristic
variety $\operatorname{Char}(\mathcal M_a)\subset T^*N_{+,r_a}$),
together with $\chi^a$, determines the $\mathfrak g_{r_a}$-module
$\mathscr L_a:=\mathscr L_{\chi^a}^{(r_a)}(\mathcal M_a)$ of
\eqref{equation:irregular top module from D module} and the induced
affine module $\mathscr H_{\chi^a}(\mathcal M_a)$ of
\eqref{equation:affine module induced from irregular top}.

For a tame point ($r_a=0$), we take $\mathscr L_a$ to be a chosen
$\g$-module on which $z_a\g[[z_a]]$ acts trivially, and denote the
induced affine module \eqref{equation:affine module induced from irregular top}
by the same symbol $\mathscr H_{\chi^a}(\mathcal M_a)$; the
irregular-type parameters are attached only to sites with $r_a\geq1$.

Following the standard coinvariant construction of conformal blocks
\cite[Ch.~2]{Kumar2021}, we write $\vec p=(p_a)_{a=1}^s$,
$\vec{\mathcal M}=(\mathcal M_a)_{a=1}^s$, and
$\vec\chi=(\chi^a)_{a=1}^s$, and set
\begin{equation*}
	\mathscr H(\vec{\mathcal M},\vec\chi)
	:=\bigotimes_{a=1}^s\mathscr H_{\chi^a}(\mathcal M_a),
	\qquad
	\mathfrak g_{\mathrm{out}}
	:=\mathfrak g\otimes
	  \mathcal O\bigl(\mathbb P^1\setminus\{p_1,\ldots,p_s\}\bigr).
\end{equation*}
For a global current $x[f]=x\otimes f$, let $f_{p_a}$ denote the Laurent
expansion of $f$ at $p_a$; its diagonal action on the tensor product is
\begin{equation*}
	x[f](v_1\otimes\cdots\otimes v_s)
	=
	\sum_{a=1}^s
	v_1\otimes\cdots\otimes x[f_{p_a}]v_a\otimes\cdots\otimes v_s.
\end{equation*}

\begin{definition}
	The space of irregular covacua is
	\begin{equation*}
		\mathscr V_{\mathbb P^1}
		(\vec p,\vec{\mathcal M},\vec\chi)
		:=
		\mathscr H(\vec{\mathcal M},\vec\chi)
		\big/
		\g_{\mathrm{out}}\mathscr H(\vec{\mathcal M},\vec\chi),
	\end{equation*}
	and the space of irregular conformal blocks is its dual,
	\begin{equation*}
		\mathscr V_{\mathbb P^1}^\dagger
		(\vec p,\vec{\mathcal M},\vec\chi)
		:=
		\operatorname{Hom}_{\g_{\mathrm{out}}}
		\bigl(\mathscr H(\vec{\mathcal M},\vec\chi),\mathbb C\bigr).
	\end{equation*}
\end{definition}

To obtain the induced-module presentation, consider the multipoint
affine Lie algebra with common central element $K$,
\begin{equation*}
	\widehat\g^{(s)}
	:=
	\bigoplus_{a=1}^s\g\otimes\mathbb C((z_a))\oplus\mathbb CK,
\end{equation*}
equipped with the bracket
\begin{equation*}
	\left[
	\sum_{a=1}^s x_a[f_a],
	\sum_{a=1}^s y_a[g_a]
	\right]
	=
	\sum_{a=1}^s[x_a,y_a][f_a g_a]
	+
	\sum_{a=1}^s(x_a\mid y_a)
	\res_{p_a}(g_a\dd f_a)K,
\end{equation*}
where $(\,\cdot\mid\cdot\,)$ is the invariant form used to define the
level. Let
\begin{equation*}
	\widehat{\mathfrak p}^{(s)}
	:=
	\bigoplus_{a=1}^s\g\otimes\mathbb C[[z_a]]\oplus\mathbb CK.
\end{equation*}
Tensoring \eqref{equation:affine module induced from irregular top}
over the marked points yields
\begin{equation*}
	\mathscr H(\vec{\mathcal M},\vec\chi)
	\cong
	U\!\left(\widehat\g^{(s)}\right)
	\otimes_{U(\widehat{\mathfrak p}^{(s)})}
	\bigotimes_{a=1}^{s}\mathscr L_a.
\end{equation*}
By the residue theorem, Laurent expansion defines a Lie algebra
embedding of $\mathfrak g_{\mathrm{out}}$ into $\widehat\g^{(s)}$, and
the vanishing of $H^1(\mathbb P^1,\mathcal O_{\mathbb P^1})$ produces
the short exact sequence of vector spaces
\begin{equation*}
	0
	\longrightarrow\g
	\longrightarrow
	\widehat{\mathfrak p}^{(s)}\oplus\g_{\mathrm{out}}
	\longrightarrow
	\widehat\g^{(s)}
	\longrightarrow0,
\end{equation*}
where the intersection of $\widehat{\mathfrak p}^{(s)}$ and
$\g_{\mathrm{out}}$ inside $\widehat\g^{(s)}$ is the diagonal copy of
$\g$. The PBW theorem therefore yields the $\g_{\mathrm{out}}$-module
isomorphism
\begin{equation*}
	\begin{aligned}
	\mathscr H(\vec{\mathcal M},\vec\chi)
	&\cong
	\operatorname{Ind}_{\g}^{\g_{\mathrm{out}}}
	\left(\bigotimes_{a=1}^{s}\mathscr L_a\right)\\
	&:=
	U(\g_{\mathrm{out}})
	\otimes_{U(\g)}
	\bigotimes_{a=1}^{s}\mathscr L_a,
	\end{aligned}
\end{equation*}
with $\g$ acting diagonally on $\bigotimes_{a=1}^{s}\mathscr L_a$.
Passing to $\g_{\mathrm{out}}$-coinvariants gives
\begin{equation*}
	\mathscr V_{\mathbb P^1}
	(\vec p,\vec{\mathcal M},\vec\chi)
	\cong
	\left(
	\bigotimes_{a=1}^{s}\mathscr L_a
	\right)
	\big/
	\g\left(
		\bigotimes_{a=1}^{s}\mathscr L_a
	\right).
\end{equation*}

\paragraph{Classical symplectic reduction.}
This coinvariant quotient is the Lie-algebra counterpart of the
genus-zero wild de Rham moduli space on the trivial bundle
$E_0=\mathbb P^1\times G$ \cite{Boalch2001}. With effective divisor
$D=\sum_{a=1}^{s}(r_a+1)p_a$, a connection with poles bounded by $D$ is
represented globally by $\nabla=\dd+A$ with
$A\in H^0(\mathbb P^1,\g\otimes K_{\mathbb P^1}(D))$ (transforming as
$A_\infty(z_\infty)=-z_\infty^{-2}A(z_\infty^{-1})$ at infinity if
$\infty\in|D|$). For the classical comparison, choose a
coadjoint orbit $\mathcal O_a\subset\mathfrak g^*$ at each tame point.
Under the residue pairing, a tuple of local principal parts
$A^{(a)}\in\mathcal O_a\subset\mathfrak g_{r_a}^*$ arises from such a
global one-form if and only if the residues sum to zero:
\begin{equation}
	\mu_{\mathrm{diag}}
	\bigl((A^{(a)})_{a=1}^{s}\bigr)
	:=
	\sum_{a=1}^{s}\operatorname{Res}_{z_a=0}A^{(a)}
	=0,
	\label{equation:diagonal residue moment map}
\end{equation}
where each residue is taken in its own local coordinate. Writing
$\mathbf C$ for the irregular normal forms together with the chosen
tame orbits, quotienting by the remaining constant gauge
transformations yields the symplectic reduction
\begin{equation}
	\mathcal M_{\mathrm{dR}}^{\mathrm{triv}}(\mathbf C)
	=\left(\prod_{a=1}^{s}\mathcal O_a\right)\mathbin{/\!\!/}_{0}G.
	\label{equation:trivial bundle de Rham reduction}
\end{equation}
The reduction carries the reduced product residue KKS form. For every
irregular factor, Lemma~\ref{lemma:cotangent chart on local orbit} gives
$\mathcal O_a^\circ\cong T^*N_{+,r_a}$; the same description holds at a
tame point provided that its residue is regular semisimple.

\subsection{Irregular KZ Equation}
\label{subsection:irregular KZ connection}

Let $S$ be the configuration space of $s$ distinct ordered points in
$\mathbb A^1$. Using the local coordinates $z_a=x-p_a$, we set
\begin{equation*}
	\mathscr H_S
	:=
	\mathcal O_S\otimes\mathscr H(\vec{\mathcal M},\vec\chi),
	\qquad
	\mathscr V_S
	:=
	\mathscr H_S
	\big/
	\g_{\mathrm{out},S}\mathscr H_S,
\end{equation*}
where $\g_{\mathrm{out},S}$ denotes the family of rational global
currents with poles at the moving points, whose Laurent action on the
tensor product is well defined by the residue theorem. A flat
connection on $\mathscr V_S$ is a left $\mathcal D_S$-module structure,
specified in coordinates by commuting first-order operators satisfying
the Leibniz rule over $\mathcal O_S$.

Since varying $p_a$ at fixed $x$ induces the local vector field
$-\partial_{z_a}$, the Sugawara action defines
\begin{equation}
	\nabla_{\partial_{p_a}}[v]
	=
	[\partial_{p_a}v+L_{-1}^{(a)}v],
	\qquad
	(\nabla_{\partial_{p_a}}^\dagger\mathcal F)(v)
	=
	\partial_{p_a}\mathcal F(v)-\mathcal F(L_{-1}^{(a)}v),
	\label{equation:marked point connection on irregular blocks}
\end{equation}
where $v$ is taken to be constant in the chosen local trivialization in
the dual formula. As $p_a$ moves, the identity
$[L_{-1},x[f]]=-x[\partial_{z_a}f]$ cancels the derivative of the
Laurent expansion of any fixed global current. By the Leibniz rule,
$\partial_{p_a}+L_{-1}^{(a)}$ preserves the Ward submodule. Since
these operators commute on the tensor product, they descend to
commuting operators on the quotient.

We also allow an insertion of Poincar\'e rank $r_\infty\geq0$ at the
fixed point $\infty$ with coordinate $z_\infty=x^{-1}$, top module
$\mathscr L_\infty:=\mathscr L_{\chi^\infty}^{(r_\infty)}(\mathcal M_\infty)$,
and induced factor $\mathscr H_{\chi^\infty}(\mathcal M_\infty)$. For
$r_\infty=0$, $\mathscr L_\infty$ is a tame top; taking the tame vacuum
recovers the finite-point setting by propagation of vacua. In defining covacua, we
then use the tensor product
$\mathscr H(\vec{\mathcal M},\vec\chi)\otimes\mathscr H_{\chi^\infty}(\mathcal M_\infty)$
together with global currents having poles at $p_1,\ldots,p_s,\infty$.
Let $(u_c)_c$ and $(u^c)_c$ be the dual bases of $\g$ in
Appendix~\ref{appendix:algebraic conventions}, and set
\begin{equation*}
	\Omega_{mn}^{(ab)}
	:=
	\sum_c
	\bigl(u^c z_a^m\bigr)^{(a)}
	\bigl(u_c z_b^n\bigr)^{(b)},
	\qquad
	\Omega_{mn}^{(a\infty)}
	:=
	\sum_c
	\bigl(u^c z_a^m\bigr)^{(a)}
	\bigl(u_c z_\infty^n\bigr)^{(\infty)},
\end{equation*}
for $0\leq m\leq r_a$ and $0\leq n\leq r_b$ (respectively $0\leq n\leq r_\infty$).

\begin{proposition}
	\label{proposition:irregular KZ with insertion at infinity}
	For $v\in\bigl(\bigotimes_{b=1}^{s}\mathscr L_b\bigr)\otimes\mathscr L_\infty$,
	the marked-point connection in the top-module presentation is
	\begin{equation}
		\nabla_{\partial_{p_a}}
		=
		\partial_{p_a}+\mathcal H_{a,\infty}^{\mathrm{irr}},
		\qquad
		(\nabla_{\partial_{p_a}}^\dagger\mathcal F)(v)
		=
		\partial_{p_a}\mathcal F(v)
		-
		\mathcal F(\mathcal H_{a,\infty}^{\mathrm{irr}}v),
		\label{equation:irregular KZ connection with infinity}
	\end{equation}
	where $[L_{-1}^{(a)}v]=[\mathcal H_{a,\infty}^{\mathrm{irr}}v]$ and
	\begin{align}
		\mathcal H_{a,\infty}^{\mathrm{irr}}
		={}&
		\frac{1}{\kappa}
		\sum_{b\neq a}
		\sum_{m=0}^{r_a}\sum_{n=0}^{r_b}
		(-1)^m\binom{m+n}{n}
		\frac{\Omega_{mn}^{(ab)}}
		{(p_a-p_b)^{m+n+1}}
		\notag\\
		&-
		\frac{1}{\kappa}
		\sum_{\substack{0\leq m\leq r_a\\
		0\leq n,\ m+n+1\leq r_\infty}}
		\binom{m+n}{n}p_a^n
		\Omega_{m,m+n+1}^{(a\infty)}.
		\label{equation:irregular KZ Hamiltonian with infinity}
	\end{align}
	In particular, for $r_\infty=0$ the second sum vanishes (reducing to
	the ordinary KZ Hamiltonian $\kappa^{-1}\sum_{b\neq a}\Omega_{00}^{(ab)}/(p_a-p_b)$
	when all $r_a=0$). If all finite insertions are tame and $r_\infty=1$, then
	\begin{equation}
		\mathcal H_{a,\infty}^{\mathrm{irr}}
		=
		\frac{1}{\kappa}
		\left(
		\sum_{b\neq a}
		\frac{\Omega_{00}^{(ab)}}{p_a-p_b}
		-
		\Omega_{01}^{(a\infty)}
		\right).
		\label{equation:rank one infinity KZ Hamiltonian}
	\end{equation}
\end{proposition}

\begin{proof}
	Because $z_a^{r_a+1}\g[[z_a]]$ annihilates $\mathscr L_a$, the normally
	ordered Sugawara translation operator truncates to
	\begin{equation}
		L_{-1}^{(a)}v
		=
		\frac{1}{\kappa}
		\sum_{m=0}^{r_a}\sum_c
		\bigl(u_c z_a^{-m-1}\bigr)^{(a)}
		\bigl(u^c z_a^m\bigr)^{(a)}v.
		\label{equation:finite Sugawara translation}
	\end{equation}
	Expanding $z_a^{-m-1}=(x-p_a)^{-m-1}$ around $p_b$ ($b\neq a$) and at
	infinity yields
	\begin{align}
		z_a^{-m-1}
		&=
		\sum_{n\geq0}\binom{m+n}{n}
		\frac{z_b^n}
		{(p_a-p_b)^n(p_b-p_a)^{m+1}},
		\label{equation:Laurent expansion for irregular KZ}\\
		z_a^{-m-1}
		&=
		z_\infty^{m+1}(1-p_a z_\infty)^{-m-1}
		=
		\sum_{n\geq0}
		\binom{m+n}{n}p_a^n
		z_\infty^{m+n+1}.
		\label{equation:Laurent expansion at infinity for irregular KZ}
	\end{align}
	Moving the first current in \eqref{equation:finite Sugawara translation}
	onto the other insertions via the global Ward identity and truncating
	at $n\leq r_b$ and $m+n+1\leq r_\infty$, we obtain
	\begin{align*}
		\bigl[\bigl(u_c z_a^{-m-1}\bigr)^{(a)}v\bigr]
		={}&
		-
		\sum_{b\neq a}\sum_{n=0}^{r_b}
		\binom{m+n}{n}
		\frac{
		\bigl[\bigl(u_c z_b^n\bigr)^{(b)}v\bigr]}
		{(p_a-p_b)^n(p_b-p_a)^{m+1}}
		\\
		&-
		\sum_{\substack{n\geq0\\m+n+1\leq r_\infty}}
		\binom{m+n}{n}p_a^n
		\bigl[
		\bigl(u_c z_\infty^{m+n+1}\bigr)^{(\infty)}v
		\bigr].
	\end{align*}
	Substituting this into \eqref{equation:finite Sugawara translation} and
	using $(p_b-p_a)^{m+1}=(-1)^{m+1}(p_a-p_b)^{m+1}$ yields
	\eqref{equation:irregular KZ Hamiltonian with infinity}, matching
	\cite[Propositions~11.2--11.3]{Felder2023} in our conventions.
	Combining \eqref{equation:irregular KZ Hamiltonian with infinity} with
	\eqref{equation:marked point connection on irregular blocks} gives
	\eqref{equation:irregular KZ connection with infinity}, whose flatness
	follows directly from that of the descended Sugawara operators. The
	stated specializations are immediate from the bound $m+n+1\leq r_\infty$.
\end{proof}

\subsection{Quantum Isomonodromy Equation}
\label{subsection:irregular type connection on covacua}

At each irregular site $p_a$, we fix the formal residue $\chi_0^a$
and vary the irregular-type parameters $\chi_1^a,\ldots,\chi_{r_a}^a$
subject to $\chi_{r_a}^a\in\mathfrak h_{\mathrm{reg}}^*$; the same
formulas apply at $a=\infty$ with $z_\infty=x^{-1}$ fixed. The
classical symbols of the free-field operators below are precisely the
momenta identified in
Subsection~\ref{subsection:classical isomonodromy Hamiltonians}, and
their dual Ward operators for $\mathfrak{sl}_2$ will be computed
explicitly in Subsection~\ref{subsection:ikz-affine}.

Let $P_{a,n}^{i}$ denote the left action of
\eqref{equation:normalized Heisenberg momentum} at site $a$,
\begin{equation}
	P_{a,n}^{i}
	=\frac{1}{n\kappa}\sum_{j=1}^{\ell}\eta^{ij}a_{j,-n}^{(a)},
	\qquad 1\leq n\leq r_a.
	\label{equation:left irregular momentum operator}
\end{equation}
Under the free-field factorization
\eqref{equation:Wakimoto factorization of irregular module}, the
underlying vector space
$M_{H,\chi^a}^{(r_a)}\cong\mathbb C[a_{j,-m}:1\leq j\leq\ell,\,m\geq1]$
is canonically independent of $\chi^a$; in this free-field
trivialization, the negative Heisenberg creation modes and the
$\beta\gamma$ factor are held fixed. In the PBW ordering
with nonnegative Cartan modes placed on the right, commuting
$P_{a,n}^{i}$ past the coefficients differentiates them by
$\partial_{\chi_n^a(h_i)}$; thus right multiplication on sections takes
the form
\begin{equation*}
	\nabla_{\partial_{\chi_n^a(h_i)}}
	:=
	\partial_{\chi_n^a(h_i)}+P_{a,n}^{i}.
\end{equation*}

\begin{lemma}
	\label{lemma:local irregular type intertwining}
	On $\mathscr H(\vec{\mathcal M},\vec\chi)$, the operator
	$\nabla_{\partial_{\chi_n^a(h_i)}}$ commutes with the affine action:
	\begin{equation}
		\left[
		\nabla_{\partial_{\chi_n^a(h_i)}},
		y
		\right]
		=0,
		\qquad
		y\in\widehat\g^{(s)}.
		\label{equation:irregular type affine intertwining}
	\end{equation}
	Consequently, the Sugawara modes satisfy
	\begin{equation}
		\partial_{\chi_n^a(h_i)}L_m^{(b)}(\vec\chi)
		+
		\left[
		P_{a,n}^{i},
		L_m^{(b)}(\vec\chi)
		\right]
		=0.
		\label{equation:Sugawara irregular type Lax equation}
	\end{equation}
\end{lemma}

\begin{proof}
	Only the $a$-th tensor factor depends on $\chi_n^a$. In the
	free-field trivialization, $a_{j,n}$ acts as a fixed oscillator
	derivative plus $\chi_n^a(h_j)$. Writing $\rho_{\chi^a}$ for the
	local mode action, the momentum commutator cancels the parameter
	derivative:
	\begin{equation*}
		\partial_{\chi_n^a(h_i)}
		\rho_{\chi^a}(a_{j,n})
		=\delta_j^i,
		\qquad
		\left[
		P_{a,n}^{i},
		\rho_{\chi^a}(a_{j,n})
		\right]
		=-\delta_j^i.
	\end{equation*}
	The field $e_\alpha(z)$ is independent of the Heisenberg field, while
	for $h_j(z)$ the displayed identity cancels the parameter derivative
	of its linear Heisenberg term. The dependence of $f_\alpha(z)$ on
	$\vec\chi$ enters solely through
	\begin{equation*}
		a_\alpha(z)\gamma_\alpha(z)
		+
		\sum_{j=1}^{\ell}a_j(z)R_j^\alpha\bigl(\gamma(z)\bigr),
	\end{equation*}
	and because $P_{a,n}^i$ commutes with the $\beta\gamma$ fields, its
	commutator cancels the derivative of this term coefficientwise. These
	identities prove \eqref{equation:irregular type affine intertwining}
	for the current modes and, by smoothness, for the affine action on the
	modules under consideration. Since the Sugawara
	operators are normally ordered quadratic expressions in the currents,
	applying the same commutator to both factors yields
	\eqref{equation:Sugawara irregular type Lax equation}.
\end{proof}

\begin{proposition}
	\label{proposition:irregular type connection on covacua}
	The formula
	\begin{equation}
		\nabla_{\partial_{\chi_n^a(h_i)}}[v]
		:=
		\left[
		\partial_{\chi_n^a(h_i)}v
		+P_{a,n}^{i}v
		\right]
		\label{equation:irregular type connection on covacua}
	\end{equation}
	defines a flat connection on genus-zero covacua that commutes with
	the marked-point connection
	\eqref{equation:marked point connection on irregular blocks}.
\end{proposition}

\begin{proof}
	By \eqref{equation:irregular type affine intertwining},
	$\nabla_{\partial_{\chi_n^a(h_i)}}$ preserves the Ward submodule and
	therefore descends to covacua. Because the operators $P_{a,n}^{i}$
	are constant in the free-field trivialization and all negative
	Heisenberg modes commute pairwise, we have
	\begin{equation*}
		\left[
		\nabla_{\partial_{\chi_n^a(h_i)}},
		\nabla_{\partial_{\chi_m^b(h_j)}}
		\right]
		=0,
	\end{equation*}
	for all admissible indices, proving flatness in the irregular-type
	directions. Finally, setting $m=-1$ in
	\eqref{equation:Sugawara irregular type Lax equation} yields
	\begin{equation*}
		\left[
		\nabla_{\partial_{\chi_n^a(h_i)}},
		\partial_{p_b}+L_{-1}^{(b)}
		\right]
		=0,
	\end{equation*}
	showing that the irregular-type connection commutes with the
	marked-point connection.
\end{proof}

For a section $v$ that is constant in the free-field trivialization,
the dual connection takes the form
\begin{equation}
	(\nabla_{\partial_{\chi_n^a(h_i)}}^\dagger\mathcal F)(v)
	=\partial_{\chi_n^a(h_i)}\bigl(\mathcal F(v)\bigr)
	  -\mathcal F(P_{a,n}^{i}v),
	\label{equation:dual irregular type connection on conformal blocks}
\end{equation}
whereas for varying $v$ one uses the standard dual pairing rule with
$\nabla_{\partial_{\chi_n^a(h_i)}}v$. In a presentation by Ward
representatives, let $\widehat H_{a,n}^{i}$ denote the dual Hamiltonian
obtained by eliminating the momentum insertion;
Proposition~\ref{proposition:negative Heisenberg modes are isomonodromy Hamiltonians}
identifies its local classical symbol with the momentum that pulls back
to the isomonodromy Hamiltonian.

\subsection{FMTV Dynamical Connection}
\label{example:rank one infinity FMTV connection}

Consider tame modules at $p_1,\ldots,p_s\in\mathbb A^1$ together with a
rank-one irregular Wakimoto module at infinity of character
$\chi^\infty=(\chi_0^\infty,\chi_1^\infty)$, regular leading
coefficient $\chi_1^\infty(h_\alpha)\neq0$ ($\alpha\in\Delta_+$), and
cyclic vector $v_{\chi^\infty}$. We impose the opposite $\beta\gamma$
zero-mode polarization together with the Cartan conditions:
\begin{align*}
	\beta_{\alpha,n}v_{\chi^\infty}&=0\quad(n\geq1),&
	\gamma_{\alpha,n}v_{\chi^\infty}&=0\quad(n\geq0),\\
	a_{i,n}v_{\chi^\infty}&=\chi_n^\infty(h_i)v_{\chi^\infty}\quad(n=0,1),&
	a_{i,n}v_{\chi^\infty}&=0\quad(n\geq2).
\end{align*}
Then $h_{i,0}v_{\chi^\infty}=(\chi_0^\infty(h_i)+2\rho(h_i))v_{\chi^\infty}$,
while the first affine jet acts by
$e_{\alpha,1}v_{\chi^\infty}=f_{\alpha,1}v_{\chi^\infty}=0$ and
$h_{i,1}v_{\chi^\infty}=\chi_1^\infty(h_i)v_{\chi^\infty}$.

To express $a_{i,-1}$ in terms of affine modes on $v_{\chi^\infty}$,
observe that
\begin{equation*}
	h_{i,-1}v_{\chi^\infty}
	=\left(a_{i,-1}-\sum_{\alpha\in\Delta_+}\alpha(h_i)\gamma_{\alpha,-1}\beta_{\alpha,0}\right)v_{\chi^\infty}.
\end{equation*}
By root-weight homogeneity and the annihilation conditions, we have
$f_{\alpha,0}v_{\chi^\infty}=\chi_1^\infty(h_\alpha)\gamma_{\alpha,-1}v_{\chi^\infty}$
and
$e_{\alpha,0}f_{\alpha,0}v_{\chi^\infty}=\chi_1^\infty(h_\alpha)\gamma_{\alpha,-1}\beta_{\alpha,0}v_{\chi^\infty}$,
whence
\begin{equation}
	a_{i,-1}v_{\chi^\infty}
	=
	\left(
	h_{i,-1}
	+
	\sum_{\alpha\in\Delta_+}
	\frac{\alpha(h_i)}{\chi_1^\infty(h_\alpha)}
	e_{\alpha,0}f_{\alpha,0}
	\right)v_{\chi^\infty}.
	\label{equation:FMTV inverse Heisenberg momentum}
\end{equation}

Let $v=v_1\otimes\cdots\otimes v_s\in\bigotimes_{a=1}^{s}\mathscr L_a$
and let $\mathcal F$ be a conformal block. Applying the Ward identity
for $h_i x$ (which expands as $h_i z_\infty^{-1}$ at infinity and
$h_i(p_a+z_a)$ at $p_a$) and moving the constant zero modes
$e_{\alpha,0}$ and $f_{\alpha,0}$ successively to the finite factors
(reversing their order) yields
\begin{align*}
	\mathcal F\bigl(v\otimes h_{i,-1}v_{\chi^\infty}\bigr)
	&=-\sum_{a=1}^{s}p_a\mathcal F\bigl(h_i^{(a)}v\otimes v_{\chi^\infty}\bigr),\\
	\mathcal F\bigl(v\otimes e_{\alpha,0}f_{\alpha,0}v_{\chi^\infty}\bigr)
	&=\mathcal F\!\left(\left(\sum_{b=1}^{s}f_\alpha^{(b)}\right)
	  \left(\sum_{a=1}^{s}e_\alpha^{(a)}\right)v\otimes v_{\chi^\infty}\right).
\end{align*}
Substituting \eqref{equation:FMTV inverse Heisenberg momentum} and these
Ward identities into the dual connection
\eqref{equation:dual irregular type connection on conformal blocks} with
$P_{\infty,1}^i=\kappa^{-1}\sum_{j=1}^{\ell}\eta^{ij}a_{j,-1}^{(\infty)}$
produces the FMTV dynamical equations
$\nabla_{\partial_{\chi_1^\infty(h_i)}}^\dagger\mathcal F=0$ ($1\leq i\leq\ell$)
\cite{Felder2000,Fedorov2010}:
\begin{align}
	0={}&\partial_{\chi_1^\infty(h_i)}\mathcal F(v\otimes v_{\chi^\infty})
	+\frac{1}{\kappa}\sum_{j=1}^{\ell}\sum_{a=1}^{s}\eta^{ij}p_a
	  \mathcal F\bigl(h_j^{(a)}v\otimes v_{\chi^\infty}\bigr)
	\notag\\
	&-\frac{1}{\kappa}\sum_{\alpha\in\Delta_+}
	  \frac{\sum_{j=1}^{\ell}\eta^{ij}\alpha(h_j)}{\chi_1^\infty(h_\alpha)}
	  \mathcal F\!\left(\left(\sum_{b=1}^{s}f_\alpha^{(b)}\right)
	  \left(\sum_{a=1}^{s}e_\alpha^{(a)}\right)v\otimes v_{\chi^\infty}\right).
	\label{equation:FMTV conformal block equations}
\end{align}

For the marked-point equations, define $(\chi_1^\infty)^\sharp\in\mathfrak h$
by $((\chi_1^\infty)^\sharp\mid h)=\chi_1^\infty(h)$. Since
$\Omega_{01}^{(a\infty)}(v\otimes v_{\chi^\infty})=((\chi_1^\infty)^\sharp)^{(a)}v\otimes v_{\chi^\infty}$,
Proposition~\ref{proposition:irregular KZ with insertion at infinity}
and \eqref{equation:rank one infinity KZ Hamiltonian} give
\begin{equation}
	\kappa\partial_{p_a}\mathcal F\bigl(v\otimes v_{\chi^\infty}\bigr)
	=\mathcal F\!\left(
	\left(
	\sum_{b\neq a}\frac{\Omega_{00}^{(ab)}}{p_a-p_b}
	-\bigl((\chi_1^\infty)^\sharp\bigr)^{(a)}
	\right)v\otimes v_{\chi^\infty}
	\right).
	\label{equation:FMTV KZ equation}
\end{equation}
On finite-dimensional factors, a contravariant form identifies the
evaluation column with the tensor product of the factors. The associated
transpose fixes the Cartan operators and the products $f_\alpha e_\alpha$. Setting
$\lambda=-(\chi_1^\infty)^\sharp$, we have
$\chi_1^\infty(h_\alpha)=-(e_\alpha\mid f_\alpha)\alpha(\lambda)$, so
that \eqref{equation:FMTV conformal block equations}--\eqref{equation:FMTV KZ equation}
recover the FMTV system \cite[Eqs.~(3)--(4)]{Felder2000}; their
compatibility is the $m=-1$ case of
\eqref{equation:Sugawara irregular type Lax equation}.

\section{Twisted Drinfeld--Sokolov Reduction}
\label{section:twisted DS reduction}

In this section we extend twisted Drinfeld--Sokolov reduction to
nonzero meromorphic simple-root characters by combining coweight
spectral flow from the valuation with Li's $\Delta$-operator twist from
the unit part. On the regular semisimple Cartan locus, when the reduction and
Whittaker characters have matching principal parts, the twisted BRST
cohomology of an irregular Whittaker module is concentrated in degree
zero and is isomorphic to the Heisenberg factor with its twisted
Miura action. Otherwise, the cohomology vanishes identically.

\subsection{Twisted Drinfeld--Sokolov Reduction}
\label{subsection:twisted DS reduction}

Let $\mathfrak g$ be a complex simple Lie algebra of rank $\ell$ with
$\kappa=k+h^\vee\ne0$. Write $V^\kappa(\mathfrak g)$ for the universal
affine vertex algebra at level $k$ and
$\mathcal W^\kappa(\mathfrak g)=H^0_{\mathrm{DS}}(V^\kappa(\mathfrak g))$
for its principal Drinfeld--Sokolov reduction
\cite{Feigin1990,FeiginFrenkelDuality1991,Arakawa2017}.

Let $P$ and $\check P$ denote the weight and coweight lattices of
$\mathfrak g$, respectively, and let $\psi_{\mathrm{pr}}$ be the
character of $\mathfrak n_+$ sending each simple-root vector $e_i$ to
$1$ and all nonsimple root spaces to zero. For a coweight
$\check\mu\in\check P$, write
$\check\mu_i=\langle\alpha_i,\check\mu\rangle$. Arakawa and Frenkel
consider the twisted loop character
\begin{equation*}
	\Psi_{\check\mu}(e_\alpha f(z))
	=\psi_{\mathrm{pr}}(e_\alpha)
	  \operatorname{Res}_{z=0} f(z)z^{\langle\alpha,\check\mu\rangle}\,\dd z.
\end{equation*}
Imposing the constraint $e_i(z)-z^{\check\mu_i}=0$ defines the twisted
Drinfeld--Sokolov cohomology of a smooth affine module $M$
\cite{Arakawa2019}:
\begin{equation*}
	H^{\bullet}_{\mathrm{DS},\check\mu}(M)
	=
	H^{\frac{\infty}{2}+\bullet}
	\left(
	\mathfrak n_+((z)),
	M\otimes\mathbb C_{-\Psi_{\check\mu}}
	\right).
\end{equation*}

In the BRST realization, the underlying complex is
\begin{equation*}
	C(M)
	=
	M\otimes
	\mathcal F_{\mathrm{gh}},
\end{equation*}
where $\mathcal F_{\mathrm{gh}}$ is the charged ghost Fock space for
$\mathfrak n_+((z))$, graded by ghost number. For each positive root
$\alpha\in\Delta_+$, we introduce the odd fields
\begin{equation*}
	b_\alpha(z)
	=\sum_{n\in\mathbb Z}b_{\alpha,n}z^{-n-1},
	\qquad
	c^\alpha(z)
	=\sum_{n\in\mathbb Z}c^\alpha_n z^{-n},
\end{equation*}
of conformal weights $1$ and $0$, respectively, with OPEs
\begin{equation*}
	b_\alpha(z)c^\beta(w)\sim\frac{\delta_\alpha^\beta}{z-w},
	\qquad
	b_\alpha(z)b_\beta(w)\sim0,
	\qquad
	c^\alpha(z)c^\beta(w)\sim0,
\end{equation*}
or, equivalently, anticommutation relations
\begin{equation*}
	\{b_{\alpha,m},c^\beta_n\}
	=\delta_\alpha^\beta\delta_{m+n,0},
	\qquad
	\{b_{\alpha,m},b_{\beta,n}\}
	=\{c^\alpha_m,c^\beta_n\}=0.
\end{equation*}
The ghost vacuum has ghost number zero and is annihilated by
$b_{\alpha,n}$ ($n\geq0$) and $c^\alpha_n$ ($n\geq1$), while the $b$
and $c$ modes carry ghost numbers $-1$ and $+1$, respectively. For a
simple root $\alpha_i$, we abbreviate $c^i:=c^{\alpha_i}$ and
$c^i_n:=c^{\alpha_i}_n$.

The twisted differential takes the form
\begin{equation*}
	d_{\check\mu}
	=
	d_{\mathrm{st}}-\widehat\Psi_{\check\mu},
	\qquad
	\widehat\Psi_{\check\mu}
	=
	\sum_{i=1}^{\ell}
	c^i_{
		\langle\alpha_i,\check\mu\rangle+1},
\end{equation*}
where $d_{\mathrm{st}}$ is the semi-infinite Chevalley--Eilenberg
differential and $\widehat\Psi_{\check\mu}$ is the ghost operator
associated with $\Psi_{\check\mu}$, the minus sign coupling the complex
to the character $-\Psi_{\check\mu}$.

Standard and twisted reductions are intertwined by the spectral-flow
automorphism $\sigma_{\check\mu}$, which acts on the Chevalley
generators by
\begin{equation*}
	\begin{aligned}
		\sigma_{\check\mu}(e_{i,n})
		&=
		e_{i,n-\check\mu_i},\\
		\sigma_{\check\mu}(f_{i,n})
		&=
		f_{i,n+\check\mu_i},\\
		\sigma_{\check\mu}(h_{i,n})
		&=
		h_{i,n}
		-
		(e_i\mid f_i)\check\mu_i\delta_{n,0}K,\qquad
		\sigma_{\check\mu}(K)=K.
	\end{aligned}
\end{equation*}
Writing $J_{\alpha,n}$ for the modes of the chosen root current of a
nonzero root $\alpha$, we have
\begin{equation*}
	\sigma_{\check\mu}(J_{\alpha,n})
	=
	J_{\alpha,n-\langle\alpha,\check\mu\rangle},
\end{equation*}
accompanied by the simultaneous ghost transformation
\begin{equation*}
	b_{\alpha,n}
	\longmapsto
	b_{\alpha,n-\langle\alpha,\check\mu\rangle},
	\qquad
	c^\alpha_n
	\longmapsto
	c^\alpha_{n+\langle\alpha,\check\mu\rangle}.
\end{equation*}
Denoting the untwisted ghost operator by $\widehat\Psi:=\widehat\Psi_{0}$
and the untwisted differential by $d:=d_{\mathrm{st}}-\widehat\Psi$, we
find
\begin{equation*}
	\sigma_{\check\mu}(d_{\mathrm{st}})
	=
	d_{\mathrm{st}},
	\qquad
	\sigma_{\check\mu}(\widehat\Psi)
	=
	\widehat\Psi_{\check\mu},
\end{equation*}
and hence $\sigma_{\check\mu}(d)=d_{\check\mu}$. Transporting the
standard BRST action by spectral flow equips the twisted cohomology
with a $\mathcal W^{\kappa}(\mathfrak g)$-module structure;
equivalently, this twist is implemented by Li's $\Delta$-operator for
the total Cartan--ghost field
\begin{equation*}
	\mathcal{J}(z)
	=
	\check\mu(z)
	+
	\sum_{\alpha\in\Delta_{+}}
	\langle\alpha,\check\mu\rangle
	\normal{b_{\alpha}(z)c^\alpha(z)}.
\end{equation*}

\paragraph{Weyl modules.}
Let $P_+$ and $\check P_+$ denote the sets of dominant integral weights
and coweights, respectively. For $\lambda\in P_+$, let
$V_{\lambda,\kappa}$ be the affine Weyl module induced from the
finite-dimensional irreducible $\mathfrak g$-module of highest weight
$\lambda$, and set
\begin{equation*}
	T_{\lambda,\check\mu}^{\kappa}
	:=
	H^{0}_{\mathrm{DS},\check\mu}
	\bigl(V_{\lambda,\kappa}\bigr).
\end{equation*}
By \cite[Theorem~2.1]{Arakawa2019}, for every level $\kappa$, every
$\lambda\in P_+$, and every $\check\mu\in\check P$,
\begin{equation*}
	H^{j}_{\mathrm{DS},\check\mu}
	\bigl(V_{\lambda,\kappa}\bigr)
	=
	0,
	\qquad
	j\neq0,
\end{equation*}
and $T_{\lambda,\check\mu}^{\kappa}\neq0$ whenever
$\check\mu\in\check P_+$. Let ${}^{L}\mathfrak g$ be the Langlands dual
Lie algebra and $\check\kappa=(m\kappa)^{-1}$ the dual shifted level in
the standard scalar normalization, where $m$ is the lacing number of
$\mathfrak g$. For irrational $\kappa$ and $\check\mu\in\check P_+$,
the Feigin--Frenkel duality isomorphism
$\mathcal W^{\kappa}(\mathfrak g)\cong\mathcal W^{\check\kappa}({}^{L}\mathfrak g)$
\cite{FeiginFrenkelDuality1991} intertwines the twisted reductions
\cite[Theorem~2.2]{Arakawa2019}:
\begin{equation*}
	T_{\lambda,\check\mu}^{\kappa}
	\cong
	{}^{L}T_{\check\mu,\lambda}^{\check\kappa},
	\qquad
	{}^{L}T_{\check\mu,\lambda}^{\check\kappa}
	:=
	H^{0}_{\mathrm{DS},\lambda}
	\bigl({}^{L}V_{\check\mu,\check\kappa}\bigr).
\end{equation*}

For $\check\mu\in\check P_+$, the ordinary Wakimoto module
$W_{\nu}^{\kappa}$ (the $p=0$ module $W_\nu$ at level $k$ from
Section~\ref{section:universal irregular modules}) has twisted
cohomology \cite[Lemma~3.2]{Arakawa2019}
\begin{equation*}
	H^{j}_{\mathrm{DS},\check\mu}
	\bigl(W_{\nu}^{\kappa}\bigr)
	\cong
	\begin{cases}
		\pi_{\nu-\kappa\check\mu}^{\kappa},
		& j=0,\\
		0,
		& j\neq0,
	\end{cases}
\end{equation*}
where $\pi_{\nu-\kappa\check\mu}^{\kappa}$ is the corresponding
Heisenberg Fock module. For irrational $\kappa$ and $\check\mu\in\check P_+$,
$T_{\lambda,\check\mu}^{\kappa}$ is irreducible
\cite[Theorem~2.3]{Arakawa2019} and is identified as the highest-weight
$\mathcal W$-module \cite[Theorem~4.3 and Proposition~4.1]{Arakawa2019}
\begin{equation*}
	T_{\lambda,\check\mu}^{\kappa}
	\cong
	L_{\chi(\lambda-\kappa\check\mu)}^{\kappa}
	\cong
	H^{0}_{\mathrm{DS}}
	\bigl(\mathbf L_{\lambda-\kappa\check\mu}^{\kappa}\bigr),
\end{equation*}
where $\chi(\lambda-\kappa\check\mu)$ is the Zhu-algebra character
determined by the Heisenberg highest weight through the Miura
homomorphism (identifying $\check\mu\in\mathfrak h$ with a Cartan
covector via the invariant form), and
$\mathbf L_{\lambda-\kappa\check\mu}^{\kappa}$ is the irreducible affine
highest-weight module of highest weight $\lambda-\kappa\check\mu$. In particular, for $\mathfrak g=\mathfrak{sl}_2$ and irrational $\kappa$,
$L_{\chi(\lambda-\kappa\check\mu)}^{\kappa}$ is the degenerate
$(\lambda_1+1,\check\mu_1+1)$ Virasoro module with
$\lambda_1=\langle\lambda,\check\alpha\rangle$ and
$\check\mu_1=\langle\alpha,\check\mu\rangle$. Thus $(\lambda_1,\check\mu_1)=(0,1)$
and $(1,0)$ recover the $(1,2)$ and $(2,1)$ Virasoro modules with BPZ
equations \eqref{equation:irregular BPZ equation} and
\eqref{equation:21 irregular BPZ equation}.

\subsection{Li's Twists}

Meromorphic simple-root characters arise naturally from degenerate
opers. By Arinkin's theorem \cite[Definition~2.7 and Theorem~2.9]{Arinkin2016},
every meromorphic $G$-connection on a smooth projective curve $\Sigma$
admits a $B_+$-reduction $\mathcal F_{B_+}$ such that its connection
matrix in a compatible local trivialization takes values in
\begin{equation*}
	\mathfrak{g}^{(-1)}
	=
	\mathfrak{b}_+
	\oplus
	\bigoplus_{\alpha_i} \mathfrak{g}_{-\alpha_i}.
\end{equation*}
When the pole divisor is bounded by $D$, viewing $\nabla$ as an
$\Omega_\Sigma^1(D)$-valued connection yields, in a local coordinate
$z$ and compatible trivialization,
\begin{equation*}
	\nabla=\partial_z+\sum_{i=1}^{\ell}\psi_i(z)f_i+\mathbf{v}(z),
\end{equation*}
with $\mathbf v(z)\in\mathfrak b_+((z))$ and meromorphic germs
$\psi_i(z)$, which we assume to be nonzero. In the adjoint group,
define the torus-valued loop
\begin{equation*}
	g_{\psi}=\prod_{i=1}^{\ell}\check{\omega}_i(\psi_i),
\end{equation*}
where $\check{\omega}_i$ are the fundamental coweights satisfying
$\langle\alpha_i,\check{\omega}_j\rangle=\delta_{ij}$. Because
$\alpha_i(g_\psi)=\psi_i$, the gauge transformation
$g_\psi\nabla g_\psi^{-1}$ normalizes all simple negative-root
coefficients to one. For any root $\alpha=\sum_i m_i\alpha_i$, we have
$\alpha(g_\psi)=\prod_i\psi_i^{m_i}$; on the affine currents, the
inverse root scaling $J_\alpha(z)\mapsto\alpha(g_\psi)^{-1}J_\alpha(z)$
is accompanied by the Cartan shift
\begin{equation*}
	h_i(z) \longmapsto h_i(z)-k(e_i\mid f_i)\partial_z\log\psi_i(z),
\end{equation*}
which for $\psi_i(z)=z^{m_i}$ reduces to the spectral flow
$h_{i,n}\mapsto h_{i,n}-k(e_i\mid f_i)m_i\delta_{n,0}$.

On vertex operators, the corresponding twist is implemented by Li's
$\Delta$-operator \cite{Li1996,LiPseudo2005,Li2012}. Introducing the
total currents
\begin{equation*}
	\mathcal{J}_{i}(z)
	=
	\check{\omega}_i(z)
	+
	\sum_{\alpha\in \Delta_+}
	\langle\alpha,\check{\omega}_i\rangle
	\normal{b_{\alpha}(z)c^\alpha(z)},
\end{equation*}
we define
\begin{equation*}
	\Delta_{\psi}(z)=\prod_{i=1}^{\ell}\left[
	\psi_i(z)^{-\mathcal{J}_{i,0}}\exp\left(
	-\sum_{n\geq 1}\frac{\partial_z^n\log \psi_i(z)}{n!}\mathcal{J}_{i,n}
	\right)
	\right].
\end{equation*}
The modes $\mathcal J_{i,n}$ ($n\geq0$) mutually commute, and their
zero modes have integral eigenvalues on the BRST vertex algebra, so
the operators $\psi_i(z)^{-\mathcal J_{i,0}}$ are well defined on each
charge eigenspace. The resulting operator $\Delta_\psi(z)$ satisfies
the pseudo-endomorphism identities
\begin{align*}
	&\Delta_\psi(z)|0\rangle=|0\rangle,\\
	&[L_{-1},\Delta_\psi(z)]=-\partial_z\Delta_\psi(z),\\
	&\Delta_\psi(z)Y(A,x)=Y(\Delta_\psi(z+x)A,x)\Delta_\psi(z),
\end{align*}
together with the multiplicativity relations
\begin{equation*}
	\Delta_{\psi\psi'}=\Delta_\psi\Delta_{\psi'},\qquad
	\Delta_{\boldsymbol 1}=\mathrm{id},
\end{equation*}
for componentwise multiplication of character tuples.

On $C(M)$, define the $\psi$-twisted BRST vertex-algebra action by
\begin{equation*}
	Y^{\psi}_{C(M)}(A,z)=Y_{C(M)}(\Delta_{\psi}(z)A,z),
	\qquad A\in C\bigl(V^{\kappa}(\mathfrak g)\bigr),
\end{equation*}
under which the affine and ghost fields transform as
\begin{align*}
	J_\alpha^\psi(z)&=\alpha(g_\psi)^{-1}J_\alpha(z),&
	h_i^\psi(z)&=h_i(z)-k(e_i\mid f_i)\partial_z\log\psi_i(z),\\
	b_\alpha^\psi(z)&=\alpha(g_\psi)^{-1}b_\alpha(z),&
	(c^\alpha)^\psi(z)&=\alpha(g_\psi)c^\alpha(z).
\end{align*}
Using the Wakimoto image of the affine Cartan field and the ghost
current, we obtain the twisted free-field action
\begin{align}
	\beta_\alpha^\psi(z)&=\alpha(g_\psi)^{-1}\beta_\alpha(z),&
	\gamma_\alpha^\psi(z)&=\alpha(g_\psi)\gamma_\alpha(z),\notag\\
	a_i^\psi(z)&=a_i(z)-\kappa(e_i\mid f_i)\partial_z\log\psi_i(z),
	\label{equation:meromorphic Heisenberg shift}
\end{align}
where the coefficient of the logarithmic derivative follows from the
Heisenberg level $\kappa$ and the pairing
$(h_i\mid\check\omega_j)=(e_i\mid f_i)\delta_{ij}$.

Let $c_{\alpha\beta}^{\gamma}$ denote the structure constants defined
by $[e_\alpha,e_\beta]=\sum_\gamma c_{\alpha\beta}^{\gamma}e_\gamma$.
The untwisted BRST current is
\begin{equation*}
	j_{\mathrm{BRST}}(z)=\sum_{\alpha\in\Delta_+}c^\alpha(z)e_\alpha(z)
	-\frac{1}{2}\sum_{\alpha,\beta,\gamma}c_{\alpha\beta}^\gamma
	\normal{c^\alpha(z)c^\beta(z)b_\gamma(z)}
	-\sum_{i=1}^{\ell}c^i(z),
\end{equation*}
with residue $d=\operatorname{Res}_{z=0}j_{\mathrm{BRST}}(z)\,\dd z$.
Under the $\psi$-twisted action, the root scalings cancel in the first
two sums (since $\gamma=\alpha+\beta$ whenever
$c_{\alpha\beta}^\gamma\ne0$), whereas the character term becomes
$-\sum_{i=1}^{\ell}c^i(z)\psi_i(z)$. Denoting the resulting current by
$j_{\mathrm{BRST},\psi}(z)$, its residue
$d_\psi:=\operatorname{Res}_{z=0}j_{\mathrm{BRST},\psi}(z)\,\dd z$
enforces the constraints
\begin{equation*}
	e_{\alpha}(z)=\begin{cases}
		\psi_i(z), & \alpha=\alpha_i,\\
		0, & \text{otherwise}.
	\end{cases}
\end{equation*}
Writing $C_\psi(M)$ for $C(M)$ endowed with the twisted vertex-algebra
action, the residue of the untwisted BRST state acts on $C_\psi(M)$ as
$d_\psi$, yielding
\begin{equation*}
	H^\bullet_{\mathrm{DS},\psi}(M)
	:=H^\bullet(C_\psi(M),d)
	\cong H^\bullet(C(M),d_\psi).
\end{equation*}
The supercommutator identity
\begin{equation*}
	[d_{\psi},Y^{\psi}_{C(M)}(A,z)]=Y_{C(M)}^{\psi}(dA,z)
\end{equation*}
then induces the $\mathcal W^\kappa(\mathfrak g)$-module structure on
this cohomology.

\paragraph{The conformal vector in rank one.}
For $\mathfrak{sl}_{2}$, write $b_{\mathrm{gh}}$ for the charged
antighost to distinguish it from the logarithmic derivative used in
Section~\ref{sec:ikz-bpz}. The principal BRST conformal field and the
Cartan--ghost current are
\begin{equation*}
 T_{\mathrm{DS}}=T_{\mathrm{Sug}}+\frac{1}{2}\pd_z h
                    +\normal{\pd_z b_{\mathrm{gh}}c},
 \qquad
 \mathcal{J}=\frac{1}{2}h+\normal{b_{\mathrm{gh}}c}.
\end{equation*}
The ghost improvement gives $b_{\mathrm{gh}}$ and $c$ weights zero
and one, respectively, without changing their mode conventions.
Writing $\omega_{\mathrm{DS}}$ for the corresponding state, the
current OPEs give
\begin{gather*}
 \mathcal{J}(z)\mathcal{J}(w)\sim\frac{\kappa}{2(z-w)^{2}},
 \qquad
 \mathcal{J}_{0}\omega_{\mathrm{DS}}=0,\\
 \mathcal{J}_{1}\omega_{\mathrm{DS}}=\mathcal{J}_{-1}|0\rangle,
 \qquad
 \mathcal{J}_{2}\omega_{\mathrm{DS}}=(\kappa-1)|0\rangle,\\
 \mathcal{J}_{n}\omega_{\mathrm{DS}}=0\qquad(n\geq3).
\end{gather*}
Thus the exponential in $\Delta_{\psi}$ truncates on the conformal
vector. With $b(z)=\pd_z\log\psi(z)$ its twisted field is
\begin{equation}
 T_{\mathrm{DS}}^{\psi}(z)
 =T_{\mathrm{DS}}(z)-b(z)\mathcal{J}(z)
       +\frac{\kappa}{4}b(z)^{2}-\frac{\kappa-1}{2}b'(z).
 \label{eq:li-twisted-conformal-vector}
\end{equation}
In the Wakimoto realization the untwisted BRST conformal field is
cohomologous to the Miura field
$\normal{a^{2}}/(4\kappa)+(\kappa-1)\pd_z a/(2\kappa)$:
the difference is the negative BRST supercommutator of
$\normal{\gamma\pd_z b_{\mathrm{gh}}}$, since
$[d,\gamma]=c$ and $\{d,b_{\mathrm{gh}}\}=\beta-1$.
After twisting, the Miura representative is therefore obtained by
substituting $a^{\psi}=a-\kappa b$.
Equation~\eqref{eq:li-twisted-conformal-vector} motivates the
meromorphic Ward operator in Section~\ref{sec:ikz-bpz}.

\subsection{The \texorpdfstring{$\mathfrak{sl}_2$}{sl2} Case}

In rank one, the local twisted character is a meromorphic one-form
\begin{equation*}
	\psi(z)\,\dd z,
	\qquad
	\psi(z)=\sum_{n\in\Z}\psi_{n}z^{-n-1}.
\end{equation*}
Since $e(z)=\beta(z)$, the twisted BRST differential becomes
\begin{equation*}
	d_\psi=\operatorname{Res}_{z=0}c(z)(\beta(z)-\psi(z))\,\dd z
	       =\sum_{n\in\mathbb Z}c_{-n}(\beta_n-\psi_n),
\end{equation*}
which squares to zero and satisfies
\begin{equation*}
	[d_\psi,\gamma_m]=c_m,\qquad
	\{d_\psi,b_{\mathrm{gh},m}\}=\beta_m-\psi_m.
\end{equation*}
The differential acts trivially on the Heisenberg factor, while the
$\beta\gamma$--ghost factor decomposes as the restricted tensor product
of mode complexes for $(\beta_n,\gamma_{-n})$ and
$(b_{\mathrm{gh},n},c_{-n})$, with
the ghost vacuum placed in degree zero.

For $n\geq p+1$, the relation $\beta_n|I_p\rangle_{\beta\gamma}=0$
implies that the $n$-th mode complex is generated by $\gamma_{-n}$ and
$c_{-n}$ with $\beta_n=\pd/\pd\gamma_{-n}$:
\begin{equation*}
	0
	\longrightarrow
	\mathbb{C}[\gamma_{-n}]
	\xrightarrow{\;c_{-n}(\partial_{\gamma_{-n}}-\psi_{n})\;}
	c_{-n}\mathbb{C}[\gamma_{-n}]
	\longrightarrow 0.
\end{equation*}
When $\psi_n\ne0$, local nilpotence of $\partial_{\gamma_{-n}}$ on
polynomials renders $\partial_{\gamma_{-n}}-\psi_n$ invertible, so the
factor is acyclic; when $\psi_n=0$, it has $H^0\cong\C$ and $H^1=0$.
The tensor product over $n\geq p+1$ therefore contributes a
one-dimensional space in degree zero if $\psi_n=0$ for all $n\geq p+1$,
and is acyclic for every other choice of these coefficients.

For $n<0$, the mode complex takes the form
\begin{equation*}
	0
	\longrightarrow
	b_{\mathrm{gh},n}\mathbb{C}[\beta_{n}]
	\xrightarrow{\;\partial_{b_{\mathrm{gh},n}}(\beta_{n}-\psi_{n})\;}
	\mathbb{C}[\beta_{n}]
	\longrightarrow 0.
\end{equation*}
Because multiplication by $\beta_{n}-\psi_{n}$ is injective, we always
obtain $H^{0}\cong\C$ and $H^{-1}=0$.

For the universal Wakimoto module and $0\leq n\leq p$, let
\begin{equation*}
	\mathcal A_n
	:=
	\mathbb C\langle\beta_n,\gamma_{-n}\rangle
	\big/
	\bigl([\beta_n,\gamma_{-n}]-1\bigr)
\end{equation*}
be the $n$-th Weyl algebra. The corresponding factor is
\begin{equation*}
	0
	\longrightarrow
	\mathcal A_n
	\xrightarrow{\;c_{-n}(\beta_{n}-\psi_{n})\;}
	c_{-n}\mathcal A_n
	\longrightarrow 0.
\end{equation*}
Left multiplication by $\beta_n-\psi_n$ is injective, and ordering PBW
monomials with $\beta_n$ on the left identifies the cokernel---and hence
the degree-one cohomology---with $\mathbb C[\gamma_{-n}]$. Tensoring all
mode complexes gives the cohomology of the universal Wakimoto module as
a vector space:
\begin{equation*}
	H^{j}_{\mathrm{DS},\psi}
	\bigl(W^{(p)}\bigr)
	\cong
	\begin{cases}
		M^{(p)}_{H}\otimes \C[\gamma_0,\gamma_{-1},\ldots,\gamma_{-p}],
		& j=p+1,\ \psi_n=0\text{ for all }n\geq p+1,\\
		0,
		& \text{otherwise},
	\end{cases}
\end{equation*}
where the polynomial factor is the coordinate ring of the jet group
$N_{+,p}\cong\mathbb A^{p+1}$ for $\mathfrak{sl}_2$.

On the Whittaker quotient $W^{(p)}_\varphi$ of
Definition~\ref{definition:universal irregular Whittaker module},
$\beta_j$ acts as $\partial_{\gamma_{-j}}+\varphi_j$ for $0\leq j\leq p$.
For each such mode, the complex has one-dimensional cohomology in degree
zero when $\psi_j=\varphi_j$ and is acyclic otherwise. Writing the
Whittaker differential as
\begin{equation*}
	\varphi(z)\,\dd z
	:=\sum_{n=0}^{p}\varphi_{n}z^{-n-1}\,\dd z,
\end{equation*}
we conclude that
\begin{equation*}
	H^{j}_{\mathrm{DS},\psi}
	\bigl(W^{(p)}_{\varphi}\bigr)
	\cong
	\begin{cases}
		M^{(p)}_{H,\mathrm{reg}},
		& j=0,\ \operatorname{pp}_{0}\bigl(\psi(z)\,\dd z\bigr)
		=\varphi(z)\,\dd z,\\
		0,
		& \text{otherwise},
	\end{cases}
\end{equation*}
where the principal-part matching condition requires both
$\psi_{n}=\varphi_{n}$ for $0\leq n\leq p$ and $\psi_{n}=0$ for $n>p$.

Under this matching condition, on the stratum $\psi_p\ne0$ we factor
$\psi(z)=\psi_{p}z^{-p-1}U(z)$ with
$U(z):=\psi_{p}^{-1}z^{p+1}\psi(z)\in\mathbb C[[z]]^{\times}$ and
$U'(z)/U(z)=\sum_{r\ge 1}c_r z^{r-1}$. The twisted Heisenberg field
then becomes
\begin{equation*}
	a^\psi(z)=a(z)
	+
	\kappa(e\mid f)\frac{p+1}{z}
	-
	\kappa(e\mid f)\frac{U'(z)}{U(z)},
\end{equation*}
acting on modes by
\begin{equation*}
	a_0\longmapsto a_0+\kappa(e\mid f)(p+1),
	\qquad
	a_{-r}\longmapsto a_{-r}-\kappa(e\mid f)c_r\quad(r\ge1),
	\qquad
	a_n\longmapsto a_n\quad(n>0).
\end{equation*}

\subsection{General Case}

For an arbitrary complex simple Lie algebra $\mathfrak g$, take nonzero
meromorphic germs $\psi_i$ on a fixed valuation stratum, and write
\begin{equation*}
	\operatorname{pp}_{0}\bigl(\psi(z)\,\dd z\bigr)
	=\varphi(z)\,\dd z
\end{equation*}
if $\operatorname{pp}_{0}(\psi_i(z)\,\dd z)=\varphi_i(z)\,\dd z$ for
every simple root $\alpha_i$. For $p\geq1$, let
$M^{(p)}_{H,\mathrm{reg},\psi}$ denote the localized irregular
Heisenberg module $M^{(p)}_{H,\mathrm{reg}}$ equipped with the
$\psi$-twisted $\mathcal W^{\kappa}(\g)$-action.
\begin{theorem}
	\label{theorem:twisted DS irregular Wakimoto module}
	As a $\mathcal W^{\kappa}(\g)$-module,
	\begin{equation*}
		H^{j}_{\mathrm{DS},\psi}
		\bigl(W^{(p)}_{\varphi}\bigr)
		\cong
		\begin{cases}
			M^{(p)}_{H,\mathrm{reg},\psi},
			& j=0,\quad\operatorname{pp}_{0}(\psi(z)\,\dd z)=\varphi(z)\,\dd z,\\
			0,
			& \text{otherwise},
		\end{cases}
	\end{equation*}
	where the $\mathcal W^\kappa(\g)$-action is the Miura action built
	from the shifted Heisenberg fields
	\eqref{equation:meromorphic Heisenberg shift}.
\end{theorem}

\begin{proof}
	Let $\mathcal V$ be the ordinary $\beta\gamma$ vacuum module. The
	$\beta\gamma$ factor of $W^{(p)}_\varphi$ shares the same underlying
	vector space, with the simple-root modes $\beta_{i,n}$ ($n\geq0$)
	shifted by $\varphi_{i,n}$. Because every correction term
	$P_\nu^\alpha(\gamma)\beta_\nu$ in $e_\alpha$ involves a nonsimple
	root $\nu$, the loop algebra $\mathfrak n_+((z))$ acts on
	$\mathcal V$ with the character shift $\varphi$. Consequently, the
	BRST differential is the semi-infinite differential with coefficients
	in $\mathcal V\otimes\mathbb C_{\varphi-\psi}$, acting trivially on
	the Heisenberg factor.

	If the principal parts do not match, the residue pairing provides an
	element $x\in\mathfrak n_+[[z]]$ satisfying
	$\langle\varphi-\psi,x\rangle=1$. By Cartan's homotopy formula,
	\begin{equation*}
		[d_\psi,\iota(x)]=1+\operatorname{Lie}(x),
	\end{equation*}
	where $\iota(x)$ denotes ghost contraction and
	$\operatorname{Lie}(x)$ denotes the untwisted action on the
	$\beta\gamma$--ghost complex. Since $\operatorname{Lie}(x)$ is
	locally nilpotent by $\mathfrak n_+[[z]]$-integrability,
	$\iota(x)(1+\operatorname{Lie}(x))^{-1}$ defines a contracting
	homotopy (with the inverse given by a finite sum on each vector), so
	the complex is acyclic.

	When the principal parts agree, the residual character vanishes on
	$\mathfrak n_+[[z]]$. By the semiregular bimodule property of
	$\mathcal V$, the complex is isomorphic as a complex of vector spaces
	to the one with zero character
	\cite[Proposition~3.1 and Lemma~3.2]{Arakawa2019}. Explicitly, in
	free-field coordinates the residual Taylor coefficients are removed
	by translating the negative simple-root $\beta$ creation modes. The
	semiregular factor has semi-infinite cohomology $\mathbb C$ in degree
	zero \cite{Voronov1993,Voronov1999}, leaving precisely the Heisenberg
	factor.

	Finally, the Wakimoto BRST complex induces the Miura homomorphism to
	the Heisenberg vertex algebra, and transporting this action by
	$\Delta_\psi$ produces the shifted Heisenberg fields
	\eqref{equation:meromorphic Heisenberg shift}, extending the monomial
	calculation of \cite[Lemma~3.2]{Arakawa2019}.
\end{proof}

Specializing the Cartan character in
Theorem~\ref{theorem:twisted DS irregular Wakimoto module} yields the
corresponding reduction for the irregular Whittaker modules
$\mathrm{Wh}^{(p)}_{\varphi,\chi}$ of
Definition~\ref{definition:universal irregular Whittaker module}.

\begin{corollary}
	\label{theorem:twisted DS Whittaker modules}
	Under the assumptions of
	Theorem~\ref{theorem:twisted DS irregular Wakimoto module}, let
	$\chi=(\chi_0,\ldots,\chi_p)\in\mathfrak h_p^*$ satisfy
	$\chi_p(h_\alpha)\neq0$ for all $\alpha\in\Delta_+$, and let
	$M_{H,\chi,\psi}^{(p)}$ denote $M_{H,\chi}^{(p)}$ equipped with
	the $\psi$-twisted $\mathcal W^\kappa(\mathfrak g)$-action
	\eqref{equation:meromorphic Heisenberg shift}. Then
	\begin{equation*}
		H^{j}_{\mathrm{DS},\psi}
		\bigl(\mathrm{Wh}^{(p)}_{\varphi,\chi}\bigr)
		\cong
		\begin{cases}
			M_{H,\chi,\psi}^{(p)},
			&j=0,\quad
			\operatorname{pp}_0(\psi(z)\,\dd z)=\varphi(z)\,\dd z,\\
			0,&\text{otherwise}.
		\end{cases}
	\end{equation*}
\end{corollary}

\begin{proof}
	Since $\chi_p$ is regular semisimple, the Wakimoto isomorphism of
	Theorem~\ref{theorem:Wakimoto isomorphic} descends to
	$\mathrm{Wh}^{(p)}_{\varphi,\chi}\xrightarrow{\sim}W^{(p)}_{\varphi,\chi}$.
	Because the BRST differential in the proof of
	Theorem~\ref{theorem:twisted DS irregular Wakimoto module} acts
	independently of the Heisenberg factor, specializing to
	$M_{H,\chi,\psi}^{(p)}$ yields the assertion.
\end{proof}

\section{The KZ--BPZ Correspondence}
\label{sec:ikz-bpz}

We establish the irregular KZ--BPZ correspondence for
$\widehat{\mathfrak{sl}}_{2}$ with multiple irregular insertions and
spin-$\frac{1}{2}$ Weyl modules, covering the marked-point KZ, quantum
isomonodromy, and constant-current Ward equations. We reduce this
system to scalar equations for the all-plus component $\mathcal{F}_{+}$,
formulate the BPZ system from the zeros of the Whittaker differential
and twisted Drinfeld--Sokolov reduction, and relate the two systems via
the prefactor $\Theta$ (Theorem~\ref{theorem:ikz-bpz-system}, with the
prefactor identities proved in Appendix~\ref{appendix:ikz-prefactor}).
We also treat lower pole-order strata, propose a higher-rank
generalization, and construct screening integral solutions.

\subsection{Irregular KZ and Quantum Isomonodromy Equations}
\label{subsection:ikz-affine}

We place irregular $\widehat{\mathfrak{sl}}_{2}$ modules of Poincar\'e
ranks $r_{1},\ldots,r_{M},r_{\infty}\geq1$ at $p_{1},\ldots,p_{M},\infty$ and
spin-$\tfrac{1}{2}$ affine Weyl modules at $z_{1},\ldots,z_{s}$, with all marked
points distinct and local coordinates $x-p_{a}$, $x-z_{i}$, and
$\zeta_{\infty}=x^{-1}$. Throughout the $\widehat{\mathfrak{sl}}_{2}$
analysis in this section,
finite irregular sites are labeled by $a,b\in\{1,\ldots,M\}$, irregular
sites including infinity by $\nu\in\{1,\ldots,M,\infty\}$, and spin
sites by $i,j\in\{1,\ldots,s\}$ when used as site
labels. Mode indices have the ranges indicated in each formula, while
$\alpha,\beta$ label the simple zeros of the Whittaker differential. We assume $\kappa=k+2\ne0$, normalize $(h\mid h)=2$, fix the
formal residues $\chi_{0}^{\nu}(h)$, and require
$\chi_{r_{\nu}}^{\nu}(h)\ne0$.

At each finite irregular site $p_{a}$, the cyclic Whittaker vector $w_{a}$
satisfies $\beta_{j}^{(a)}w_{a}=\varphi_{j}^{a} w_{a}$ for $j\geq0$ and
$\gamma_{l}^{(a)}w_{a}=0$ for $l>0$. At infinity, we impose the opposite
zero-mode polarization from the FMTV construction in
Subsection~\ref{example:rank one infinity FMTV connection}, namely
$\gamma_{l}^{(\infty)}w_{\infty}=0$ for $l\geq0$ and
$\beta_{j}^{(\infty)}w_{\infty}=\varphi_{j}^{\infty} w_{\infty}$ for $j\geq1$.
At every irregular site $\nu$, we have
$a_{j}^{(\nu)}w_{\nu}=\chi_{j}^{\nu}(h)w_{\nu}$ for $j\geq0$, with
$\varphi_{j}^{\nu}=\chi_{j}^{\nu}(h)=0$ for $j>r_{\nu}$. The Whittaker
differential $\psi(x)\,\dd x$ and the Cartan potential $V(x)$ are
defined by
\begin{align}
 \psi(x)&=\sum_{a}\sum_{j=0}^{r_{a}}\frac{\varphi_{j}^{a}}{(x-p_{a})^{j+1}}
               -\sum_{j=1}^{r_{\infty}}\varphi_{j}^{\infty} x^{j-1},
 \notag\\
 V(x)&=V_{\infty}(x)+\sum_{a} V_{a}(x),\qquad
 V_{\infty}(x)=-\sum_{j=1}^{r_{\infty}}\frac{\chi_{j}^{\infty}(h)}{j}x^{j},
 \notag\\
 V_{a}(x)&=\chi_{0}^{a}(h)\log(x-p_{a})
                -\sum_{j=1}^{r_{a}}\frac{\chi_{j}^{a}(h)}{j(x-p_{a})^{j}},
 \label{eq:ikz-pot}
\end{align}
on chosen local branches of the logarithms.

Evaluating a conformal block on the cyclic vectors and the standard
spin basis yields a column vector $\mathcal{F}$, and we denote mode
insertions on this column by hats. Because the block is dual to the
tensor product of modules, mode insertion reverses the order of
products; in particular, inserting $e,f,h$ at $z_{i}$ acts on the column
by $f^{(i)},e^{(i)},h^{(i)}$, respectively. Across the Whittaker
coefficient family, the commutation relation
$[\gamma_{-j}^{(\nu)},\beta_{l}^{(\nu)}]=-\delta_{j,l}$ ensures that
$\pd_{\varphi_{j}^{\nu}}+\gamma_{-j}^{(\nu)}$ commutes with the affine
currents, so we use the dual connection in the Whittaker coefficient directions
and take the evaluations to be horizontal for this connection. This
identifies $\widehat\gamma_{-j}^{(\nu)}=\pd_{\varphi_{j}^{\nu}}$ (with
$0\leq j\leq r_{a}$ at a finite site and $1\leq j\leq r_{\infty}$ at
infinity). For $n\geq0$ at $p_{a}$, the Wakimoto formulas yield
\begin{align}
 \widehat{e}_{n}^{(a)}&=\varphi_{n}^{a},\qquad
 \widehat{h}_{n}^{(a)}=\chi_{n}^{a}(h)-2\sum_{j\geq0}
                               \varphi_{n+j}^{a}\pd_{\varphi_{j}^{a}},
 \notag\\
 \widehat{f}_{n}^{(a)}
 &=\sum_{j\geq0}\chi_{n+j}^{a}(h)\pd_{\varphi_{j}^{a}}
           -\sum_{j,l\geq0}\varphi_{n+j+l}^{a}
                              \pd_{\varphi_{j}^{a}}\pd_{\varphi_{l}^{a}},
 \label{eq:ikz-current-modes}
\end{align}
and at infinity the same formulas hold for $n\geq1$ with the sums
restricted to $j,l\geq1$. In the spin basis, the irregular part of the
current matrix is therefore
\begin{align}
 A(x)&=\begin{pmatrix}A_{11}(x)&\psi(x)\\ A_{21}(x)&-A_{11}(x)\end{pmatrix}
 \notag\\
 &=\sum_{a}\sum_{n\geq0}\frac{1}{(x-p_{a})^{n+1}}
     \begin{pmatrix}\widehat{h}_{n}^{(a)}/2&\widehat{e}_{n}^{(a)}\\
                     \widehat{f}_{n}^{(a)}&-\widehat{h}_{n}^{(a)}/2\end{pmatrix}
 \notag\\
 &\quad-\sum_{n\geq1}x^{n-1}
     \begin{pmatrix}\widehat{h}_{n}^{(\infty)}/2&\widehat{e}_{n}^{(\infty)}\\
                     \widehat{f}_{n}^{(\infty)}&-\widehat{h}_{n}^{(\infty)}/2\end{pmatrix},
 \label{eq:ikz-M}
\end{align}
where the minus sign in the infinity sum reflects $\zeta_{\infty}=x^{-1}$.
Explicitly,
\begin{align*}
 A_{11}(x)
 &=\frac{V'(x)}{2}
  -\sum_{a}\sum_{n,j\geq 0}
     \frac{\varphi_{n+j}^{a}}{(x-p_{a})^{n+1}}\pd_{\varphi_{j}^{a}}
  +\sum_{n,j\geq 1}x^{n-1}\varphi_{n+j}^{\infty}\pd_{\varphi_{j}^{\infty}},\\
 A_{21}(x)
 &=\sum_{a}\sum_{n,j\geq 0}
    \frac{\chi_{n+j}^{a}(h)}{(x-p_{a})^{n+1}}\pd_{\varphi_{j}^{a}}
  -\sum_{a}\sum_{n,j,l\geq 0}
    \frac{\varphi_{n+j+l}^{a}}{(x-p_{a})^{n+1}}
                         \pd_{\varphi_{j}^{a}}\pd_{\varphi_{l}^{a}}\\
 &\quad-\sum_{n,j\geq 1}x^{n-1}\chi_{n+j}^{\infty}(h)\pd_{\varphi_{j}^{\infty}}
  +\sum_{n,j,l\geq 1}x^{n-1}\varphi_{n+j+l}^{\infty}
                    \pd_{\varphi_{j}^{\infty}}\pd_{\varphi_{l}^{\infty}}.
\end{align*}
All sums truncate by the rank conditions. In particular, the current
commutators give the divided-difference identities
\begin{equation}
 \begin{aligned}
 [A_{11}(x),\psi(y)]&=\frac{\psi(x)-\psi(y)}{x-y},\\
 [\psi(y),A_{21}(x)]&=2\frac{A_{11}(x)-A_{11}(y)}{x-y}.
 \end{aligned}
 \label{eq:ikz-divided-differences}
\end{equation}
At $y=x$ these give the ordering corrections used below. Throughout,
a prime denotes differentiation in the spectral variable, with all
parameters held fixed.

Equation~\eqref{equation:irregular KZ Hamiltonian with infinity}
provides the marked-point equations $\nabla_{\pd_{p_{a}}}^{\dagger}\mathcal{F}=0$
and $\nabla_{\pd_{z_{i}}}^{\dagger}\mathcal{F}=0$, with rank $r_{a}$ at $p_{a}$
and rank zero at $z_{i}$. Explicitly, the KZ equations in the $z_{i}$ directions read
\begin{align}
 \nabla_{\pd_{z_{i}}}^{\dagger}\mathcal{F}
 &=\bigl(\pd_{z_{i}}-\widehat{\mathcal{H}}_{i,\infty}^{\mathrm{irr}}\bigr)
       \mathcal{F}=0,
 \notag\\
 \kappa\widehat{\mathcal{H}}_{i,\infty}^{\mathrm{irr}}
 &=A^{(i)}(z_{i})+\sum_{j\ne i}\frac{\Omega_{00}^{(ij)}}{z_{i}-z_{j}},
 \label{eq:ikz-KZ}
\end{align}
where $A^{(i)}(x)$ acts as $A(x)$ on slot $i$ and $\Omega_{00}^{(ij)}$
is the exchange operator on slots $i,j$ minus $\tfrac{1}{2}$ times the
identity.

The constant $e$ Ward identity expresses the insertion of
$\beta_{0}^{(\infty)}$ as $-\sum_{a}\varphi_{0}^{a}-\sum_{i} f^{(i)}$, while the
constant $h$ and $f$ Ward equations take the form
\begin{equation}
 \left(\sum_{\nu}\widehat{h}_{0}^{(\nu)}
                         +\sum_{i} h^{(i)}\right)\mathcal{F}=0,\qquad
 \left(\sum_{\nu}\widehat{f}_{0}^{(\nu)}
                         +\sum_{i} e^{(i)}\right)\mathcal{F}=0.
 \label{eq:ikz-zero-modes}
\end{equation}
Here $\widehat{f}_{0}^{(\infty)}$ is given by \eqref{eq:ikz-current-modes}
with $j,l\geq1$, and the same index restriction for
$\widehat{h}_{0}^{(\infty)}$ is accompanied by an additive shift of $2$,
since $\gamma_{0}\beta_{0}w_{\infty}=-w_{\infty}$.

\paragraph{Sugawara Ward operator and quantum isomonodromy.}
The free-field Sugawara modes supply Ward representatives for the
quantum isomonodromy connection of
Subsection~\ref{subsection:irregular type connection on covacua}. For
$1\leq j\leq r_{\nu}$, \eqref{equation:left irregular momentum operator}
gives $P_{\nu,j}^{1}=a_{-j}^{(\nu)}/(2\kappa j)$, so by the dual
connection \eqref{equation:dual irregular type connection on conformal blocks}
mode insertion on a horizontal evaluation acts as
$\widehat{a}_{-j}^{(\nu)}=2\kappa j\pd_{\chi_{j}^{\nu}(h)}$. From the
free-field Sugawara stress tensor
\begin{equation*}
 T_{\mathrm{Sug}}=\normal{\beta\partial\gamma}
   +\frac{1}{4\kappa}\normal{a^{2}}-\frac{1}{2\kappa}\partial a,
\end{equation*}
inserting the negative modes in $a_{-j}a_{n+j}$ and
$j\gamma_{-j}\beta_{n+j}$ yields
\begin{align}
 \kappa\mathcal{L}_{n}^{\mathrm{Sug},(\nu)}
 &=\tfrac{1}{4}\sum_{j=0}^{n}\chi_{j}^{\nu}(h)\chi_{n-j}^{\nu}(h)
                      +\tfrac{n+1}{2}\chi_{n}^{\nu}(h)
 \notag\\
 &\quad+\kappa\sum_{j\geq1}j\bigl(
        \chi_{n+j}^{\nu}(h)\pd_{\chi_{j}^{\nu}(h)}
                          +\varphi_{n+j}^{\nu}\pd_{\varphi_{j}^{\nu}}\bigr),
 \qquad n\geq0.
 \label{eq:ikz-Sug-modes}
\end{align}
The irregular contributions to the Sugawara Ward operator at $x$ are
accordingly
\begin{align}
 \mathcal{H}_{x}^{\mathrm{Sug,irr}}
 &=\sum_{a}\left(\frac{\pd_{p_{a}}}{x-p_{a}}
     +\sum_{n=0}^{2r_{a}}\frac{\mathcal{L}_{n}^{\mathrm{Sug},(a)}}{(x-p_{a})^{n+2}}\right)
 \notag\\
 &\quad+\sum_{n=2}^{2r_{\infty}}x^{n-2}\mathcal{L}_{n}^{\mathrm{Sug},(\infty)},
 \label{eq:ikz-affine-ward}
\end{align}
where the derivatives $\pd_{p_{a}}$ hold the coefficients in the local
coordinates $x-p_{a}$ fixed.

Inserting a vacuum module at $x$ and moving the two currents of its
Sugawara descendant onto the other insertions produces the symmetrized
quadratic expression in \eqref{eq:ikz-M} and the spin residues. Its
purely irregular part is
$S(x):=A_{11}(x)^{2}+\psi(x)A_{21}(x)-A_{11}'(x)$ (with the ordering
correction from \eqref{eq:ikz-divided-differences}), while the spin
insertions contribute mixed terms $A^{(i)}(x)/(x-z_{i})$, pairwise
Casimirs, and double poles of coefficient $3/4$. Subtracting these
double poles and using \eqref{eq:ikz-KZ} to cancel the simple poles at
$z_{i}$ yields $\mathcal{U}(x)\mathcal{F}=0$, with
\begin{align}
 \mathcal{U}(x)
 &=\kappa\mathcal{H}_{x}^{\mathrm{Sug,irr}}
       -A_{11}(x)^{2}-\psi(x)A_{21}(x)+A_{11}'(x)
 \notag\\
 &\quad-\sum_{i}\frac{A^{(i)}(x)-A^{(i)}(z_{i})}{x-z_{i}}.
 \label{eq:ikz-U}
\end{align}
At each $p_{a}$, the residue of the quadratic current expression equals
$\kappa$ times the KZ Hamiltonian
\eqref{equation:irregular KZ Hamiltonian with infinity} via
\eqref{equation:Laurent expansion for irregular KZ}--\eqref{equation:Laurent expansion at infinity for irregular KZ},
so the simple-pole coefficients of \eqref{eq:ikz-U} recover the
$p_{a}$-position equations.

Since $x^{1-n}\pd_{x}=-\zeta_{\infty}^{n+1}\pd_{\zeta_{\infty}}$ at
infinity, global translation and dilation yield
\begin{equation}
 \begin{aligned}
  \left(\mathcal{L}_{1}^{\mathrm{Sug},(\infty)}
                   -\sum_{a}\pd_{p_{a}}-\sum_{i}\pd_{z_{i}}\right)\mathcal{F}&=0,\\
  \left[\mathcal{L}_{0}^{\mathrm{Sug},(\infty)}
    -\sum_{a}\bigl(p_{a}\pd_{p_{a}}+\mathcal{L}_{0}^{\mathrm{Sug},(a)}\bigr)
    -\sum_{i} z_{i}\pd_{z_{i}}-\frac{3s}{4\kappa}\right]\mathcal{F}&=0.
 \end{aligned}
 \label{eq:ikz-affine-global}
\end{equation}

Because $\chi_{r_{\nu}}^{\nu}(h)\ne0$, the Ward equations for
$n=r_{\nu}-j$ ($1\leq j\leq r_{\nu}$) form a triangular system with
diagonal entries $\kappa j\chi_{r_{\nu}}^{\nu}(h)$ in
\eqref{eq:ikz-Sug-modes}, just as in
Proposition~\ref{prop:vir-heisenberg-localization}. Explicitly, one
extracts the $(x-p_{a})^{-n-2}$ coefficient of \eqref{eq:ikz-U} at
$p_{a}$, the $x^{n-2}$ coefficient for $n\geq2$ at infinity, and
\eqref{eq:ikz-affine-global} for $n=0,1$ after substituting the
finite-site equations. Solving this triangular system yields the quantum
isomonodromy equations
\begin{equation*}
 \nabla_{\pd_{\chi_{j}^{\nu}(h)}}^{\dagger}\mathcal{F}
 =\bigl(\pd_{\chi_{j}^{\nu}(h)}-\widehat{H}_{\nu,j}^{1}\bigr)\mathcal{F}=0
\end{equation*}
of Subsection~\ref{subsection:irregular type connection on covacua}.

For $n\geq r_{a}$ at $p_{a}$, the Sugawara modes cancel the matching
polar terms of $S(x)$, so $\mathcal{U}(x)$ has pole order at most
$r_{a}+1$ at $p_{a}$. Similarly, at infinity its polynomial part has
degree at most $r_{\infty}-2$ (with $\mathcal{U}(x)=O(x^{-1})$ for
$r_{\infty}=1$). For $r_{\infty}\geq2$, mode $n=r_{\infty}$ pairs the
top modes at infinity with the total zero modes, giving the
$x^{r_{\infty}-2}$ coefficient
\begin{equation}
 \frac{\chi_{r_{\infty}}^{\infty}(h)}{2}
    \left(\sum_{\nu}\widehat{h}_{0}^{(\nu)}+\sum_{i} h^{(i)}\right)
 +\varphi_{r_{\infty}}^{\infty}
    \left(\sum_{\nu}\widehat{f}_{0}^{(\nu)}+\sum_{i} e^{(i)}\right).
 \label{eq:ikz-highest-mode}
\end{equation}
For $r_{\infty}=1$, setting $D_{i}=\kappa\nabla_{\pd_{z_{i}}}^{\dagger}$
and denoting the translation operator in \eqref{eq:ikz-affine-global} by
$\mathcal{W}_{1}^{\mathrm{Sug}}$, taking $[x^{-1}]\mathcal{U}(x)$
directly gives
\begin{align}
 [x^{-1}]\mathcal{U}(x)
 &=\frac{\chi_{1}^{\infty}(h)}{2}
     \left(\sum_{\nu}\widehat{h}_{0}^{(\nu)}+\sum_{i}h^{(i)}\right)
 \notag\\
 &\quad+\varphi_{1}^{\infty}
     \left(\sum_{\nu}\widehat{f}_{0}^{(\nu)}+\sum_{i}e^{(i)}\right)
       -\kappa\mathcal{W}_{1}^{\mathrm{Sug}}-\sum_{i}D_{i}.
 \label{eq:ikz-rank-one-infinity}
\end{align}
Thus \eqref{eq:ikz-KZ}, \eqref{eq:ikz-zero-modes}, \eqref{eq:ikz-U},
and \eqref{eq:ikz-affine-global} recover the full system of irregular
KZ, quantum isomonodromy, and constant-current Ward equations.

\subsection{Reduction of the KZ Equations}
\label{subsection:ikz-reduction}

\paragraph{Spin-component recursion.}
Write $\mathcal{F}_{I}$ for the spin component carrying minus spins at the
sites in $I$ and $\mathcal{F}_{+}=\mathcal{F}_{\varnothing}$ for the all-plus
component. Introduce the diagonal current on the all-plus component
and its constant Laurent coefficient at $z_{i}$:
\begin{equation*}
 C(x)=A_{11}(x)+\frac{1}{2}\sum_{i}\frac{1}{x-z_{i}},\qquad
 C_{i}=A_{11}(z_{i})+\frac{1}{2}\sum_{j\ne i}\frac{1}{z_{i}-z_{j}}.
\end{equation*}
Write $b(x)=\psi'(x)/\psi(x)$. Throughout,
$\operatorname{Reg}_{x=y}$ denotes the constant Laurent coefficient of
an operator with derivatives ordered to the right. On the open locus
where $\psi(z_{i})\ne0$ for every $i$, the $I$-component of
\eqref{eq:ikz-KZ} for $i\notin I$ reads
\begin{align}
 \psi(z_{i})\mathcal{F}_{I\cup\{i\}}
 &=\left(\kappa\pd_{z_{i}}-C_{i}
              +\sum_{j\in I}\frac{1}{z_{i}-z_{j}}\right)\mathcal{F}_{I}
 \notag\\
 &\quad-\sum_{j\in I}
    \frac{\mathcal{F}_{(I\setminus\{j\})\cup\{i\}}}{z_{i}-z_{j}}.
 \label{eq:ikz-component-recursion}
\end{align}
In particular, for $I=\varnothing$ we have
\begin{equation}
 \psi(z_{i})\mathcal{F}_{\{i\}}
  =\left(\kappa\pd_{z_{i}}-C_{i}\right)\mathcal{F}_{+}.
 \label{eq:ikz-one-spin}
\end{equation}
Define the operator $\mathcal{K}_{i}$ by substituting
\eqref{eq:ikz-one-spin} for the one-minus components on the right-hand
side of
\begin{align}
 \mathcal{K}_{i}\mathcal{F}_{+}=\psi(z_{i})\Bigg[
 &\left(\kappa\pd_{z_{i}}+C_{i}\right)\mathcal{F}_{\{i\}}
 \notag\\
 &-A_{21}(z_{i})\mathcal{F}_{+}
              -\sum_{j\ne i}\frac{\mathcal{F}_{\{j\}}}{z_{i}-z_{j}}\Bigg],
 \label{eq:ikz-ordered}
\end{align}
so that the $\{i\}$-row of the $z_{i}$ equation becomes
$\mathcal{K}_{i}\mathcal{F}_{+}=0$.

\paragraph{Projection to the all-plus component.}
Include the spin contributions in the full Sugawara Ward operator
\begin{equation*}
 \mathcal{H}_{x}^{\mathrm{Sug}}
 =\mathcal{H}_{x}^{\mathrm{Sug,irr}}
   +\sum_{i}\left(\frac{\pd_{z_{i}}}{x-z_{i}}
                 +\frac{3}{4\kappa(x-z_{i})^{2}}\right).
\end{equation*}
The all-plus row of \eqref{eq:ikz-U}, with the one-minus components
eliminated by \eqref{eq:ikz-one-spin}, is equivalently
\begin{equation}
 \mathcal{U}_{+}(x)\mathcal{F}_{+}
 =\left(\kappa\mathcal{H}_{x}^{\mathrm{Sug}}-C(x)^{2}+C'(x)
                  -\psi(x)A_{21}(x)\right)\mathcal{F}_{+}
       -\psi(x)\sum_{i}\frac{\mathcal{F}_{\{i\}}}{x-z_{i}}.
 \label{eq:ikz-Uplus}
\end{equation}
Indeed, $C(x)^{2}-C'(x)$ incorporates the diagonal spin contributions,
including the double poles $3/(4(x-z_{i})^{2})$, and the diagonal
pairwise Casimirs by partial fractions. The apparent simple poles at
$z_{i}$ cancel by \eqref{eq:ikz-one-spin}.

Since $C(x)=1/(2(x-z_{i}))+C_{i}+O(x-z_{i})$, we have
$\operatorname{Reg}_{x=z_{i}}(C(x)^{2}-C'(x))=C_{i}^{2}$.
Taking the regular part of \eqref{eq:ikz-Uplus} at $z_{i}$ and
subtracting it from \eqref{eq:ikz-ordered} cancels $A_{21}(z_{i})$
and all one-minus components other than $\mathcal{F}_{\{i\}}$.
The regular part of $\psi(x)\mathcal{F}_{\{i\}}/(x-z_{i})$ is
$\psi'(z_{i})\mathcal{F}_{\{i\}}$. Using
$[C_{i},\psi(z_{i})]=\psi'(z_{i})$ and \eqref{eq:ikz-one-spin} gives
\begin{align}
 \mathcal{K}_{i}-\mathcal{U}_{+}(z_{i})
 &=\left(\kappa\pd_{z_{i}}+C_{i}-\kappa b(z_{i})\right)
       \left(\kappa\pd_{z_{i}}-C_{i}\right)
       +C_{i}^{2}
 \notag\\
 &\quad-\kappa\operatorname{Reg}_{x=z_{i}}\mathcal{H}_{x}^{\mathrm{Sug}}.
 \label{eq:ikz-affine-difference}
\end{align}

\begin{lemma}
 \label{lemma:ikz-reduction}
 On the open locus where $\psi(z_{i})\ne0$ for every $i$, a local
 solution $\mathcal{F}$ of the irregular KZ, quantum isomonodromy, and
 constant-current Ward equations is uniquely determined
 by its all-plus component $\mathcal{F}_{+}$, which satisfies
 \begin{equation*}
  \mathcal{U}_{+}(x)\mathcal{F}_{+}=0,\qquad
  \bigl(\mathcal{K}_{i}-\mathcal{U}_{+}(z_{i})\bigr)\mathcal{F}_{+}=0,
 \end{equation*}
 together with the all-plus constant-current and global Sugawara Ward
 equations \eqref{eq:ikz-zero-modes} and \eqref{eq:ikz-affine-global}.
 Conversely, any local solution $\mathcal{F}_{+}$ of these scalar
 equations uniquely reconstructs a local solution of this system
 via \eqref{eq:ikz-component-recursion}.
\end{lemma}

\begin{proof}
 The operators $D_{i}=\kappa\nabla^{\dagger}_{\pd_{z_{i}}}$ commute by
 flatness of the irregular KZ connection. Equation
 \eqref{eq:ikz-component-recursion} determines the components of
 cardinality $|I|+1$ from those of cardinality $|I|$. Suppose these
 equations hold through cardinality $|I|$ and take distinct $i,j\notin I$.
 The $I$-component of $[D_{i},D_{j}]\mathcal{F}=0$ then reduces to
 \begin{equation*}
  \psi(z_{i})(D_{j}\mathcal{F})_{I\cup\{i\}}
  =\psi(z_{j})(D_{i}\mathcal{F})_{I\cup\{j\}}.
 \end{equation*}
 The terms involving $\mathcal{F}_{I\cup\{i,j\}}$ cancel in this equality,
 so the two prescriptions for this component agree. Induction therefore
 constructs a unique column satisfying \eqref{eq:ikz-component-recursion}.

 It remains to impose $(D_{i}\mathcal{F})_{I}=0$ for $i\in I$.
 For $I=\{i\}$ this is $\mathcal{K}_{i}\mathcal{F}_{+}=0$.
 If $j\in I\setminus\{i\}$, take the $I\setminus\{j\}$-component
 of $D_{j}D_{i}\mathcal{F}=D_{i}D_{j}\mathcal{F}$. All terms vanish
 by the equations already imposed at smaller cardinalities and by
 \eqref{eq:ikz-component-recursion}, except for
 $-\psi(z_{j})(D_{i}\mathcal{F})_{I}$. This proves the remaining
 $z_{i}$ equations by induction.

 Since the full quadratic
 Gaudin expression commutes with each of its spin residues
 $\kappa\widehat{\mathcal{H}}_{i,\infty}^{\mathrm{irr}}$
 \cite{FeiginFrenkelToledanoLaredo2010}, removing the spin residues and
 scalar double poles preserves this commutation relation. Reversed mode
 insertion in $[L_{n}^{\mathrm{Sug}},J_{l}]=-lJ_{n+l}$ gives
 \begin{equation*}
  [\mathcal{H}_{x}^{\mathrm{Sug,irr}},\,\kappa\widehat{\mathcal{H}}_{i,\infty}^{\mathrm{irr}}]
     =\pd_{z_{i}}\left(\frac{A^{(i)}(x)-A^{(i)}(z_{i})}{x-z_{i}}\right),
 \end{equation*}
 where at a finite irregular site the term $(x-p_{a})^{-1}\pd_{p_{a}}$ acts
 on the pole factors in the Hamiltonian; this accounts for the $z_{i}$
 derivative in $[D_{i},\mathcal{U}(x)]=0$. The same mode commutator shows
 that $D_{i}$ commutes with the translation operator and has commutator
 $-D_{i}$ with the dilation operator in \eqref{eq:ikz-affine-global},
 while diagonal $\mathfrak{sl}_{2}$ invariance ensures compatibility with
 the constant-current Ward equations. These commutators therefore
 propagate the Ward equations for $\mathcal{F}_{+}$ through
 \eqref{eq:ikz-component-recursion} whenever the $z_{i}$ equations hold.
\end{proof}

\subsection{Associated BPZ System}
\label{subsection:ikz-bpz}

\paragraph{Separation of variables.}
Fix pole orders $0\leq d_{a}\leq r_{a}+1$ and $2\leq d_{\infty}\leq r_{\infty}+1$
for $\psi(x)\,\dd x$ (requiring $\psi(p_{a})\ne0$ if $d_{a}=0$), and work
locally on the locus where the finite zeros $q_{\alpha}$ are simple and
disjoint from all marked points; in particular, $\psi(z_{i})\ne0$. The
divisor of $\psi(x)\,\dd x$ yields the factorization
\begin{equation}
 \psi(x)=u\,\frac{\prod_{\alpha=1}^{m}(x-q_{\alpha})}
                    {\prod_{a}(x-p_{a})^{d_{a}}},
 \qquad m=d_{\infty}+\sum_{a} d_{a}-2,\qquad
 u=-\varphi_{d_{\infty}-1}^{\infty}\ne0.
 \label{eq:ikz-roots}
\end{equation}
At fixed positions, $u$ and the ordered roots $q_{\alpha}$ form local
coordinates on this stratum. This is the separation of variables
associated with the raising current
\cite{RibaultTeschner2005,GaiottoLamyPoirier2013}. In particular,
\begin{equation*}
 b(x)=\sum_{\alpha}\frac{1}{x-q_{\alpha}}-\sum_{a}\frac{d_{a}}{x-p_{a}}.
\end{equation*}

Set $\mathcal{D}_{x}=A_{11}(x)-V'(x)/2$. By
\eqref{eq:ikz-divided-differences},
$\mathcal{D}_{x}\psi(y)=(\psi(x)-\psi(y))/(x-y)$. On a fixed pole-order
stratum, $\mathcal{D}_{x} u=0$, so differentiating $\psi(q_{\alpha})=0$
gives $0=\psi(x)/(x-q_{\alpha})+\psi'(q_{\alpha})\mathcal{D}_{x}q_{\alpha}$,
and hence
\begin{equation}
 A_{11}(x)=\tfrac{1}{2} V'(x)
           -\sum_{\alpha}\frac{\psi(x)}{(x-q_{\alpha})\psi'(q_{\alpha})}
                                                \pd_{q_{\alpha}}.
 \label{eq:ikz-root-fields}
\end{equation}
Similarly, the Whittaker and $p_{a}$ derivatives in
$\mathcal{H}_{x}^{\mathrm{Sug,irr}}$ send $\psi(y)$ to
$\pd_{y}((\psi(x)-\psi(y))/(x-y))$: at $p_{a}$, differentiating the
divided difference of $(y-p_{a})^{-j-1}$ reproduces
$(x-p_{a})^{-1}\pd_{p_{a}}$ and the terms
$j\varphi_{n+j}^{a}\pd_{\varphi_{j}^{a}}$ in \eqref{eq:ikz-Sug-modes}.
In the coordinates $(p_{a},u,q_{\alpha})$, the $\pd_{p_{a}}$ term
remains $(x-p_{a})^{-1}\pd_{p_{a}}$ (at fixed $u,q_{\alpha}$), the
coefficient of $\pd_{q_{\alpha}}$ in $\mathcal{H}_{x}^{\mathrm{Sug,irr}}$
is $1/(x-q_{\alpha})-\psi(x)/((x-q_{\alpha})^{2}\psi'(q_{\alpha}))$,
and $u$ is fixed by degree comparison at infinity. Hence these vector
fields preserve the pole-order stratum.

All evaluations below are made after ordering derivatives to the right.
In particular, $\mathcal{D}_{x}|_{x=q_{\alpha}}=-\pd_{q_{\alpha}}$, and
the chain rule on $x$-independent functions gives
$(\mathcal{D}_{x}^{2}-\pd_{x}\mathcal{D}_{x})|_{x=q_{\alpha}}
=-\pd_{q_{\alpha}}\circ(\mathcal{D}_{x}|_{x=q_{\alpha}})
=\pd_{q_{\alpha}}^{2}$. Since the multiplication part of $C(x)$ is
independent of the Whittaker parameters before evaluation, we obtain
\begin{equation}
 \left.(C(x)^{2}-C'(x))\right|_{x=q_{\alpha}}
 =C(q_{\alpha})^{2},\qquad
 C(q_{\alpha})=-\pd_{q_{\alpha}}+\frac{V'(q_{\alpha})}{2}
                   +\frac{1}{2}\sum_{i}\frac{1}{q_{\alpha}-z_{i}},
 \label{eq:ikz-root-quadratic}
\end{equation}
where the square on the right is composed after evaluation. Thus
\eqref{eq:ikz-Uplus} at $x=q_{\alpha}$ reduces to
$\mathcal{U}_{+}(q_{\alpha})=\kappa\mathcal{H}_{q_{\alpha}}^{\mathrm{Sug}}
-C(q_{\alpha})^{2}$.

\paragraph{Li's twists and BPZ equations.}
We apply Li's twist \eqref{equation:meromorphic Heisenberg shift} using
the local coefficient of $\psi(x)\,\dd x$ at each point. At $p_{a}$, its
principal part matches the Whittaker character, whereas at infinity its
residue equals $-\sum_{a}\varphi_{0}^{a}$ by the residue theorem. In the
opposite zero-mode polarization, the BRST differential on
$\mathbb{C}[\beta_{0}]\otimes\Lambda(c_{0})$ is multiplication by
$c_{0}(\beta_{0}+\sum_{a}\varphi_{0}^{a})$, whose one-dimensional cohomology in
degree one imposes the same value of $\beta_{0}^{(\infty)}$ as the
constant $e$ Ward identity on $\mathcal{F}_{+}$. All other modes reduce as
in Section~\ref{section:twisted DS reduction}, giving the shifted
Heisenberg character
$\widetilde\chi_{j}^{\nu}(h)=\chi_{j}^{\nu}(h)+\delta_{j,0}\kappa d_{\nu}$. At
$z_{i}$, the twist is regular and the spin-$\tfrac{1}{2}$ Weyl module reduces
to the $(2,1)$ Virasoro module. At $q_{\alpha}$, the simple zero
twists the propagated affine vacuum to charge $-\kappa$, producing the
$(1,2)$ module. For irrational $\kappa$, these identifications follow from
Subsection~\ref{subsection:twisted DS reduction}.

The reduced stress tensor agrees with the Virasoro modes of
Section~\ref{section:irregular Heisenberg and BPZ}:
\begin{equation}
 \kappa L_{n}=\tfrac{1}{4}\sum_{j}\normal{a_{j} a_{n-j}}
                      -\tfrac{\kappa-1}{2}(n+1)a_{n}.
 \label{eq:ikz-ff}
\end{equation}
The charges $1$ and
$-\kappa$ yield, respectively, the weights $h_{2,1}$ and $h_{1,2}$ and
the null-vector relations \eqref{equation:21 Virasoro null vector} and
\eqref{equation:12 Virasoro null vector}. In the normalization
of Subsection~\ref{subsection:ikz-prefactor}, the negative Heisenberg insertions act as
$2\kappa j\pd_{\chi_{j}^{\nu}(h)}$, giving the Virasoro modes
\begin{align}
 \kappa\mathcal{L}_{n}^{(\nu)}
 &=\tfrac{1}{4}\sum_{j=0}^{n}\widetilde\chi_{j}^{\nu}(h)
                          \widetilde\chi_{n-j}^{\nu}(h)
     -\tfrac{\kappa-1}{2}(n+1)\widetilde\chi_{n}^{\nu}(h)
 \notag\\
 &\quad+\kappa\sum_{j\geq1}j\chi_{n+j}^{\nu}(h)\pd_{\chi_{j}^{\nu}(h)},
 \qquad n\geq0.
 \label{eq:ikz-Ln}
\end{align}
Denote by $\mathcal{H}_{x}^{\mathrm{irr}}$ the operator
\eqref{eq:ikz-affine-ward} with $\mathcal{L}_{n}^{(\nu)}$ in place of
$\mathcal{L}_{n}^{\mathrm{Sug},(\nu)}$, where the $p_{a}$ derivatives now
keep the roots and Cartan coefficients fixed. For $y=z_{i}$ or
$q_{\alpha}$, the Ward operator
\eqref{equation:irregular BPZ Ward Hamiltonian} becomes
\begin{equation}
 \mathcal{H}_{y}=\mathcal{H}_{y}^{\mathrm{irr}}
       +\sum_{y'\ne y}\left(\frac{\pd_{y'}}{y-y'}
                      +\frac{\Delta_{y'}}{(y-y')^{2}}\right),
 \qquad \Delta_{z_{i}}=h_{2,1},\quad \Delta_{q_{\alpha}}=h_{1,2},
 \label{eq:ikz-BPZ-ward}
\end{equation}
with the sum running over the remaining points among $z_{i},q_{\alpha}$.
The null-vector relations underlying
\eqref{equation:21 irregular BPZ equation} and
\eqref{equation:irregular BPZ equation} give the BPZ equations for the
reduced block $\mathcal{G}$:
\begin{equation}
 E_{z_{i}}\mathcal{G}=E_{q_{\alpha}}\mathcal{G}=0,\qquad
 E_{z_{i}}=\pd_{z_{i}}^{2}-\kappa^{-1}\mathcal{H}_{z_{i}},\qquad
 E_{q_{\alpha}}=\pd_{q_{\alpha}}^{2}-\kappa\mathcal{H}_{q_{\alpha}},
 \label{eq:ikz-E}
\end{equation}
accompanied by the global Virasoro Ward equations of translation and
dilation,
\begin{equation}
 \begin{aligned}
  \left(\mathcal{L}_{1}^{(\infty)}
      -\sum_{a}\pd_{p_{a}}-\sum_{i}\pd_{z_{i}}-\sum_{\alpha}\pd_{q_{\alpha}}\right)\mathcal{G}&=0,\\
  \left[\mathcal{L}_{0}^{(\infty)}
   -\sum_{a}\bigl(p_{a}\pd_{p_{a}}+\mathcal{L}_{0}^{(a)}\bigr)
   -\sum_{i} z_{i}\pd_{z_{i}}-\sum_{\alpha} q_{\alpha}\pd_{q_{\alpha}}
   -s h_{2,1}-m h_{1,2}\right]\mathcal{G}&=0.
 \end{aligned}
 \label{eq:ikz-vir-global}
\end{equation}

\subsection{The Prefactor}
\label{subsection:ikz-prefactor}
Define the prefactor relating the two conformal blocks by
\begin{align}
 \Theta={}&u^{-(\chi_{0}^{\infty}(h)+\sum_{a}\chi_{0}^{a}(h)+2)/2}
                     \prod_{i}\psi(z_{i})^{-1/2}
 \notag\\
 &\times
 \frac{\displaystyle\prod_{\alpha<\beta}(q_{\alpha}-q_{\beta})^{\kappa/2}
                 \prod_{a<b}(p_{a}-p_{b})^{\kappa d_{a} d_{b}/2}}
      {\displaystyle\prod_{\alpha,a}(q_{\alpha}-p_{a})^{\kappa d_{a}/2}}
 \notag\\
 &\times\exp\!\left(\tfrac{1}{2}\sum_{a} d_{a}(V-V_{a})(p_{a})
                         -\tfrac{1}{2}\sum_{\alpha} V(q_{\alpha})\right),
 \label{eq:ikz-theta}
\end{align}
where $(V-V_{a})(p_{a})$ is the regular part of $V$ at $p_{a}$, with
all powers taken on compatible local branches.
Set $\delta=\chi_{0}^{\infty}(h)+\sum_{a}\chi_{0}^{a}(h)+s+2$ and
$\mathcal{G}=\Theta\mathcal{F}_{+}$. The all-plus Cartan Ward equation
becomes
\begin{equation}
 2u\pd_{u}\mathcal{F}_{+}=\delta\mathcal{F}_{+},
 \label{eq:ikz-cartan}
\end{equation}
so $\mathcal{G}$ is independent of $u$.

To express $\Theta$ as a ratio of free-field Wick contraction factors
(used in Appendix~\ref{appendix:ikz-prefactor} and
Subsection~\ref{subsection:ikz-integrals}), consider finite sites $y$ of
ranks $r_{y}\geq0$ with coefficients $C_{y,j}$, and set
\begin{equation*}
 \mathcal{P}_{y}=\sum_{j=0}^{r_{y}}
                \frac{C_{y,j}}{j!}\pd_{y}^{j},
 \qquad
 J(x)=V_{\infty}'(x)+\sum_{y}\mathcal{P}_{y}\frac{1}{x-y},
\end{equation*}
together with the nonvanishing contraction factor (for a fixed ordering
of the sites, with derivatives acting at fixed local coefficients)
\begin{equation*}
 \mathscr{B}=\exp\left(\frac{1}{2\kappa}\left(
  \sum_{y<y'}\mathcal{P}_{y}\mathcal{P}_{y'}\log(y-y')
  +\sum_{y}\mathcal{P}_{y}V_{\infty}(y)\right)\right).
\end{equation*}
Taking coefficients $\chi_{j}^{a}(h)$ at $p_{a}$ and rank-zero charges
$1$ at $z_{i}$ (with $\mathcal{P}_{a}=\sum_{j=0}^{r_{a}}\chi_{j}^{a}(h)\pd_{p_{a}}^{j}/j!$)
gives
\begin{align}
 \mathscr{B}_{0}={}&
 \prod_{i<j}(z_i-z_j)^{1/(2\kappa)}
       \exp\!\left(\frac{1}{2\kappa}\sum_i V(z_i)\right)\notag\\
 &\times\exp\!\left[\frac{1}{2\kappa}\left(
     \sum_{a<b}\mathcal P_a \mathcal P_b\log(p_a-p_b)
       +\sum_a \mathcal P_a V_\infty(p_a)\right)\right].
\label{eq:ikz-B0}
\end{align}
Replacing $\chi_{j}^{a}(h)$ by $\widetilde\chi_{j}^{a}(h)$ at $p_{a}$
and adding rank-zero charges $-\kappa$ at $q_{\alpha}$ defines
$\mathscr{B}_{\psi}$, with currents
$J_{0}(x)=V'(x)+\sum_{i}(x-z_{i})^{-1}$ and
$J_{\psi}(x)=J_{0}(x)-\kappa b(x)$. Both $\mathscr{B}_{0}$ and
$\mathscr{B}_{\psi}$ are independent of $u$, and
\begin{equation}
 \Theta=u^{-\delta/2}\frac{\mathscr{B}_{\psi}}{\mathscr{B}_{0}}.
 \label{eq:ikz-theta-free-field}
\end{equation}

Differentiating \eqref{eq:ikz-theta} gives $\pd_{z_{i}}\log\Theta=-\frac{1}{2}b(z_{i})$ and
\begin{equation*}
 \pd_{q_{\alpha}}\log\Theta
 =-\frac{1}{2}V'(q_{\alpha})
 +\frac{\kappa}{2}\left(\sum_{\beta\ne\alpha}\frac{1}{q_{\alpha}-q_{\beta}}
                  -\sum_{a}\frac{d_{a}}{q_{\alpha}-p_{a}}\right)
 -\frac{1}{2}\sum_{i}\frac{1}{q_{\alpha}-z_{i}}.
\end{equation*}
Similarly, the shifts of $a_{-j}^{(a)}/\kappa$ and
$a_{-j}^{(\infty)}/\kappa$,
\begin{equation}
 \sum_{\alpha}(q_{\alpha}-p_{a})^{-j}
          -\sum_{b\ne a}d_{b}(p_{b}-p_{a})^{-j},
 \qquad
 \sum_{\alpha} q_{\alpha}^{j}-\sum_{a} d_{a} p_{a}^{j},
 \label{eq:ikz-time-shifts}
\end{equation}
equal $2j\pd_{\chi_{j}^{\nu}(h)}\log\Theta$ at the corresponding site,
so conjugation by $\Theta$ makes the twisted negative Heisenberg modes
act as $2\kappa j\pd_{\chi_{j}^{\nu}(h)}$, as used in \eqref{eq:ikz-Ln}.

The local Li-twist formula \eqref{eq:li-twisted-conformal-vector}
motivates combining the Sugawara and full Cartan Ward operators as
\begin{equation}
 \mathcal{M}(x)=\kappa\mathcal{H}_{x}^{\mathrm{Sug}}
     +\kappa\bigl(C'(x)-b(x)C(x)\bigr)
     +\frac{\kappa^{2}}{4}b(x)^{2}
     -\frac{\kappa(\kappa-1)}{2}b'(x).
 \label{eq:ikz-meromorphic-ward}
\end{equation}
Denote the global translation and dilation operators on the left of
\eqref{eq:ikz-affine-global} and \eqref{eq:ikz-vir-global} by
$\mathcal{W}_{n}^{\mathrm{Sug}}$ and $\mathcal{W}_{n}$ ($n=0,1$),
respectively.

\begin{lemma}
 \label{lemma:ikz-meromorphic-ward}
 On the chart \eqref{eq:ikz-roots}, the prefactor \eqref{eq:ikz-theta} satisfies
 \begin{equation}
  \Theta\mathcal{M}(x)\Theta^{-1}
  =\kappa\mathcal{H}_{x}^{\mathrm{irr}}
    +\kappa\sum_{y}\left(\frac{\pd_{y}}{x-y}
                       +\frac{\Delta_{y}}{(x-y)^{2}}\right),
  \label{eq:ikz-Ws}
 \end{equation}
 where $y$ ranges over $z_{i}$ and $q_{\alpha}$ with weights as in
 \eqref{eq:ikz-BPZ-ward}, together with the global Ward conjugations
 \begin{equation}
  \Theta\mathcal{W}_{1}^{\mathrm{Sug}}\Theta^{-1}=\mathcal{W}_{1},\qquad
  \Theta\mathcal{W}_{0}^{\mathrm{Sug}}\Theta^{-1}
      =\mathcal{W}_{0}+(d_{\infty}-1)u\pd_{u}.
  \label{eq:ikz-global-conjugation}
 \end{equation}
\end{lemma}

On the $u$-independent block $\mathcal{G}=\Theta\mathcal{F}_{+}$,
\eqref{eq:ikz-global-conjugation} recovers the Virasoro global Ward
equations. The identities in this subsection are proved in
Appendix~\ref{appendix:ikz-prefactor}.

\subsection{The KZ--BPZ Correspondence}
\label{subsection:ikz-equivalence}

\begin{lemma}
 \label{lemma:ikz-bpz-operators}
 On the chart \eqref{eq:ikz-roots}, conjugation by
 $\Theta$ relates the operators acting on $\mathcal{F}_{+}$ to the BPZ operators by
 \begin{equation}
  \Theta\mathcal{U}_{+}(q_{\alpha})\Theta^{-1}=-E_{q_{\alpha}},
  \qquad
  \Theta\bigl(\mathcal{K}_{i}-\mathcal{U}_{+}(z_{i})\bigr)\Theta^{-1}
        =\kappa^{2} E_{z_{i}}.
  \label{eq:ikz-position}
 \end{equation}
 At maximal pole orders ($d_{a}=r_{a}+1$ for all $a$ and
 $d_{\infty}=r_{\infty}+1$), this yields
 \begin{equation}
  \Theta\mathcal{U}_{+}(x)\Theta^{-1}
      =-\sum_{\alpha}\frac{\psi(x)}{(x-q_{\alpha})\psi'(q_{\alpha})}E_{q_{\alpha}}.
  \label{eq:ikz-Uinterp}
 \end{equation}
\end{lemma}

\begin{proof}
 Since $\Theta$ is independent of $x$, \eqref{eq:ikz-Ws} gives
 \begin{equation}
  \Theta\bigl(\operatorname{Reg}_{x=y}\mathcal{M}(x)\bigr)\Theta^{-1}
        =\kappa\mathcal{H}_{y},
  \qquad y=z_{i},q_{\alpha}.
  \label{eq:ikz-ward-regular}
 \end{equation}
 At $x=z_{i}$, write $C(x)=1/(2(x-z_{i}))+C_{i}+O(x-z_{i})$.
 The regular part of $C'(x)-b(x)C(x)$ is
 $\pd_{z_{i}}C_{i}-b(z_{i})C_{i}-b'(z_{i})/2$, where
 $\pd_{z_{i}}C_{i}$ denotes the derivative of the coefficients.
 Comparing \eqref{eq:ikz-meromorphic-ward} with the factorized
 expression \eqref{eq:ikz-affine-difference} gives
 \begin{equation}
  \mathcal{K}_{i}-\mathcal{U}_{+}(z_{i})
   =\kappa^{2}\left(\pd_{z_{i}}-\frac{1}{2}b(z_{i})\right)^{2}
             -\operatorname{Reg}_{x=z_{i}}\mathcal{M}(x).
  \label{eq:ikz-spin-regular}
 \end{equation}
 Since $\pd_{z_{i}}\log\Theta=-b(z_{i})/2$, conjugation and
 \eqref{eq:ikz-ward-regular} give $\kappa^{2}E_{z_{i}}$.

 At $x=q_{\alpha}$, write $b(x)=1/(x-q_{\alpha})+b^{+}(x)$ with $b^{+}$ regular there.
 The regular parts of the current and Miura corrections in
 \eqref{eq:ikz-meromorphic-ward} are respectively
 \begin{equation*}
  -\kappa b^{+}(q_{\alpha})C(q_{\alpha}),\qquad
  \frac{\kappa^{2}}{4}b^{+}(q_{\alpha})^{2}
     +\frac{\kappa}{2}(b^{+})'(q_{\alpha}).
 \end{equation*}
 Using \eqref{eq:ikz-root-quadratic} in \eqref{eq:ikz-Uplus}, we obtain
 \begin{equation}
  \mathcal{U}_{+}(q_{\alpha})
   =\operatorname{Reg}_{x=q_{\alpha}}\mathcal{M}(x)
     -\left(C(q_{\alpha})-\frac{\kappa}{2}b^{+}(q_{\alpha})\right)^{2}.
  \label{eq:ikz-root-regular}
 \end{equation}
 Indeed, $[C(q_{\alpha}),b^{+}(q_{\alpha})]=-(b^{+})'(q_{\alpha})$,
 because $b^{+}(x)$ is independent of $q_{\alpha}$ before evaluation.
 By the logarithmic derivative of \eqref{eq:ikz-theta} at $q_{\alpha}$, the first-order
 operator being squared is $-\pd_{q_{\alpha}}-\pd_{q_{\alpha}}\log\Theta$.
 Conjugation and \eqref{eq:ikz-ward-regular} therefore give $-E_{q_{\alpha}}$.

 Finally, the first identity in \eqref{eq:ikz-position} determines the
 residues of $\Theta\mathcal{U}_{+}(x)\Theta^{-1}/\psi(x)$ at the simple
 zeros $q_{\alpha}$. Subtracting their principal parts leaves a rational
 function of $x$ whose pole order at $p_{a}$ is at most $r_{a}+1-d_{a}$ and
 whose polynomial degree at infinity is at most $r_{\infty}-d_{\infty}$.
 At maximal pole orders it is regular at all finite $x$ and vanishes
 at infinity, giving \eqref{eq:ikz-Uinterp}.
\end{proof}

\begin{theorem}
 \label{theorem:ikz-bpz-system}
 Work on the chart \eqref{eq:ikz-roots} at maximal pole orders
 ($d_{a}=r_{a}+1$ for all $a$ and $d_{\infty}=r_{\infty}+1$) with simple
 zeros of $\psi$. Then the map $\mathcal{G}=\Theta\mathcal{F}_{+}$ gives a
 bijection between local solutions of the irregular KZ, quantum
 isomonodromy, and constant-current Ward equations and
 local solutions of the BPZ equations \eqref{eq:ikz-E} and global
 Virasoro Ward equations \eqref{eq:ikz-vir-global} (depending on
 $p_{a},z_{i},q_{\alpha}$ and $\chi_{j}^{\nu}(h)$ for $j\geq1$).
\end{theorem}

\begin{proof}
 For an affine solution, \eqref{eq:ikz-cartan} makes $\mathcal{G}$
 independent of $u$, and Lemma~\ref{lemma:ikz-bpz-operators} together
 with the conjugated global Ward equations yields the BPZ system.

 Conversely, given a BPZ solution $\mathcal{G}$, set
 $\mathcal{F}_{+}=\Theta^{-1}\mathcal{G}$. The $u$-independence of
 $\mathcal{G}$ implies the all-plus Cartan equation, while conjugation
 of \eqref{eq:ikz-vir-global} produces the all-plus affine translation
 and dilation equations. At maximal pole orders, \eqref{eq:ikz-Uinterp}
 forces $\mathcal{U}_{+}(x)\mathcal{F}_{+}=0$, and the second identity in
 \eqref{eq:ikz-position} yields $\mathcal{K}_{i}\mathcal{F}_{+}=0$. Moreover,
 the all-plus $f$ Ward equation follows from the all-plus row of
 \eqref{eq:ikz-highest-mode}, the Cartan equation, and
 $\varphi_{r_{\infty}}^{\infty}\ne0$ (for $r_{\infty}=1$, using
 \eqref{eq:ikz-rank-one-infinity} and the already imposed translation and
 $\mathcal{K}_{i}$ equations).

 Lemma~\ref{lemma:ikz-reduction} now gives the unique solution of the
 irregular KZ, quantum isomonodromy, and constant-current Ward equations.
\end{proof}

\paragraph{Lower pole-order strata.}
When $\psi$ has nonmaximal pole orders, $(u,q_{\alpha})$ parametrize the
stratum and the rational remainder of the interpolation recovers the
first normal derivatives.

\begin{proposition}
 \label{proposition:ikz-lower-pole-order}
 Work on a stratum of lower pole order ($d_{a}<r_{a}+1$ for some $a$, or
 $d_{\infty}<r_{\infty}+1$) in the chart \eqref{eq:ikz-roots}, with
 $d_{\infty}\geq2$ and simple zeros of $\psi$. Then the map
 $\mathcal{G}=\Theta\mathcal{F}_{+}$ gives a bijection between local
 solutions of the BPZ equations \eqref{eq:ikz-E} and global Virasoro
 Ward equations \eqref{eq:ikz-vir-global} and first normal jets
 satisfying the irregular KZ, quantum isomonodromy, and constant-current
 Ward equations along the stratum. Here a first normal jet comprises
 the restriction to the stratum together with the first derivatives in
 the normal coefficient directions $\varphi_{j}^{a}$
 ($d_{a}\leq j\leq r_{a}$) and $\varphi_{j}^{\infty}$
 ($d_{\infty}\leq j\leq r_{\infty}$).
\end{proposition}

\begin{proof}
 On the stratum, $C(x)$, $\mathcal{H}_{x}^{\mathrm{Sug}}$, and
 \eqref{eq:ikz-component-recursion} are tangent to the stratum, while
 all second-order terms of $A_{21}(x)$ with a normal index vanish.
 Hence \eqref{eq:ikz-position} still holds on restrictions to the
 stratum (via $\psi(q_{\alpha})=0$ and \eqref{eq:ikz-affine-difference}).

 Given a BPZ solution, set $\mathcal{F}_{+}=\Theta^{-1}\mathcal{G}$ on
 the stratum; the Cartan and global Ward equations follow as in
 Theorem~\ref{theorem:ikz-bpz-system}. By \eqref{eq:ikz-position},
 $\mathcal{U}_{+}(q_{\alpha})\mathcal{F}_{+}=0$ independently of the
 normal derivatives, so the rational function
 $\mathcal{U}_{+}(x)\mathcal{F}_{+}/\psi(x)$ is regular at $q_{\alpha}$,
 with pole order at most $r_{a}+1-d_{a}$ at $p_{a}$ and polynomial
 degree at most $r_{\infty}-d_{\infty}$. Its normal-derivative part,
 coming from $-A_{21}(x)$, is
 \begin{align}
  &-\sum_{a}\sum_{j=d_{a}}^{r_{a}}\sum_{n=0}^{r_{a}-j}
        \frac{\chi_{n+j}^{a}(h)}{(x-p_{a})^{n+1}}\pd_{\varphi_{j}^{a}}
  \notag\\
  &\qquad+\sum_{j=d_{\infty}}^{r_{\infty}-1}\sum_{n=1}^{r_{\infty}-j}
                      x^{n-1}\chi_{n+j}^{\infty}(h)\pd_{\varphi_{j}^{\infty}}.
  \label{eq:ikz-normal}
 \end{align}
 Vanishing of the finite principal parts and polynomial coefficients of
 degrees $0,\ldots,r_{\infty}-d_{\infty}-1$ yields a triangular system
 with nonzero diagonal entries $-\chi_{r_{a}}^{a}(h)$ and
 $\chi_{r_{\infty}}^{\infty}(h)$, uniquely fixing all normal derivatives
 in \eqref{eq:ikz-normal}. If $d_{\infty}<r_{\infty}+1$, the remaining
 highest polynomial coefficient of
 $\mathcal{U}_{+}(x)\mathcal{F}_{+}/\psi(x)$ vanishes by
 \eqref{eq:ikz-highest-mode} (since $\varphi_{r_{\infty}}^{\infty}=0$
 and the Cartan equation holds), and the constant $f$ Ward equation
 fixes $\pd_{\varphi_{r_{\infty}}^{\infty}}\mathcal{F}_{+}$ with
 coefficient $\chi_{r_{\infty}}^{\infty}(h)\ne0$; if
 $d_{\infty}=r_{\infty}+1$, that Ward equation follows from
 \eqref{eq:ikz-highest-mode} or \eqref{eq:ikz-rank-one-infinity} as in
 Theorem~\ref{theorem:ikz-bpz-system}. Thus the first normal jet of
 $\mathcal{F}_{+}$ is uniquely determined, with
 $\mathcal{U}_{+}(x)\mathcal{F}_{+}=0$ and
 $\mathcal{K}_{i}\mathcal{F}_{+}=0$ along the stratum.

 Extending this first jet arbitrarily locally and applying
 \eqref{eq:ikz-component-recursion} before restricting to first jets
 produces the remaining components independently of the extension,
 because these operators preserve the square of the stratum ideal.
 In the induction of Lemma~\ref{lemma:ikz-reduction}, normal derivatives
 appear only through $A_{21}$ and the constant $f$ Ward operator acting
 on $i\notin I$ residuals that vanish identically, while smaller
 $i\in I$ residuals enter multiplicatively; hence the induction
 propagates all equations along the stratum.

 Conversely, any solution jet restricts to a BPZ solution by
 \eqref{eq:ikz-position} and \eqref{eq:ikz-global-conjugation}, with
 component values fixed by \eqref{eq:ikz-component-recursion}. Inducting
 on $|I|$ in $\mathcal{U}(x)\mathcal{F}=0$ and the constant $f$ Ward
 equation, the normal-derivative part of $\mathcal{U}(x)/\psi(x)$ is
 again \eqref{eq:ikz-normal} up to $A_{21}$ on lower-cardinality
 components already fixed. The same triangular system (and the $f$ Ward
 equation when $d_{\infty}<r_{\infty}+1$) therefore establishes
 uniqueness of the full first jet.
\end{proof}

In particular, specializing to one rank-three irregular insertion at
infinity and one spin-$\tfrac{1}{2}$ insertion includes the quantum
Painlev\'e~II system of \cite[Sec.~2]{BanerjeeHaghighatSun2026}.

\paragraph{Higher-rank generalization.}
We propose that, for an arbitrary complex simple Lie algebra $\mathfrak g$,
the correspondence extends via Li's twists from
Section~\ref{section:twisted DS reduction}. In the notation of
Subsection~\ref{subsection:twisted DS reduction}, these twists attach
$T_{0,\check\omega_i}^{\kappa}$ to each simple zero of the global
Whittaker differential $\psi_i(x)\,\dd x$ ($i=1,\ldots,\ell$) and
$T_{\lambda,0}^{\kappa}$ to a finite Weyl insertion of highest weight
$\lambda$. Specifically, consider an irregular insertion at infinity and
a finite Weyl insertion of highest weight $\lambda$ at $z$. Enumerate
the finite zeros of the $\psi_i$ as $q_\alpha$, define the color
$i_\alpha$ by $\psi_{i_\alpha}(q_\alpha)=0$, and let $u_i$ be the
leading coefficient of $\psi_i(x)$ in the coordinate $x$. Under suitable
conditions, the prefactor
\begin{equation*}
 \begin{aligned}
  &\prod_i u_i^{-\chi_0^\infty(\check\omega_i)-\langle 2\rho,\check\omega_i\rangle}
   \psi_i(z)^{-\langle\lambda,\check\omega_i\rangle}
   \prod_{\alpha<\beta}(q_\alpha-q_\beta)^{
                \kappa(\check\omega_{i_\alpha}\mid\check\omega_{i_\beta})}\\
  &\qquad\times
   \exp\!\left(\sum_\alpha\sum_{j=1}^{r_\infty}
            \frac{q_\alpha^j}{j}\chi_j^\infty(\check\omega_{i_\alpha})\right)
 \end{aligned}
\end{equation*}
is expected to relate the irregular KZ, quantum isomonodromy, and
constant-current Ward equations to the associated
$\mathcal W^\kappa(\mathfrak g)$ Ward and null-vector equations.

\subsection{Screening Integral Solutions}
\label{subsection:ikz-integrals}

The hypergeometric integral representation of KZ solutions
\cite{SchechtmanVarchenko1991} admits confluent generalizations for
irregular singularities \cite{NagoyaSun2011}. The periods constructed
below extend the screening integral for quantum Painlev\'e~II
\cite[Sec.~3]{BanerjeeHaghighatSun2026} to the full rational Whittaker
differential, with an explicit integrand weight for every spin
component.

We retain the notation and assumptions of
Subsection~\ref{subsection:ikz-affine}. Charge neutrality fixes the
screening number
\begin{equation}
 N=\frac{\chi_0^\infty(h)+\sum_a\chi_0^a(h)+s+2}{2}
     \in\mathbb Z_{\geq0}.
 \label{eq:ikz-screening-number}
\end{equation}
We use $\mathscr{B}_{0}$ from \eqref{eq:ikz-B0}.
For $\mathbf t=(t_1,\ldots,t_N)$, we set
\begin{align*}
 \Phi(\mathbf t)
 &=\prod_{\ell<\ell'}(t_\ell-t_{\ell'})^{2/\kappa}
   \prod_{\ell=1}^N\left(e^{-V(t_\ell)/\kappa}
                         \prod_{i=1}^s(t_\ell-z_i)^{-1/\kappa}\right),\\
 W_I(\mathbf t)
 &=\sum_{\iota:I\hookrightarrow\{1,\ldots,N\}}
      \prod_{i\in I}\frac{1}{t_{\iota(i)}-z_i}
      \prod_{\ell\notin\operatorname{im}\iota}\psi(t_\ell),
\end{align*}
where the sum runs over injections from $I$ into
the screening labels; in particular,
$W_\varnothing=\prod_\ell\psi(t_\ell)$ and $W_I=0$ whenever $|I|>N$.

Let $\Gamma$ be a compact twisted cycle or a twisted rapid-decay cycle
in the ordered configuration space of distinct points
$t_1,\ldots,t_N\in\mathbb{C}\setminus\{p_a,z_i\}$, carrying local
branches of $\Phi$ with locally uniform exponential decay at noncompact
ends (ensuring convergence and vanishing boundary terms). Transporting
$\Gamma$ horizontally as the positions and Cartan coefficients vary
allows differentiation under the integral sign, with both $\Gamma$ and
the branches independent of the Whittaker coefficients.

\begin{proposition}
 \label{proposition:ikz-screening-integrals}
 Under \eqref{eq:ikz-screening-number}, the spin column with components
 \begin{equation}
  \mathcal F_I=\frac{\mathscr{B}_0}{N!}
           \int_\Gamma \Phi(\mathbf t) W_I(\mathbf t)\,
                              \dd t_1\wedge\cdots\wedge\dd t_N
  \label{eq:ikz-screening-period}
 \end{equation}
 solves the irregular KZ, quantum isomonodromy, and constant-current
 Ward equations of
 Theorem~\ref{theorem:ikz-bpz-system} for every cycle $\Gamma$ as above
 (with the empty integral equal to $1$ for $N=0$, so that
 $\mathcal F_+=\mathscr{B}_0$ and all other components vanish).
 Moreover, these periods are polynomial in the Whittaker coefficients
 and supply the first normal derivatives of
 Proposition~\ref{proposition:ikz-lower-pole-order} on strata of
 lower pole order.
\end{proposition}

\begin{proof}
 On the maximal pole-order chart, set
 $\mathcal{I}=\Theta\mathscr{B}_{0}\Phi(\mathbf{t})W_{\varnothing}(\mathbf{t})$.
 By \eqref{eq:ikz-screening-number}, $u^{-N}$ in $\Theta$ cancels
 $u^{N}$ in $W_{\varnothing}$, and \eqref{eq:ikz-theta-free-field}
 identifies $\mathcal{I}$ (on compatible branches) with the contraction
 factor $\mathscr{B}$ of Subsection~\ref{subsection:ikz-prefactor} for
 $\widetilde\chi_{j}^{a}(h)$ at $p_{a}$ and charges $1$, $-\kappa$, $-2$
 at $z_{i}$, $q_{\alpha}$, $t_{\ell}$, respectively, with current
 $J_{\mathrm{scr}}(x)=V'(x)-\kappa\psi'(x)/\psi(x)+\sum_{i}(x-z_{i})^{-1}-2\sum_{\ell}(x-t_{\ell})^{-1}$.
 With prescribed residue $\widetilde\chi_{0}^{\infty}(h)$ at infinity,
 \eqref{eq:ikz-screening-number} makes the residue mismatch vanish, so
 Lemma~\ref{lemma:ikz-pair-ward} gives the Virasoro Ward identities
 (including translation and dilation) with weight-one insertions at
 $t_{\ell}$. Applying \eqref{equation:21 Virasoro null vector} and
 \eqref{equation:12 Virasoro null vector} in the realization
 \eqref{eq:ikz-ff} then yields
 \begin{equation}
  E_{z_{i}}\mathcal{I}
   =\frac{1}{\kappa}\sum_{\ell}\pd_{t_{\ell}}
        \left(\frac{\mathcal{I}}{z_{i}-t_{\ell}}\right),\qquad
  E_{q_{\alpha}}\mathcal{I}
   =\kappa\sum_{\ell}\pd_{t_{\ell}}
        \left(\frac{\mathcal{I}}{q_{\alpha}-t_{\ell}}\right),
  \label{eq:ikz-screening-bpz}
 \end{equation}
 with translation and dilation contributions
 $\sum_{\ell}\pd_{t_{\ell}}\mathcal{I}$ and
 $\sum_{\ell}\pd_{t_{\ell}}(t_{\ell}\mathcal{I})$. Since
 $t_{\ell}-q_{\alpha}$ in $W_{\varnothing}$ cancels the pole at
 $t_{\ell}=q_{\alpha}$ in \eqref{eq:ikz-screening-bpz}, Stokes' theorem
 implies that $\Theta\mathcal{F}_{+}$ satisfies \eqref{eq:ikz-E} and
 \eqref{eq:ikz-vir-global}, and Theorem~\ref{theorem:ikz-bpz-system}
 produces the corresponding solution with this all-plus component.

 To identify the other components, substitute
 $\mathscr{B}_{0}\Phi W_{I}$ into \eqref{eq:ikz-component-recursion}.
 Using \eqref{eq:ikz-pair-derivatives} for $\mathscr{B}_{0}$ and
 $\kappa\pd_{z_{i}}\log\Phi=\sum_{\ell}(t_{\ell}-z_{i})^{-1}$, the
 recursion reduces to
 \begin{align*}
  &\left(\sum_{\ell}\frac{1}{t_{\ell}-z_{i}}-\mathcal{D}_{z_{i}}
              +\sum_{j\in I}\frac{1}{z_{i}-z_{j}}\right)W_{I}
    -\sum_{j\in I}\frac{W_{(I\setminus\{j\})\cup\{i\}}}{z_{i}-z_{j}}\\
  &\hspace{3em}=\psi(z_{i})W_{I\cup\{i\}},
 \end{align*}
 with $\mathcal{D}_{x}=A_{11}(x)-V'(x)/2$. Term by term in $W_{I}$,
 assigned variables cancel by partial fractions, while each unassigned
 variable contributes
 $\psi(t_{\ell})/(t_{\ell}-z_{i})-\mathcal{D}_{z_{i}}\psi(t_{\ell})
 =\psi(z_{i})/(t_{\ell}-z_{i})$ by \eqref{eq:ikz-divided-differences},
 enumerating the injections in $W_{I\cup\{i\}}$. Uniqueness in
 Lemma~\ref{lemma:ikz-reduction} establishes
 \eqref{eq:ikz-screening-period} for every $I$.

 Finally, $W_{I}$ is homogeneous of degree $N-|I|$ in the Whittaker
 coefficients (for $|I|\leq N$), while all other factors and cycles are
 independent of them. In coefficient coordinates, the irregular KZ,
 quantum isomonodromy, and constant-current Ward equations are
 polynomial in the Whittaker coefficients (the triangular solution in
 Subsection~\ref{subsection:ikz-affine} divides only by nonzero leading
 Cartan coefficients and constants), so they extend from the dense
 maximal pole-order chart to the entire coefficient family.
 Differentiating the periods yields the first normal derivatives of
 Proposition~\ref{proposition:ikz-lower-pole-order}.
\end{proof}

\begin{samepage}
\acknowledgments
I am grateful to my supervisor, Babak Haghighat, for his guidance,
encouragement, and support. I also thank Sibasish Banerjee for our
collaboration on quantum Painlev\'e~II. I thank my friends and
colleagues for their warmth and companionship, and my family for their
patience, understanding, and unwavering care.
\par\nopagebreak
I thank GPT-5.6 and GPT-6.1 for their help in drafting and revising
this manuscript. Their assistance was essential in developing the
proof of Proposition~\ref{proposition:affine and free-field invariants}
and in extending the KZ--BPZ correspondence to the multiple irregular
and spin-$\tfrac12$ insertions of Section~\ref{sec:ikz-bpz}.
I take full responsibility for the contents of this paper,
including its mathematical claims and proofs.
\par
\end{samepage}

\appendix

\section{Conventions}
\label{appendix:algebraic conventions}

\subsection{Lie Algebra Conventions}

Let $\g$ be a complex simple Lie algebra of rank $\ell=\dim\mathfrak h$,
with triangular decomposition
\begin{equation*}
	\g=\mathfrak n_-\oplus\mathfrak h\oplus\mathfrak n_+,
	\qquad
	\mathfrak b_\pm=\mathfrak h\oplus\mathfrak n_\pm,
\end{equation*}
and positive root system $\Delta_+$. We write $\nu>\alpha$ if
$\nu-\alpha$ is a nonzero nonnegative integer combination of simple
roots, and set $\rho=\tfrac12\sum_{\alpha\in\Delta_+}\alpha$.
Normalize the invariant bilinear form $(\,\cdot\mid\cdot\,)$ so that
long roots have squared length $2$, and for each $\alpha\in\Delta_+$
choose root vectors $e_\alpha\in\g_\alpha$ and $f_\alpha\in\g_{-\alpha}$
satisfying
\begin{equation*}
	[e_\alpha,f_\alpha]=h_\alpha=\check\alpha,
	\qquad
	(e_\alpha\mid f_\alpha)=\frac{2}{(\alpha\mid\alpha)}.
\end{equation*}
Denote by $e_i,f_i,h_i$ the simple-root generators and by
$\check\omega_i$ the fundamental coweights. For dual bases $(u_c)_c$
and $(u^c)_c$ of $\g$, the quadratic Casimir elements are
\begin{equation*}
	\Omega=\sum_cu_c\otimes u^c,
	\qquad
	C_2=\sum_cu_cu^c,
\end{equation*}
with $C_2$ acting on the adjoint representation by $2h^\vee$.

We use the standard coadjoint action and its infinitesimal counterpart,
\begin{equation*}
	\bigl\langle\operatorname{Ad}_{u}^{*}\xi,x\bigr\rangle
	=
	\bigl\langle\xi,\operatorname{Ad}_{u^{-1}}x\bigr\rangle,
	\qquad
	\bigl\langle\operatorname{ad}_{x}^{*}\xi,y\bigr\rangle
	=-\bigl\langle\xi,[x,y]\bigr\rangle,
\end{equation*}
together with the sign conventions for the KKS symplectic form and
Hamiltonian vector fields,
\begin{equation*}
	\omega_{\xi}
	\bigl(\operatorname{ad}_{x}^{*}\xi,
	\operatorname{ad}_{y}^{*}\xi\bigr)
	=
	\langle\xi,[x,y]\rangle,
	\qquad
	\iota_{X_F}\omega=-\dd F,
	\qquad
	\{F,G\}=X_F(G).
\end{equation*}
For the linear coordinate functions $F_x(\xi)=\langle\xi,x\rangle$,
these conventions yield
\begin{equation*}
	X_{F_x}(\xi)=-\operatorname{ad}_{x}^{*}\xi,
	\qquad
	\{F_x,F_y\}=F_{[x,y]}.
\end{equation*}
In particular, for $\omega=\dd\beta\wedge\dd\gamma$ we have
$\{\beta,\gamma\}=1$ and $X_\beta=\partial/\partial\gamma$.

The residue pairing is given by
\begin{equation*}
	(X\otimes\omega,Y\otimes f)
	\longmapsto (X\mid Y)\operatorname{Res}_{z=0}(f\omega),
\end{equation*}
identifying $(\mathfrak g\otimes z^n)^*\cong\mathfrak g\otimes z^{-n-1}\,\dd z$.
Setting $x_n=x\otimes z^n$, the affine Kac--Moody algebra is
\begin{equation*}
	\widehat{\mathfrak g}=\mathfrak g((z))\oplus\mathbb C K,
	\qquad
	[x_m,y_n]
	=
	[x,y]_{m+n}
	+
	m\delta_{m+n,0}(x\mid y)K,
\end{equation*}
with loop cocycle $\operatorname{Res}(g\,\dd f)$. At central value one,
the infinitesimal coadjoint action on $A(z)$ is
$[x(z),A(z)]-\partial_zx(z)$, which coincides with the infinitesimal
gauge action on $\nabla=\dd+A(z)\,\dd z$. We write $k$ for the affine
level and
\begin{equation*}
	\kappa=k+h^\vee
\end{equation*}
for the shifted level, so that the critical level corresponds to
$\kappa=0$.

For any field $A(z)=\sum_{n\in\Z}A_{(n)}z^{-n-1}$, normal ordering
places modes with $n<0$ to the left. The affine currents
$x(z)=\sum_{n\in\Z}x_nz^{-n-1}$ satisfy the OPE
\begin{equation*}
	x(z)y(w)
	\sim
	\frac{k(x\mid y)}{(z-w)^2}
	+
	\frac{[x,y](w)}{z-w}.
\end{equation*}
At noncritical level $\kappa\neq0$, the Sugawara stress tensor is
\begin{equation*}
	T_{\mathrm{Sug}}(z)
	=
	\frac{1}{2\kappa}\sum_c\normal{u_c(z)u^c(z)},
	\qquad
	[L_m,x_n]=-n x_{m+n},
\end{equation*}
and a local vector field $\sum_n\xi_nz^{n+1}\partial_z$ acts on states
by $-\sum_n\xi_nL_n$.

\subsection{Wakimoto Free Fields}
\label{subsection:free field realization}

The Heisenberg field $a(h,z)=\sum_{n\in\mathbb Z}a_n(h)z^{-n-1}$
depends linearly on $h\in\mathfrak h$; we write $a_i(z)=a(h_i,z)$ and
$a_\alpha(z)=a(h_\alpha,z)$, and in rank one abbreviate $a(z)=a(h,z)$
for the simple coroot $h$. For $\nu\in\Delta_+$, we introduce the
$\beta\gamma$ and Heisenberg fields and commutation relations
\begin{align*}
	\beta_\nu(z)
	&=
	\sum_{n\in\Z}\beta_{\nu,n}z^{-n-1},
	&
	\gamma_\nu(z)
	&=
	\sum_{n\in\Z}\gamma_{\nu,n}z^{-n},\\
	[\beta_{\mu,n},\gamma_{\nu,m}]
	&=
	\delta_{\mu,\nu}\delta_{n,-m},
	&
	[a_{i,n},a_{j,m}]
	&=
	n\kappa(h_i\mid h_j)\delta_{n,-m}.
\end{align*}
In the $N_+$ polarization, the Wakimoto currents take the form
\cite{Wakimoto1986,FeiginFrenkel1990,Frenkel2007,Fedorov2010}:
\begin{align*}
	e_\alpha(z)
	&\longmapsto
	\beta_\alpha(z)
	+
	\sum_{\nu>\alpha}
	\normal{P_\nu^\alpha(\gamma(z))\beta_\nu(z)},\\
	h_i(z)
	&\longmapsto
	a_i(z)
	-
	\sum_{\nu\in\Delta_+}
	\nu(h_i)\normal{\gamma_\nu(z)\beta_\nu(z)},\\
	f_\alpha(z)
	&\longmapsto
	\sum_{\nu\in\Delta_+}
	\normal{Q_\nu^\alpha(\gamma(z))\beta_\nu(z)}
	+
	\sum_{\nu\in\Delta_+}
	\widetilde Q_\nu^\alpha(\gamma(z))
	\partial_z\gamma_\nu(z)\\
	&\hspace{1.5cm}
	+
	a_\alpha(z)\gamma_\alpha(z)
	+
	\sum_{i=1}^{\ell}
	a_i(z)R_i^\alpha(\gamma(z)),
\end{align*}
where the polynomials $P_\nu^\alpha$, $Q_\nu^\alpha$, $R_i^\alpha$, and
$\widetilde Q_\nu^\alpha$ are homogeneous of respective root weights
\begin{equation*}
	\nu-\alpha,
	\qquad
	\alpha+\nu,
	\qquad
	\alpha,
	\qquad
	\alpha-\nu,
\end{equation*}
with the first three having zero constant term and $R_i^\alpha$ having
zero linear term. Normal ordering follows the vacuum convention of
Section~\ref{section:universal irregular modules}, taking
$\beta_{\alpha,n}$ ($n<0$) and $\gamma_{\alpha,n}$ ($n\leq0$) as
creation modes; the same ordering convention is used on modules with
the opposite zero-mode polarization.

For $\g=\mathfrak{sl}_2$, these formulas specialize to
\begin{equation*}
	e(z)=\beta(z),
	\qquad
	h(z)=a(z)-2\normal{\gamma(z)\beta(z)},
\end{equation*}
and
\begin{equation*}
	f(z)
	=
	-\normal{\gamma(z)^2\beta(z)}
	+
	k\partial_z\gamma(z)
	+
	a(z)\gamma(z).
\end{equation*}

\section{Proof of Proposition~\ref{proposition:affine and free-field invariants}}
\label{appendix:affine and free-field invariants}

\begin{proof}
	Abbreviate $W=W^{(p)}_{\mathrm{reg}}$. By the PBW theorem for the
	free-field mode algebra, $W$ admits the vector-space decomposition
	\begin{equation}
		\label{equation:forbidden PBW decomposition}
		W
		=
		\mathbb C\left[
		\gamma_{\alpha,-p-q},
		\beta_{\alpha,-q},
		a_{i,-p-q}
		\mathrel{};q>0
		\right]
		\otimes W^{\mathcal J_p},
	\end{equation}
	where the generators of the polynomial factor commute both with one
	another and with the modes acting on the second factor. The dual
	annihilation modes act as partial derivatives:
	\begin{equation}
		\label{equation:high oscillator derivatives}
		\begin{aligned}
			\beta_{\alpha,p+q}
			&=
			\frac{\partial}{\partial\gamma_{\alpha,-p-q}},\\
			\gamma_{\alpha,q}
			&=
			-\frac{\partial}{\partial\beta_{\alpha,-q}},\\
			a_{i,p+q}
			&=
			\kappa(p+q)\sum_j(h_i\mid h_j)
			\frac{\partial}{\partial a_{j,-p-q}}.
		\end{aligned}
	\end{equation}
	Because $(\,\cdot\mid\cdot\,)$ is nondegenerate and $\kappa\ne0$,
	the common kernel of $\mathcal J_p$ is precisely the second factor
	in \eqref{equation:forbidden PBW decomposition}.

	Assign bidegree
	\begin{equation}
		\label{equation:forbidden bidegree}
		\deg\gamma_{\alpha,-p-q}
		=
		\deg\beta_{\alpha,-q}
		=
		\deg a_{i,-p-q}
		=
		(q,1)
	\end{equation}
	to the generators of the polynomial factor and bidegree $(0,0)$ to
	$W^{\mathcal J_p}$, ordering bidegrees lexicographically. Since
	every element of $W$ is a finite sum of bihomogeneous terms, every
	nonzero vector has a well-defined highest bihomogeneous component.

	Fix $x\in\g$ and $q>0$, and consider the mode $x_{p+q}$. In any
	Wakimoto monomial $\Gamma\beta_m$ or $\Gamma a_m$, let $r>0$ and
	$-t$ ($t\geq0$) denote the positive and nonpositive mode indices of
	the $\gamma$-monomial $\Gamma$, counted with multiplicity, so that
	\begin{equation*}
		m+\sum_r r-\sum_t t=p+q.
	\end{equation*}
	By \eqref{equation:high oscillator derivatives} and
	\eqref{equation:forbidden bidegree}, the resulting shifts in the
	first bidegree are
	\begin{equation*}
		\Delta\deg_1(\Gamma\beta_m)
		=
		\begin{cases}
			-q-\displaystyle\sum_t\min\{t,p\},&m>p,\\
			-q-(p-m)-\displaystyle\sum_t\min\{t,p\},&0\leq m\leq p,\\
			-p-q-\displaystyle\sum_t\min\{t,p\},&m<0,
		\end{cases}
	\end{equation*}
	and
	\begin{equation*}
		\Delta\deg_1(\Gamma a_m)
		=
		\begin{cases}
			-q-\displaystyle\sum_t\min\{t,p\},&m>p,\\
			-q-(p-m)-\displaystyle\sum_t\min\{t,p\},&-p\leq m\leq p,\\
			-2p-q-\displaystyle\sum_t\min\{t,p\},&m<-p.
		\end{cases}
	\end{equation*}
	Thus the first component reaches $-q$ only if every nonpositive
	$\gamma$-mode in $\Gamma$ is a zero mode. Comparing the second
	components singles out precisely the following terms of bidegree
	$(-q,-1)$:
	\begin{equation}
		\label{equation:leading positive mode terms}
		\begin{gathered}
			\Gamma(\gamma_{*,0})\beta_{\alpha,p+q},
			\qquad
			\Gamma(\gamma_{*,0})\beta_{\alpha,p}\gamma_{\nu,q},\\
			\Gamma(\gamma_{*,0})a_{i,p+q},
			\qquad
			\Gamma(\gamma_{*,0})a_{i,p}\gamma_{\nu,q},
		\end{gathered}
	\end{equation}
	since two or more positive $\gamma$-modes make the second component
	strictly smaller than $-1$. Any pure $\gamma$-term of total mode
	number $p+q$ (including terms involving $\partial_z\gamma$) shifts
	the first component by $-p-q-\sum_t\min\{t,p\}<-q$. Each
	contraction arising from PBW reordering removes a $\beta$-mode and
	a $\gamma$-mode of opposite indices, yielding a pure $\gamma$-term
	subject to the same strict bound. Hence $x_{p+q}$ has bidegree at
	most $(-q,-1)$.

	The principal part of $x_{p+q}$ is governed by the
	finite-dimensional Wakimoto polynomial $F_x$ defined by
	$x_pv_p=F_xv_p$ in \eqref{equation:top Wakimoto action}.
	Since $p\geq1$, all modes appearing in these polynomials commute,
	and \eqref{equation:leading positive mode terms} identifies the
	principal part of $x_{p+q}$ as
	\begin{equation}
		\label{equation:principal positive mode operator}
		\begin{aligned}
			\sigma_q(x_{p+q})
			={}&
			\sum_\nu
			\frac{\partial F_x}{\partial\beta_{\nu,p}}
			\frac{\partial}{\partial\gamma_{\nu,-p-q}}
			-
			\sum_\nu
			\frac{\partial F_x}{\partial\gamma_{\nu,0}}
			\frac{\partial}{\partial\beta_{\nu,-q}}\\
			&+
			\kappa(p+q)\sum_{i,j}(h_i\mid h_j)
			\frac{\partial F_x}{\partial a_{i,p}}
			\frac{\partial}{\partial a_{j,-p-q}}.
		\end{aligned}
	\end{equation}

	In the coordinates $(\gamma_{*,0},\beta_{*,p},a_{*,p})$ of
	\eqref{equation:Grothendieck big cell trivialization} and
	\eqref{equation:finite version of free field realization}, the
	polynomials $(F_x)_x$ realize the map
	$\pi\circ\Psi:T^*N_+\times\mathfrak h^*\to\mathfrak g^*$,
	$(u,\lambda,a_p)\mapsto\operatorname{Ad}_u^*(a_p+\lambda)$, which
	intertwines the cotangent lift of left translation by $N_+$ (at
	fixed $a_p$) with the coadjoint action $\operatorname{Ad}_u^*$ on
	$\mathfrak g^*$. As in Lemma~\ref{lemma:cotangent chart on local orbit},
	$(\beta_{*,p},\gamma_{*,0})$ are Darboux coordinates for the
	canonical symplectic form on $T^*N_+$, so the cotangent lift of
	left translation preserves the Liouville volume form and has
	Jacobian determinant $1$. Because $N_+$ is unipotent,
	$\operatorname{Ad}_u^*$ likewise has determinant $1$; by the chain
	rule, the Jacobian determinant of $(F_x)_x$ is independent of
	$\gamma_{*,0}$ and may therefore be evaluated at $\gamma_{*,0}=0$.

	Ordering the rows as $(e_\alpha,h_i,f_\alpha)$ and the columns as
	$(\beta_{\alpha,p},a_{i,p},\gamma_{\alpha,0})$, the Jacobian at
	$\gamma_{*,0}=0$ takes the block upper-triangular form
	\begin{equation*}
		\left.\frac{\partial(F_{e_\alpha},F_{h_i},F_{f_\alpha})}
		{\partial(\beta_{\alpha,p},a_{i,p},\gamma_{\alpha,0})}
		\right|_{\gamma_{*,0}=0}
		=
		\begin{pmatrix}
			I&0&*\\
			0&I&*\\
			0&0&T
		\end{pmatrix},
	\end{equation*}
	where, since $R_i^\alpha$ has zero linear term,
	\begin{equation*}
		T_{\alpha\mu}
		=
		a_p(h_\alpha)\delta_{\alpha,\mu}
		+
		\sum_\nu\beta_{\nu,p}
		\frac{\partial Q_\nu^\alpha}
		{\partial\gamma_{\mu,0}}(0).
	\end{equation*}
	By root-weight homogeneity, $\partial_{\gamma_{\mu,0}}Q_\nu^\alpha(0)\neq0$
	forces $\mu=\alpha+\nu$, so $T$ is upper triangular in root-height
	order with diagonal entries $a_p(h_\alpha)$. Consequently, for a
	nonzero constant $c$ depending only on the root-vector
	normalization,
	\begin{equation}
		\label{equation:finite Wakimoto Jacobian}
		\det\left(
		\frac{\partial(F_{e_\alpha},F_{h_i},F_{f_\alpha})}
		{\partial(\beta_{\alpha,p},a_{i,p},\gamma_{\alpha,0})}
		\right)
		=
		c\prod_{\alpha\in\Delta_+}a_p(h_\alpha).
	\end{equation}

	Let $M_q$ be the coefficient matrix of the operators
	\eqref{equation:principal positive mode operator}, with rows
	indexed by the root and Cartan basis and columns by the partial
	derivatives in the polynomial factor. Absorbing a nonzero scalar
	into $c$, \eqref{equation:finite Wakimoto Jacobian} yields
	\begin{equation*}
		\det M_q
		=
		c\,\kappa^\ell(p+q)^\ell
		\det\bigl((h_i\mid h_j)\bigr)
		\prod_{\alpha\in\Delta_+}a_p(h_\alpha).
	\end{equation*}
	On $W$, the left action of $a_p(h_\alpha)$ differs from its right
	action by a constant-coefficient derivative in the PBW variables
	$a_{j,-p}$. This derivative is locally nilpotent and commutes with the
	invertible right action. Hence the left action is invertible via a
	locally finite geometric series, and its inverse acts on the second
	factor of \eqref{equation:forbidden PBW decomposition}. Thus $M_q$
	is invertible, with entries of $M_q^{-1}$ lying in
	\begin{equation*}
		\mathbb C\left[
		\gamma_{\alpha,0},\beta_{\alpha,p},a_{i,p},
		a_p(h_\alpha)^{-1}
		\mathrel{};\alpha\in\Delta_+,\ 1\leq i\leq\ell
		\right],
	\end{equation*}
	which have bidegree zero and commute with all variables in the
	polynomial factor. Multiplying the column of operators $x_{p+q}$ on
	the left by $M_q^{-1}$ produces operators $D_{\gamma,\alpha,q}$,
	$D_{\beta,\alpha,q}$, and $D_{a,i,q}$ satisfying
	\begin{equation}
		\label{equation:eliminated positive mode symbols}
		\begin{aligned}
			\sigma_q(D_{\gamma,\alpha,q})
			&=
			\frac{\partial}{\partial\gamma_{\alpha,-p-q}},\\
			\sigma_q(D_{\beta,\alpha,q})
			&=
			\frac{\partial}{\partial\beta_{\alpha,-q}},\\
			\sigma_q(D_{a,i,q})
			&=
			\frac{\partial}{\partial a_{i,-p-q}}.
		\end{aligned}
	\end{equation}
	Each of these operators is a finite left linear combination of the
	$x_{p+q}$ and therefore annihilates every $\mathfrak I_p$-invariant
	vector.

	If $v\in W^{\mathcal J_p}$, then $v$ has bidegree $(0,0)$; the
	bidegree bound $(-q,-1)$ on $x_{p+q}$ together with nonnegativity
	of both degrees on $W$ forces $x_{p+q}v=0$, whence
	$W^{\mathcal J_p}\subseteq W^{\mathfrak I_p}$. Conversely, let
	$v\in W^{\mathfrak I_p}$ and let $v_{d,s}$ be its highest
	bihomogeneous component. Applying
	\eqref{equation:eliminated positive mode symbols} and extracting
	the component of bidegree $(d-q,s-1)$---which by lexicographic order
	receives contributions only from the principal part acting on
	$v_{d,s}$---yields, for every $q>0$,
	\begin{equation*}
		\frac{\partial v_{d,s}}
		{\partial\gamma_{\alpha,-p-q}}
		=
		\frac{\partial v_{d,s}}
		{\partial\beta_{\alpha,-q}}
		=
		\frac{\partial v_{d,s}}
		{\partial a_{i,-p-q}}
		=0
	\end{equation*}
	(trivially for $q>d$, since these derivatives lower the first degree
	by $q$). Over $\mathbb C$, the vanishing of all such derivatives
	implies that $v_{d,s}$ lies in the degree-$(0,0)$ factor
	$W^{\mathcal J_p}$ of \eqref{equation:forbidden PBW decomposition}.
	Hence every component of $v$ has bidegree $(0,0)$, and therefore
	$v\in W^{\mathcal J_p}$.
\end{proof}

\section{Proof of the Identities for the Prefactor}
\label{appendix:ikz-prefactor}

The calculations below establish the identities in Subsection~\ref{subsection:ikz-prefactor}.
We first collect the auxiliary free-field Ward identities, which are also used in
Subsection~\ref{subsection:ikz-integrals}.

\subsection*{Free-Field Ward Identities for \texorpdfstring{$\mathscr{B}$}{B}}

We use the finite-site data $C_{y,j}$, the operators $\mathcal{P}_{y}$,
and the functions $J$ and $\mathscr{B}$ defined in
Subsection~\ref{subsection:ikz-prefactor}. At a finite site $y$, let
$J^{+}(x):=J(x)-\mathcal{P}_{y}(x-y)^{-1}$ denote the regular part of
$J$ at $y$.

For either background term $\epsilon=-1$ or $\epsilon=\kappa-1$, consider
\begin{equation*}
 T_{\epsilon}[J](x)=\frac{J(x)^{2}}{4\kappa}
                          +\frac{\epsilon}{2\kappa}J'(x).
\end{equation*}
Let the prescribed residue at infinity be $C_{\infty,0}$, with higher
coefficients $\chi_{j}^{\infty}(h)$. The Heisenberg Ward operator uses
the prescribed coefficients at each site: for the finite site $y$,
its modes are the operators
\begin{align*}
 \kappa L_{n}^{(y)}
 &=\frac{1}{4}\sum_{j=0}^{n}C_{y,j}C_{y,n-j}
       -\frac{\epsilon}{2}(n+1)C_{y,n}\\
 &\quad+\kappa\sum_{j\geq1}j C_{y,n+j}\pd_{C_{y,j}},\qquad n\geq0,
\end{align*}
with coefficients beyond the rank set to zero, and analogously at
infinity. Define the corresponding Ward operator and global translation
and dilation operators by
\begin{align*}
 \mathcal{H}_{x}^{(\epsilon)}
 &:=\sum_{y}\left(\frac{\pd_{y}}{x-y}
     +\sum_{n=0}^{2r_{y}}\frac{L_{n}^{(y)}}{(x-y)^{n+2}}\right)
    +\sum_{n=2}^{2r_{\infty}}x^{n-2}L_{n}^{(\infty)},\\
 \mathcal{W}_{1}^{(\epsilon)}
 &:=L_{1}^{(\infty)}-\sum_{y}\pd_{y},\qquad
 \mathcal{W}_{0}^{(\epsilon)}
 :=L_{0}^{(\infty)}-\sum_{y}\bigl(y\pd_{y}+L_{0}^{(y)}\bigr),
\end{align*}
and define the residue mismatch by
\begin{equation*}
 \delta=C_{\infty,0}+\sum_{y}C_{y,0}-2\epsilon.
\end{equation*}

For our two choices, the prescribed residues at infinity are, respectively,
$\chi_{0}^{\infty}(h)$ for $\mathscr{B}_{0}$ and
$\widetilde\chi_{0}^{\infty}(h)$ for $\mathscr{B}_{\psi}$, and the background
terms are $\epsilon=-1$ and $\epsilon=\kappa-1$. In both cases the above
definition of $\delta$ gives the value in Subsection~\ref{subsection:ikz-prefactor}, by
$m=d_{\infty}+\sum_{a}d_{a}-2$.

\begin{lemma}
 \label{lemma:ikz-pair-ward}
 For arbitrary data in the definition of $\mathscr{B}$ above, differentiation, with
 local coefficients fixed in the position derivatives, gives
 \begin{equation}
  \begin{aligned}
   2\kappa\pd_{y}\log\mathscr{B}
    &=\sum_{j=0}^{r_{y}}\frac{C_{y,j}}{j!}(J^{+})^{(j)}(y),\\
   2\kappa j\pd_{C_{y,j}}\log\mathscr{B}
    &=\frac{(J^{+})^{(j-1)}(y)}{(j-1)!},\qquad 1\leq j\leq r_{y}.
  \end{aligned}
  \label{eq:ikz-pair-derivatives}
 \end{equation}
 At infinity,
 \begin{equation*}
  2\kappa j\pd_{\chi_{j}^{\infty}(h)}\log\mathscr{B}
  =-\sum_{y}\mathcal{P}_{y}y^{j},\qquad 1\leq j\leq r_{\infty}.
 \end{equation*}

 The action of $\mathcal{H}_{x}^{(\epsilon)}$ on $\mathscr{B}$ satisfies
 \begin{equation}
  \frac{\kappa\mathcal{H}_{x}^{(\epsilon)}\mathscr{B}}{\mathscr{B}}
  =\kappa T_{\epsilon}[J](x)
     +\frac{\delta}{2}\sum_{n=2}^{r_{\infty}}
                         \chi_{n}^{\infty}(h)x^{n-2},
  \label{eq:ikz-pair-ward}
 \end{equation}
 while the global translation and dilation operators satisfy
 \begin{equation}
  \frac{\kappa\mathcal{W}_{1}^{(\epsilon)}\mathscr{B}}{\mathscr{B}}
  =\frac{\delta\chi_{1}^{\infty}(h)}{2},\qquad
  \frac{\kappa\mathcal{W}_{0}^{(\epsilon)}\mathscr{B}}{\mathscr{B}}
  =\frac{\delta(2C_{\infty,0}-\delta-2\epsilon)}{4}.
  \label{eq:ikz-pair-global}
 \end{equation}
 All the identities remain valid after multiplying $\mathscr{B}$ by a factor
 independent of the positions and higher Cartan coefficients.
\end{lemma}

\begin{proof}
 Differentiating the exponent defining $\mathscr{B}$ gives
 \eqref{eq:ikz-pair-derivatives} and the stated derivatives at infinity.

 The action of $\mathcal{H}_{x}^{(\epsilon)}$, divided by $\mathscr{B}$, agrees
 with $T_{\epsilon}[J]$ at all finite principal parts: the polar-polar
 and derivative terms give the scalar mode coefficients, and the
 polar-regular term gives precisely \eqref{eq:ikz-pair-derivatives}.
 In particular a rank-zero charge $C_{y,0}$ has weight
 $C_{y,0}^{2}/(4\kappa)-\epsilon C_{y,0}/(2\kappa)$.
 For the polynomial part use the current
 \begin{equation*}
  J_{\infty}(\zeta_{\infty})
  =-\zeta_{\infty}^{-2}J(\zeta_{\infty}^{-1})
                     +\frac{2\epsilon}{\zeta_{\infty}},
  \qquad
  T_{\epsilon}[J_{\infty}](\zeta_{\infty})
  =\zeta_{\infty}^{-4}T_{\epsilon}[J](\zeta_{\infty}^{-1}).
 \end{equation*}
 Its residue is $2\epsilon-\sum_{y}C_{y,0}$, which need not equal
 the prescribed residue $C_{\infty,0}$. The regular coefficients are the
 coefficients of $\zeta_{\infty}^{j-1}$ given by the parameter derivatives above.
 Replacing the actual residue $C_{\infty,0}-\delta$ by the prescribed
 $C_{\infty,0}$ in the mode formula changes $\kappa L_{n}^{(\infty)}$
 by
 \begin{equation*}
  \begin{cases}
   \delta\chi_{n}^{\infty}(h)/2,&n\geq1,\\
   \delta(2C_{\infty,0}-\delta-2\epsilon)/4,&n=0.
  \end{cases}
 \end{equation*}
 This gives the polynomial correction in \eqref{eq:ikz-pair-ward}
 and, at orders $x^{-1}$ and $x^{-2}$, the global identities
 \eqref{eq:ikz-pair-global}. In particular,
 when $\delta=0$, the function $\mathscr{B}$ satisfies the global translation
 and dilation Ward equations.
\end{proof}

\subsection*{Prefactor Identities and Factorization}

\paragraph{Elementary identities.}
At fixed roots, the sum of the Whittaker Euler operators equals
$u\pd_{u}$, and the all-plus spin contribution to the Cartan equation
\eqref{eq:ikz-zero-modes} is $s$, yielding \eqref{eq:ikz-cartan}; since
$\Theta$ has degree $-\delta/2$ in $u$, $\Theta\mathcal{F}_{+}$ is
independent of $u$. The displayed logarithmic derivatives of $\Theta$ in
Subsection~\ref{subsection:ikz-prefactor} follow by differentiating
\eqref{eq:ikz-theta} at fixed remaining coordinates. Expanding
$-\pd\log\psi$ in the local coordinates gives the shifts
\eqref{eq:ikz-time-shifts}, and since
$\Theta\pd_{\chi_{j}^{\nu}(h)}\Theta^{-1}
=\pd_{\chi_{j}^{\nu}(h)}-\pd_{\chi_{j}^{\nu}(h)}\log\Theta$,
differentiating \eqref{eq:ikz-theta} with respect to the higher Cartan
coefficients absorbs them.

\paragraph{Proof of \eqref{eq:ikz-theta-free-field}.}
In the ratio $\mathscr{B}_{\psi}/\mathscr{B}_{0}$, the contractions
linear in the added charges at $p_{a}$ and $q_{\alpha}$ contribute
\begin{equation*}
 \exp\!\left(\frac{1}{2}\sum_{a}d_{a}(V-V_{a})(p_{a})
 -\frac{1}{2}\sum_{\alpha}V(q_{\alpha})\right)
 \prod_{i}\left(\frac{\psi(z_{i})}{u}\right)^{-1/2},
\end{equation*}
while the contractions between the added charges contribute
\begin{equation*}
 \frac{\prod_{\alpha<\beta}(q_{\alpha}-q_{\beta})^{\kappa/2}
       \prod_{a<b}(p_{a}-p_{b})^{\kappa d_{a}d_{b}/2}}
      {\prod_{\alpha,a}(q_{\alpha}-p_{a})^{\kappa d_{a}/2}}.
\end{equation*}
Multiplying these expressions by $u^{-\delta/2}$ gives
\eqref{eq:ikz-theta}, hence \eqref{eq:ikz-theta-free-field}, on compatible
local branches.

\subsection*{Conjugation of the Ward Operators}

\begin{proof}[Proof of Lemma~\ref{lemma:ikz-meromorphic-ward}]
 Differentiating \eqref{eq:ikz-root-fields} gives
 \begin{equation*}
  A'_{11}(x)-b(x)A_{11}(x)
  =\frac{1}{2}\bigl(V''(x)-b(x)V'(x)\bigr)
   +\sum_{\alpha}\frac{\psi(x)}{(x-q_{\alpha})^{2}\psi'(q_{\alpha})}
                      \pd_{q_{\alpha}}.
 \end{equation*}
 Adding the root derivatives of $\mathcal{H}_{x}^{\mathrm{Sug,irr}}$
 from Subsection~\ref{subsection:ikz-bpz} leaves
 $\kappa\sum_{\alpha}(x-q_{\alpha})^{-1}\pd_{q_{\alpha}}$, and all other
 vector parts coincide. Hence the difference in \eqref{eq:ikz-Ws} is a
 multiplication operator, which we determine by evaluating on the
 nonvanishing function $\Theta\mathscr{B}_{0}$.

 Since $\mathscr{B}_{0}$ is independent of the Whittaker coefficients,
 their derivatives in $\mathcal{H}_{x}^{\mathrm{Sug}}$ vanish on it, so
 \eqref{eq:ikz-pair-ward} in Lemma~\ref{lemma:ikz-pair-ward} with
 $\epsilon=-1$ yields
 \begin{equation*}
  \frac{\kappa\mathcal{H}_{x}^{\mathrm{Sug}}\mathscr{B}_{0}}
       {\mathscr{B}_{0}}
  =\kappa T_{-1}[J_{0}](x)
   +\frac{\delta}{2}\sum_{n=2}^{r_{\infty}}
                        \chi_{n}^{\infty}(h)x^{n-2}.
 \end{equation*}
 Also $A_{11}(x)\mathscr{B}_{0}=V'(x)\mathscr{B}_{0}/2$.
 Writing $J_{\psi}=J_{0}-\kappa b$, the Miura identity
 \begin{align*}
  \kappa T_{\kappa-1}[J_{\psi}](x)-\kappa T_{-1}[J_{0}](x)
  &=\frac{\kappa}{2}(J_{0}'(x)-b(x)J_{0}(x))\\
  &\quad+\frac{\kappa^{2}}{4}b(x)^{2}
                   -\frac{\kappa(\kappa-1)}{2}b'(x)
 \end{align*}
 matches the correction in \eqref{eq:ikz-meromorphic-ward}. Since
 $\Theta\mathscr{B}_{0}=u^{-\delta/2}\mathscr{B}_{\psi}$ has the same
 residue mismatch $\delta$, applying \eqref{eq:ikz-pair-ward} to
 $\Theta\mathscr{B}_{0}$ shows that both sides of \eqref{eq:ikz-Ws},
 evaluated on $\Theta\mathscr{B}_{0}$ and divided by that function, equal
 \begin{equation*}
  \kappa T_{\kappa-1}[J_{\psi}](x)
   +\frac{\delta}{2}\sum_{n=2}^{r_{\infty}}
                          \chi_{n}^{\infty}(h)x^{n-2},
 \end{equation*}
 proving \eqref{eq:ikz-Ws}.

 For \eqref{eq:ikz-global-conjugation}, the Whittaker and position
 derivatives in $\mathcal{W}_{1}^{\mathrm{Sug}}$ and
 $\mathcal{W}_{0}^{\mathrm{Sug}}$ send $\psi(y)$ to $\psi'(y)$ and
 $(1+y\pd_{y})\psi(y)$, respectively. Their vector parts in $(u,q_{\alpha})$
 therefore coincide with those of $\mathcal{W}_{1}$ and $\mathcal{W}_{0}$,
 except for $(d_{\infty}-1)u\pd_{u}$ in dilation. By
 \eqref{eq:ikz-pair-global},
 \begin{equation*}
  \frac{\mathcal{W}_{1}^{\mathrm{Sug}}\mathscr{B}_{0}}{\mathscr{B}_{0}}
  =\frac{\mathcal{W}_{1}\mathscr{B}_{\psi}}{\mathscr{B}_{\psi}}
  =\frac{\delta\chi_{1}^{\infty}(h)}{2\kappa},
 \end{equation*}
 which gives $\Theta\mathcal{W}_{1}^{\mathrm{Sug}}\Theta^{-1}=\mathcal{W}_{1}$,
 while for dilation the difference of the two normalized actions (affine
 minus Virasoro) is
 \begin{equation*}
  \frac{\delta(2\chi_{0}^{\infty}(h)-\delta+2)}{4\kappa}
  -\frac{\delta(2\widetilde\chi_{0}^{\infty}(h)-\delta-2(\kappa-1))}{4\kappa}
  =-\frac{\delta}{2}(d_{\infty}-1),
 \end{equation*}
 matching the normalized action of $(d_{\infty}-1)u\pd_{u}$ on
 $\Theta\mathscr{B}_{0}=u^{-\delta/2}\mathscr{B}_{\psi}$ and proving the
 second identity in \eqref{eq:ikz-global-conjugation}.
\end{proof}

\bibliographystyle{JHEP}
\bibliography{biblio}

\end{document}